\documentclass[longauth]{aa}  

\usepackage{graphicx, array, xcolor}
\usepackage{listings}
\usepackage[varg]{txfonts}
\usepackage{subcaption}         
\usepackage{lscape}             
\usepackage{placeins}           
                                
\usepackage[breaklinks=true, colorlinks=true, linkcolor=blue, citecolor=blue, urlcolor=blue]{hyperref}

\definecolor{codegreen}{rgb}{0,0.6,0}
\definecolor{codegray}{rgb}{0.5,0.5,0.5}
\definecolor{codepurple}{rgb}{0.58,0,0.82}
\definecolor{backcolour}{rgb}{0.95,0.95,0.92}

\definecolor{mptab10blue}{rgb}{0.12156862745098039, 0.4666666666666667, 0.7058823529411765}
\definecolor{mptab10orange}{rgb}{1.0, 0.4980392156862745, 0.054901960784313725}
\definecolor{mptab10green}{rgb}{0.17254901960784313, 0.6274509803921569, 0.17254901960784313}
\definecolor{mptab10red}{rgb}{0.8392156862745098, 0.15294117647058825, 0.1568627450980392}
\definecolor{mptab10purple}{rgb}{0.5803921568627451, 0.403921568627451, 0.7411764705882353}
\definecolor{mptab10brown}{rgb}{0.5490196078431373, 0.33725490196078434, 0.29411764705882354}
\definecolor{mptab10magenta}{rgb}{0.8901960784313725, 0.4666666666666667, 0.7607843137254902}
\definecolor{mptab10grey}{rgb}{0.4980392156862745, 0.4980392156862745, 0.4980392156862745}
\definecolor{mptab10olive}{rgb}{0.7372549019607844, 0.7411764705882353, 0.13333333333333333}
\definecolor{mptab10cyan}{rgb}{0.09019607843137255, 0.7450980392156863, 0.8117647058823529}

\lstdefinestyle{mystyle}{
    commentstyle=\color{codegreen},
    keywordstyle=\color{magenta},
    numberstyle=\tiny\color{codegray},
    stringstyle=\color{codepurple},
    basicstyle=\ttfamily,
    breakatwhitespace=false,         
    breaklines=true,                 
    captionpos=b,                    
    keepspaces=true,                 
    numbers=none,                    
    showspaces=false,                
    showstringspaces=false,
    showtabs=false,                  
    tabsize=2
}
\newcommand{\orcit}[1]{\protect\href{https://orcid.org/#1}{\protect\includegraphics[width=8pt]{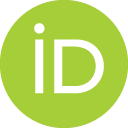}}}

\makeatletter
\newcount\strlen
\def\getstrlen#1{%
        \strlen=0
        \expandafter\count@chars#1\relax
}
\def\count@chars#1{%
        \ifx#1\relax
        \else
        \advance\strlen by 1
        \expandafter\count@chars
        \fi
}

\newcount\charcount
\newcount\groupmod
\newcommand{\num}[1]{%
        \begingroup
        \getstrlen{#1}%
        \groupmod=\strlen
        \divide\groupmod by 3
        \multiply\groupmod by 3
        \advance\groupmod by -\strlen
        \groupmod=-\groupmod
        \ifnum\groupmod=0
        \groupmod=3
        \fi
        \charcount=0
        \def\tempnum{}%
        \def\finalnum{}%
        \expandafter\group@print#1\relax
        \mbox{\finalnum}%
        \endgroup
}

\def\group@print#1{%
        \ifx#1\relax
        \else
        \advance\charcount by 1
        \edef\tempnum{\tempnum#1}%
        \ifnum\charcount=\groupmod
        \edef\finalnum{\finalnum\tempnum\thinspace}%
        \def\tempnum{}%
        \groupmod=3
        \charcount=0
        \fi
        \expandafter\group@print
        \fi
}
\makeatother

\makeatletter
\DeclareRobustCommand*{\fieldName}[1]{%
    \begingroup\@fieldName\scantokens{\texttt{\small {#1}}\noexpand}\endgroup}
    \begingroup\lccode`\~=`\_\relax
    \lowercase{\endgroup\def\@fieldName{\catcode`\_=\active \let~\_}}
\makeatother

\def\arcsec{\ensuremath{''}}

\providecommand{\teff}{\ensuremath{{\mathrm{T_{eff}}}}\xspace}

\providecommand{\logg}{\ensuremath{\log\,g}\xspace}

\providecommand{\mass}{\ensuremath{{M}}\xspace}

\providecommand{\mh}{\ensuremath{{[\text{M}/\text{H}]}}\xspace}

\providecommand{\vrad}{\ensuremath{v_\mathrm{rad}}\xspace}
\providecommand{\vbroad}{\ensuremath{v_\mathrm{broad}}\xspace}

\providecommand{\xp}{XP\xspace}

\providecommand{\snr}{\ensuremath{$\text{S}/\text{N}$}\xspace}

\providecommand{\ag}{\ensuremath{A_G}\xspace}

\providecommand{\ebpminrp}{\ensuremath{E(G_{\rm BP} - G_{\rm RP})}\xspace}

\providecommand\gmag{\ensuremath{G}\xspace}
\providecommand{\gstar}{\ensuremath{G^*}\xspace}
\providecommand{\gcon}{\ensuremath{G^\mathrm{c}}\xspace}
\providecommand{\gband}{\gmag-band\xspace}
\providecommand\gbp{\ensuremath{G_\mathrm{BP}}\xspace}
\providecommand\grp{\ensuremath{G_\mathrm{RP}}\xspace}
\providecommand\grvs{\ensuremath{G_\mathrm{RVS}}\xspace}
\providecommand\grvsstar{\ensuremath{G^*_\mathrm{RVS}}\xspace}
\providecommand\grvsext{\ensuremath{G^\text{ext}_\mathrm{RVS}}\xspace}

\providecommand{\ra}{\ensuremath{\alpha}}
\providecommand{\dec}{\ensuremath{\delta}}

\providecommand{\mmag}{\ensuremath{\,\mathrm{mmag}}\xspace}

\providecommand{\mum}{\ensuremath{\,\mu\mathrm{m}}\xspace}

\providecommand{\pc}{\ensuremath{\,\rm pc}\xspace}

\providecommand{\mjup}{\ensuremath{\,{\mass}_\text{J}}\xspace}

\providecommand{\mas}{\ensuremath{\,\mathrm{mas}}\xspace}

\providecommand{\muaspyr}{\ensuremath{\,\mu\text{as\,yr}^{-1}}\xspace}
\providecommand{\msun}{\ensuremath{\,\mass_\odot}\xspace}

\providecommand{\second}{\ensuremath{\,\text{s}}\xspace}

\providecommand{\cms}{\ensuremath{\,\text{cm\,s}^{-1}}\xspace}
\providecommand{\muas}{\ensuremath{\,\mu\text{as}}\xspace}
\providecommand{\nueff}{\ensuremath{\nu_\text{eff}}\xspace}

\providecommand{\modulename}[1]{#1\xspace}

\providecommand{\elsf}{\modulename{ELSF/PSF}}
\providecommand{\sid}{source ID\xspace}
\providecommand{\sids}{source IDs\xspace}

\newcommand\gaia{\textit{Gaia}\xspace}
\newcommand\gdr[1]{\gaia~DR#1\xspace}

\newcommand\hip{\textsc{Hipparcos}\xspace}
\newcommand\tyc{\textit{Tycho}\xspace}
\newcommand\tyctwo{\textit{Tycho}-2\xspace}
\newcommand\gcrf[1]{\gaia-CRF#1\xspace}

\providecommand{\gbh}[1]{\gaia~BH#1}

\definecolor{dkgreen}{rgb}{0,0.6,0}
\definecolor{gray}{rgb}{0.5,0.5,0.5}
\definecolor{mauve}{rgb}{0.58,0,0.82}
\definecolor{golden}{rgb}{0.86,0.65,0.01}

\providecommand\secref[1]{Sect.~\ref{#1}}
\providecommand\secsref[1]{Sects.~\ref{#1}}
\providecommand\secrefalt[1]{Section~\ref{#1}}
\providecommand\figref[1]{Fig.~\ref{#1}}
\providecommand\figsref[1]{Figs.~\ref{#1}}
\providecommand\figrefalt[1]{Figure~\ref{#1}}

\providecommand\tabref[1]{Table~\ref{#1}}

\providecommand{\linktodoc}{https://gea.esac.esa.int/archive/documentation/GDR4}

\providecommand{\gs}{\fieldName{gaia_source}\xspace}
\providecommand{\asa}{\fieldName{all_source_astrometry}\xspace}
\providecommand{\asp}{\fieldName{all_source_photometry}\xspace}
\providecommand{\asr}{\fieldName{all_source_rvs}\xspace}
\providecommand{\asf}{\fieldName{all_source_flags}\xspace}

\providecommand{\linkfig}[1]{\href{\linktodoc/Data_analysis/chap_cu8par/#1}{see table\xspace}}

\newcommand\allsourcetotal{\num{2793009568}}

\newcommand{\usedforcrfspin}{\num{1874286}}
\newcommand{\usedforcrforientation}{2835\xspace}

\begin{document}

\title{{\gaia} Data Release 4}

\subtitle{Content and Properties}

\author{
{\it Gaia} Collaboration
\and A.G.A.~Brown\orcit{0000-0002-7419-9679}\inst{\ref{inst:0001}}
\and A.~Vallenari\orcit{0000-0003-0014-519X}\inst{\ref{inst:0002}}
\and J.~Sahlmann\orcit{0000-0001-9525-3673}\inst{\ref{inst:0003}}
\and J.H.J.~de Bruijne\orcit{0000-0001-6459-8599}\inst{\ref{inst:0004}}
\and T.~Prusti\orcit{0000-0003-3120-7867}\inst{\ref{inst:0005},\ref{inst:0004}}
\and F.~Arenou\orcit{0000-0003-2837-3899}\inst{\ref{inst:0007},\ref{inst:0008}}
\and C.~Babusiaux\orcit{0000-0002-7631-348X}\inst{\ref{inst:0009}}
\and J.~Bakker\inst{\ref{inst:0003}}
\and A.~Barbier\orcit{0009-0004-0983-931X}\inst{\ref{inst:0011}}
\and M.~Biermann\orcit{0000-0002-5791-9056}\inst{\ref{inst:0012}}
\and O.L.~Creevey\orcit{0000-0003-1853-6631}\inst{\ref{inst:0013}}
\and C.~Ducourant\orcit{0000-0003-4843-8979}\inst{\ref{inst:0014}}
\and D.W.~Evans\orcit{0000-0002-6685-5998}\inst{\ref{inst:0015}}
\and L.~Eyer\orcit{0000-0002-0182-8040}\inst{\ref{inst:0016}}
\and C.~Jordi\orcit{0000-0001-5495-9602}\inst{\ref{inst:0017},\ref{inst:0018},\ref{inst:0019}}
\and S.A.~Klioner\orcit{0000-0003-4682-7831}\inst{\ref{inst:0020}}
\and U.~Lammers\orcit{0000-0001-8309-3801}\inst{\ref{inst:0003}}
\and L.~Lindegren\orcit{0000-0002-5443-3026}\inst{\ref{inst:0022}}
\and X.~Luri\orcit{0000-0001-5428-9397}\inst{\ref{inst:0017},\ref{inst:0024},\ref{inst:0018}}
\and F.~Mignard\orcit{0000-0002-9525-6505}\inst{\ref{inst:0013}}
\and S.~Randich\orcit{0000-0003-2438-0899}\inst{\ref{inst:0027}}
\and P.~Sartoretti\orcit{0000-0002-6574-7565}\inst{\ref{inst:0007},\ref{inst:0008}}
\and R.~Smiljanic\orcit{0000-0003-0942-7855}\inst{\ref{inst:0030}}
\and P.~Tanga\orcit{0000-0002-2718-997X}\inst{\ref{inst:0013},\ref{inst:0027}}
\and D.~Teyssier\orcit{0000-0002-6261-5292}\inst{\ref{inst:0003},\ref{inst:0034}}
\and N.A.~Walton\orcit{0000-0003-3983-8778}\inst{\ref{inst:0015}}
\and C.~Aerts\orcit{0000-0003-1822-7126}\inst{\ref{inst:0036},\ref{inst:0037},\ref{inst:0038}}
\and C.A.L.~Bailer-Jones\inst{\ref{inst:0038}}
\and U.~Bastian\orcit{0000-0002-8667-1715}\inst{\ref{inst:0012}}
\and M.~Cropper\orcit{0000-0003-4571-9468}\inst{\ref{inst:0041}}
\and R.~Drimmel\orcit{0000-0002-1777-5502}\inst{\ref{inst:0042}}
\and A.~Hutton\inst{\ref{inst:0003}}
\and F.~Jansen\inst{\ref{inst:0044}}
\and D.~Katz\orcit{0000-0001-7986-3164}\inst{\ref{inst:0008}}
\and M.G.~Lattanzi\orcit{0000-0003-0429-7748}\inst{\ref{inst:0042},\ref{inst:0047}}
\and C.~Nicolas\inst{\ref{inst:0011}}
\and C.~Soubiran\orcit{0000-0003-3304-8134}\inst{\ref{inst:0014}}
\and F.~Th\'{e}venin\orcit{0000-0002-5032-2476}\inst{\ref{inst:0013}}
\and F.~van Leeuwen\orcit{0000-0003-1781-4441}\inst{\ref{inst:0015}}
\and R.~Andrae\orcit{0000-0001-8006-6365}\inst{\ref{inst:0038},\ref{inst:0053}}
\and M.~Audard\orcit{0000-0003-4721-034X}\inst{\ref{inst:0016}}
\and R.~Blomme\orcit{0000-0002-2526-346X}\inst{\ref{inst:0055}}
\and J.~Casta\~{n}eda\orcit{0000-0001-7820-946X}\inst{\ref{inst:0056},\ref{inst:0017},\ref{inst:0018}}
\and F.~De Angeli\orcit{0000-0003-1879-0488}\inst{\ref{inst:0015}}
\and C.~Fabricius\orcit{0000-0003-2639-1372}\inst{\ref{inst:0018},\ref{inst:0017},\ref{inst:0024}}
\and M.~Fouesneau\orcit{0000-0001-9256-5516}\inst{\ref{inst:0038}}
\and Y.~Fr\'{e}mat\orcit{0000-0002-4645-6017}\inst{\ref{inst:0055}}
\and L.~Galluccio\orcit{0000-0002-8541-0476}\inst{\ref{inst:0013},\ref{inst:0066}}
\and A.~Guerrier\orcit{0009-0009-8218-5670}\inst{\ref{inst:0011}}
\and U.~Heiter\orcit{0000-0001-6825-1066}\inst{\ref{inst:0068}}
\and E.~Masana\orcit{0000-0002-4819-329X}\inst{\ref{inst:0018},\ref{inst:0017},\ref{inst:0024}}
\and R.~Messineo\inst{\ref{inst:0072}}
\and K.~Nienartowicz\orcit{0000-0001-5415-0547}\inst{\ref{inst:0073},\ref{inst:0074}}
\and F.~Pailler\orcit{0000-0002-4834-481X}\inst{\ref{inst:0011}}
\and P.~Panuzzo\orcit{0000-0002-0016-8271}\inst{\ref{inst:0007},\ref{inst:0008}}
\and W.~Roux\orcit{0000-0002-7816-1950}\inst{\ref{inst:0011}}
\and G.M.~Seabroke\orcit{0000-0003-4072-9536}\inst{\ref{inst:0041}}
\and R.~Sordo\orcit{0000-0003-4979-0659}\inst{\ref{inst:0002}}
\and G.~Gracia-Abril\orcit{0009-0002-3537-2982}\inst{\ref{inst:0081},\ref{inst:0012}}
\and A.~Mora\inst{\ref{inst:0034}}
\and J.~Portell\orcit{0000-0002-8886-8925}\inst{\ref{inst:0056},\ref{inst:0017},\ref{inst:0018}}
\and M.~Altmann\orcit{0000-0002-0530-0913}\inst{\ref{inst:0012},\ref{inst:0088}}
\and K.~Benson\inst{\ref{inst:0041}}
\and J.~Berthier\orcit{0000-0003-1846-6485}\inst{\ref{inst:0088}}
\and P.W.~Burgess\orcit{0009-0002-6668-4559}\inst{\ref{inst:0015}}
\and D.~Busonero\orcit{0000-0002-3903-7076}\inst{\ref{inst:0042}}
\and G.~Busso\orcit{0000-0003-0937-9849}\inst{\ref{inst:0015}}
\and C.~Cacciari\orcit{0000-0001-5174-3179}\inst{\ref{inst:0094}}
\and H.~C\'{a}novas\orcit{0000-0001-7668-8022}\inst{\ref{inst:0034}}
\and J.M.~Carrasco\orcit{0000-0002-3029-5853}\inst{\ref{inst:0024},\ref{inst:0017},\ref{inst:0018}}
\and B.~Carry\orcit{0000-0001-5242-3089}\inst{\ref{inst:0013}}
\and A.~Cellino\orcit{0000-0002-6645-334X}\inst{\ref{inst:0042}}
\and N.~Cheek\inst{\ref{inst:0101}}
\and G.~Clementini\orcit{0000-0001-9206-9723}\inst{\ref{inst:0094}}
\and Y.~Damerdji\orcit{0000-0002-3107-4024}\inst{\ref{inst:0103},\ref{inst:0104},\ref{inst:0105}}
\and M.~Davidson\orcit{0000-0001-9271-4411}\inst{\ref{inst:0106}}
\and P.~de Teodoro\inst{\ref{inst:0003}}
\and L.~Delchambre\orcit{0000-0003-2559-408X}\inst{\ref{inst:0104}}
\and A.~Dell'Oro\orcit{0000-0003-1561-9685}\inst{\ref{inst:0027}}
\and E.~Fraile Garcia\orcit{0000-0001-7742-9663}\inst{\ref{inst:0110}}
\and D.~Garabato\orcit{0000-0002-7133-6623}\inst{\ref{inst:0111},\ref{inst:0112}}
\and P.~Garc\'{i}a-Lario\orcit{0000-0003-4039-8212}\inst{\ref{inst:0003}}
\and N.~Garralda Torres\inst{\ref{inst:0114}}
\and P.~Gavras\orcit{0000-0002-4383-4836}\inst{\ref{inst:0110}}
\and R.~Haigron\inst{\ref{inst:0007},\ref{inst:0008}}
\and N.C.~Hambly\orcit{0000-0002-9901-9064}\inst{\ref{inst:0106}}
\and D.L.~Harrison\orcit{0000-0001-8687-6588}\inst{\ref{inst:0015}}
\and D.~Hatzidimitriou\orcit{0000-0002-5415-0464}\inst{\ref{inst:0120}}
\and J.~Hern\'{a}ndez\orcit{0000-0002-0361-4994}\inst{\ref{inst:0003}}
\and D.~Hestroffer\orcit{0000-0003-0472-9459}\inst{\ref{inst:0088}}
\and S.T.~Hodgkin\orcit{0000-0002-5470-3962}\inst{\ref{inst:0015}}
\and B.~Holl\orcit{0000-0001-6220-3266}\inst{\ref{inst:0016},\ref{inst:0074}}
\and S.~Jamal\orcit{0000-0002-3929-6668}\inst{\ref{inst:0038}}
\and G.~Jevardat de Fombelle\orcit{0000-0001-6166-8221}\inst{\ref{inst:0016}}
\and S.~Jordan\orcit{0000-0001-6316-6831}\inst{\ref{inst:0012}}
\and A.~Krone-Martins\orcit{0000-0002-2308-6623}\inst{\ref{inst:0129},\ref{inst:0130}}
\and A.C.~Lanzafame\orcit{0000-0002-2697-3607}\inst{\ref{inst:0131},\ref{inst:0132}}
\and A.~Lobel\orcit{0000-0001-5030-019X}\inst{\ref{inst:0055}}
\and W.~L\"{o}ffler\orcit{0009-0003-1319-5601}\inst{\ref{inst:0012}}
\and A.~Lorca\orcit{0000-0002-7985-250X}\inst{\ref{inst:0135}}
\and O.~Marchal\orcit{0000-0001-7461-8928}\inst{\ref{inst:0136}}
\and P.M.~Marrese\orcit{0000-0002-8162-3810}\inst{\ref{inst:0066},\ref{inst:0138}}
\and A.~Moitinho\orcit{0000-0003-0822-5995}\inst{\ref{inst:0139},\ref{inst:0140}}
\and P.~Montegriffo\orcit{0000-0001-5013-5948}\inst{\ref{inst:0094}}
\and K.~Muinonen\orcit{0000-0001-8058-2642}\inst{\ref{inst:0142},\ref{inst:0143}}
\and M.~Nu\~{n}ez Campos\inst{\ref{inst:0135}}
\and I.~Oreshina-Slezak\inst{\ref{inst:0013}}
\and P.~Osborne\orcit{0000-0003-4482-3538}\inst{\ref{inst:0015}}
\and E.~Pancino\orcit{0000-0003-0788-5879}\inst{\ref{inst:0027}}
\and T.~Pauwels\inst{\ref{inst:0055}}
\and A.~Recio-Blanco\orcit{0000-0002-6550-7377}\inst{\ref{inst:0013}}
\and M.~Riello\orcit{0000-0002-3134-0935}\inst{\ref{inst:0015}}
\and A.C.~Robin\orcit{0000-0001-8654-9499}\inst{\ref{inst:0151}}
\and T.~Roegiers\orcit{0000-0002-1231-4440}\inst{\ref{inst:0152}}
\and L.M.~Sarro\orcit{0000-0002-5622-5191}\inst{\ref{inst:0153}}
\and C.~Siopis\orcit{0000-0002-6267-2924}\inst{\ref{inst:0154},\ref{inst:0155}}
\and M.~Smith\inst{\ref{inst:0041}}
\and A.~Sozzetti\orcit{0000-0002-7504-365X}\inst{\ref{inst:0042}}
\and E.~Utrilla\inst{\ref{inst:0158}}
\and K.~Weingrill\orcit{0000-0002-8163-2493}\inst{\ref{inst:0159}}
\and H.~Zhao\orcit{0000-0003-2645-6869}\inst{\ref{inst:0160}}
\and U.~Abbas\orcit{0000-0002-5076-766X}\inst{\ref{inst:0042}}
\and P.~\'{A}brah\'{a}m\orcit{0000-0001-6015-646X}\inst{\ref{inst:0162},\ref{inst:0163}}
\and A.~Abreu Aramburu\orcit{0000-0003-3959-0856}\inst{\ref{inst:0164}}
\and S.~Ahmed\orcit{0000-0001-8304-5586}\inst{\ref{inst:0015}}
\and V.S.~Akhmetov\orcit{0000-0001-8824-9385}\inst{\ref{inst:0042},\ref{inst:0167},\ref{inst:0168}}
\and B.~Alessi\orcit{0000-0003-3900-0254}\inst{\ref{inst:0139}}
\and D.~Almeida\orcit{0009-0007-7230-1434}\inst{\ref{inst:0139},\ref{inst:0140},\ref{inst:0172}}
\and G.~Altavilla\orcit{0000-0002-9934-1352}\inst{\ref{inst:0066},\ref{inst:0138}}
\and M.A.~\'{A}lvarez\orcit{0000-0002-6786-2620}\inst{\ref{inst:0111},\ref{inst:0112}}
\and F.~Anders\orcit{0000-0003-4524-9363}\inst{\ref{inst:0017},\ref{inst:0024},\ref{inst:0018}}
\and R.I.~Anderson\orcit{0000-0001-8089-4419}\inst{\ref{inst:0180}}
\and E.~Anglada Varela\orcit{0000-0001-7563-0689}\inst{\ref{inst:0135}}
\and T.~Antoja\orcit{0000-0003-2595-5148}\inst{\ref{inst:0017},\ref{inst:0024},\ref{inst:0018}}
\and S.~Baig\orcit{0009-0004-8992-680X}\inst{\ref{inst:0185}}
\and D.~Baines\orcit{0000-0002-6923-3756}\inst{\ref{inst:0003}}
\and N.~Bakaev\orcit{0009-0007-8945-0989}\inst{\ref{inst:0007}}
\and S.G.~Baker\orcit{0000-0002-6436-1257}\inst{\ref{inst:0041}}
\and L.~Balaguer-N\'{u}\~{n}ez\orcit{0000-0001-9789-7069}\inst{\ref{inst:0018},\ref{inst:0017},\ref{inst:0024}}
\and Z.~Balog\orcit{0000-0003-1748-2926}\inst{\ref{inst:0012}}
\and C.~Barache\inst{\ref{inst:0088}}
\and A.~Barbieri\orcit{0009-0004-8303-0076}\inst{\ref{inst:0194},\ref{inst:0002},\ref{inst:0016}}
\and M.A.~Barstow\orcit{0000-0002-7116-3259}\inst{\ref{inst:0197}}
\and S.~Bartolom\'{e}\orcit{0000-0002-6290-6030}\inst{\ref{inst:0056},\ref{inst:0017},\ref{inst:0018}}
\and D.~Bashi\orcit{0000-0002-9035-2645}\inst{\ref{inst:0201},\ref{inst:0202},\ref{inst:0015}}
\and J.-L.~Bassilana\inst{\ref{inst:0204}}
\and N.~Baudeau\orcit{0009-0002-9116-3296}\inst{\ref{inst:0205}}
\and U.~Becciani\orcit{0000-0002-4389-8688}\inst{\ref{inst:0131}}
\and I.~Bellas-Velidis\inst{\ref{inst:0207}}
\and M.~Bellazzini\orcit{0000-0001-8200-810X}\inst{\ref{inst:0094}}
\and W.~Beordo\orcit{0000-0002-5094-1306}\inst{\ref{inst:0042},\ref{inst:0210}}
\and M.~Bernet\orcit{0000-0001-7503-1010}\inst{\ref{inst:0017},\ref{inst:0024},\ref{inst:0018}}
\and C.~Bertolotto\inst{\ref{inst:0072}}
\and S.~Bertone\orcit{0000-0001-9885-8440}\inst{\ref{inst:0042},\ref{inst:0216}}
\and L.~Bianchi\orcit{0000-0002-7999-4372}\inst{\ref{inst:0217}}
\and A.~Binnenfeld\orcit{0000-0002-9319-3838}\inst{\ref{inst:0218}}
\and J.~Bland-Hawthorn\orcit{0000-0001-7516-4016}\inst{\ref{inst:0219}}
\and T.~Boch\orcit{0000-0001-5818-2781}\inst{\ref{inst:0136}}
\and C.~Boeche\inst{\ref{inst:0002}}
\and F.~Boix Duran\orcit{0009-0000-6092-1256}\inst{\ref{inst:0018},\ref{inst:0017},\ref{inst:0024}}
\and A.~Bombrun\inst{\ref{inst:0225}}
\and D.~Bossini\orcit{0000-0002-9480-8400}\inst{\ref{inst:0194},\ref{inst:0002}}
\and S.~Bouquillon\inst{\ref{inst:0088}}
\and A.~Bragaglia\orcit{0000-0002-0338-7883}\inst{\ref{inst:0094}}
\and J.~Braine\orcit{0000-0003-1740-1284}\inst{\ref{inst:0014}}
\and L.~Bramante\inst{\ref{inst:0072}}
\and E.~Breedt\orcit{0000-0001-6180-3438}\inst{\ref{inst:0015}}
\and N.~Brouillet\orcit{0000-0002-3274-7024}\inst{\ref{inst:0014}}
\and B.~Bucciarelli\orcit{0000-0002-5303-0268}\inst{\ref{inst:0042},\ref{inst:0210}}
\and A.G.~Butkevich\orcit{0000-0002-4098-3588}\inst{\ref{inst:0042}}
\and R.~Buzzi\orcit{0000-0001-9389-5701}\inst{\ref{inst:0042}}
\and I.~Caballero\orcit{0000-0001-7675-7956}\inst{\ref{inst:0238}}
\and D.~Cabezas\inst{\ref{inst:0101}}
\and E.~Caffau\orcit{0000-0001-6011-6134}\inst{\ref{inst:0008}}
\and R.~Cancelliere\orcit{0000-0002-9120-3799}\inst{\ref{inst:0241}}
\and T.~Cantat-Gaudin\orcit{0000-0001-8726-2588}\inst{\ref{inst:0038}}
\and C.~Cantero Mitjans\orcit{0000-0003-2073-782X}\inst{\ref{inst:0016}}
\and D.~Capilla Guilarte\inst{\ref{inst:0015}}
\and R.~Carballo\orcit{0000-0001-7412-2498}\inst{\ref{inst:0245}}
\and T.~Carlucci\inst{\ref{inst:0246}}
\and M.I.~Carnerero\orcit{0000-0001-5843-5515}\inst{\ref{inst:0042}}
\and L.~Casamiquela\orcit{0000-0001-5238-8674}\inst{\ref{inst:0008}}
\and A.R.~Casey\orcit{0000-0003-0174-0564}\inst{\ref{inst:0249},\ref{inst:0250}}
\and G.~Cassam-Chena\"{i}\inst{\ref{inst:0251}}
\and M.~Castellani\orcit{0000-0002-7650-7428}\inst{\ref{inst:0066}}
\and A.~Castro-Ginard\orcit{0000-0002-9419-3725}\inst{\ref{inst:0024},\ref{inst:0017},\ref{inst:0018}}
\and V.~Cesare\orcit{0000-0003-1119-4237}\inst{\ref{inst:0256}}
\and S.~Chamarthi\inst{\ref{inst:0015}}
\and P.~Charlot\orcit{0000-0002-9142-716X}\inst{\ref{inst:0014}}
\and C.~Chaudet\orcit{0000-0003-2535-0202}\inst{\ref{inst:0074}}
\and L.~Chemin\orcit{0000-0002-3834-7937}\inst{\ref{inst:0260},\ref{inst:0136}}
\and A.~Chiavassa\orcit{0000-0003-3891-7554}\inst{\ref{inst:0013}}
\and N.~Chornay\orcit{0000-0002-8767-3907}\inst{\ref{inst:0074}}
\and D.~Chosson\orcit{0009-0009-2092-5514}\inst{\ref{inst:0007},\ref{inst:0008}}
\and M.~Chritin\inst{\ref{inst:0016}}
\and W.J.~Cooper\orcit{0000-0003-3501-8967}\inst{\ref{inst:0185},\ref{inst:0042}}
\and T.~Cornez\inst{\ref{inst:0204}}
\and A.~Couanon\inst{\ref{inst:0204}}
\and S.~Cowell\inst{\ref{inst:0015}}
\and N.~Cristi-Cambiaso\orcit{0009-0005-2053-1671}\inst{\ref{inst:0013},\ref{inst:0273}}
\and M.~Crosta\orcit{0000-0003-4369-3786}\inst{\ref{inst:0042},\ref{inst:0275}}
\and C.~Crowley\orcit{0000-0002-9391-9360}\inst{\ref{inst:0276}}
\and M.~Cruz Reyes\orcit{0000-0003-2443-173X}\inst{\ref{inst:0277}}
\and C.~Dafonte\orcit{0000-0003-4693-7555}\inst{\ref{inst:0111},\ref{inst:0112}}
\and M.~Dal Ponte\orcit{0000-0003-1056-2747}\inst{\ref{inst:0002}}
\and M.~David\orcit{0000-0002-4172-3112}\inst{\ref{inst:0281}}
\and P.~de Laverny\orcit{0000-0002-2817-4104}\inst{\ref{inst:0013}}
\and R.~De March\orcit{0000-0003-0567-842X}\inst{\ref{inst:0072}}
\and J.~De Ridder\orcit{0000-0001-6726-2863}\inst{\ref{inst:0036}}
\and G.~De Somma\orcit{0000-0002-5819-3461}\inst{\ref{inst:0285},\ref{inst:0286}}
\and R.~de Souza\orcit{0009-0007-7669-0254}\inst{\ref{inst:0287}}
\and A.~de Torres\inst{\ref{inst:0276}}
\and E.F.~del Peloso\inst{\ref{inst:0012}}
\and M.~Delbo\orcit{0000-0002-8963-2404}\inst{\ref{inst:0013}}
\and A.~Delgado\inst{\ref{inst:0110}}
\and J.-B.~Delisle\orcit{0000-0001-5844-9888}\inst{\ref{inst:0016}}
\and M.~Demleitner\inst{\ref{inst:0012}}
\and L.~Denglos\inst{\ref{inst:0011}}
\and T.E.~Dharmawardena\orcit{0000-0002-9583-5216}\inst{\ref{inst:0038},\ref{inst:0250},\ref{inst:0249}}
\and F.~Di Giacomo\orcit{0000-0002-9180-1019}\inst{\ref{inst:0002}}
\and P.~Di Matteo\orcit{0000-0002-5213-4807}\inst{\ref{inst:0008}}
\and C.~Diener\inst{\ref{inst:0015},\ref{inst:0301}}
\and E.~Distefano\orcit{0000-0002-2448-2513}\inst{\ref{inst:0131}}
\and C.~Dolding\orcit{0009-0003-7199-6108}\inst{\ref{inst:0041}}
\and I.~Dolgakov\orcit{0009-0009-8144-3789}\inst{\ref{inst:0020}}
\and K.~Dsilva\orcit{0000-0002-1476-9772}\inst{\ref{inst:0154},\ref{inst:0155}}
\and K.~El-Badry\orcit{0000-0002-6871-1752}\inst{\ref{inst:0307},\ref{inst:0038}}
\and H.~Enke\orcit{0000-0002-2366-8316}\inst{\ref{inst:0159}}
\and J.J.~Escribano\inst{\ref{inst:0034}}
\and P.~Esquej\inst{\ref{inst:0110}}
\and M.~Fabrizio\orcit{0000-0001-5829-111X}\inst{\ref{inst:0066},\ref{inst:0138}}
\and S.~Faes\orcit{0009-0005-3013-7774}\inst{\ref{inst:0007}}
\and J.K.~Faherty\orcit{0000-0001-6251-0573}\inst{\ref{inst:0315}}
\and S.~Faigler\orcit{0000-0002-8368-5724}\inst{\ref{inst:0316}}
\and M.~Fatovi\'{c}\orcit{0000-0003-1911-4326}\inst{\ref{inst:0317},\ref{inst:0318},\ref{inst:0285}}
\and G.~Fedorets\orcit{0000-0002-8418-4809}\inst{\ref{inst:0320}}
\and A.~Fernandez Centeno\inst{\ref{inst:0101}}
\and J.~Fern\'{a}ndez-Hern\'{a}ndez\inst{\ref{inst:0110}}
\and P.~Fernique\orcit{0000-0002-3304-2923}\inst{\ref{inst:0136}}
\and A.~Fienga\orcit{0000-0002-4755-7637}\inst{\ref{inst:0324},\ref{inst:0325}}
\and F.~Figueras\orcit{0000-0002-3393-0007}\inst{\ref{inst:0017},\ref{inst:0024},\ref{inst:0018}}
\and L.~Filipello\orcit{0009-0004-1059-5316}\inst{\ref{inst:0042},\ref{inst:0210}}
\and C.~Fouron\inst{\ref{inst:0205}}
\and M.~Gai\orcit{0000-0001-9008-134X}\inst{\ref{inst:0042}}
\and N.~Gaillard\orcit{0009-0007-9914-4109}\inst{\ref{inst:0003},\ref{inst:0334}}
\and M.~Galinier\orcit{0000-0001-7920-0133}\inst{\ref{inst:0335}}
\and A.~Garcia-Serrano\orcit{0009-0001-7124-2766}\inst{\ref{inst:0018},\ref{inst:0017},\ref{inst:0024}}
\and A.~Garofalo\orcit{0000-0002-5907-0375}\inst{\ref{inst:0094}}
\and E.~Gerlach\orcit{0000-0002-9533-2168}\inst{\ref{inst:0020}}
\and R.~Geyer\orcit{0000-0001-6967-8707}\inst{\ref{inst:0020}}
\and P.~Giacobbe\orcit{0000-0001-7034-7024}\inst{\ref{inst:0042}}
\and G.~Gilmore\orcit{0000-0003-4632-0213}\inst{\ref{inst:0015},\ref{inst:0344}}
\and S.~Girona\orcit{0000-0002-1975-1918}\inst{\ref{inst:0345}}
\and G.~Giuffrida\orcit{0000-0002-8979-4614}\inst{\ref{inst:0066}}
\and A.~Gomboc\orcit{0000-0002-0908-914X}\inst{\ref{inst:0347}}
\and A.~Gomez\orcit{0000-0002-3796-3690}\inst{\ref{inst:0111}}
\and J.~Gonz\'{a}lez-N\'{u}\~{n}ez\orcit{0000-0001-5311-5555}\inst{\ref{inst:0101},\ref{inst:0350}}
\and E.~Gosset\inst{\ref{inst:0104}}
\and M.~Granvik\orcit{0000-0002-5624-1888}\inst{\ref{inst:0142},\ref{inst:0353}}
\and V.~Gregori Barrera\inst{\ref{inst:0018},\ref{inst:0017},\ref{inst:0024}}
\and B.~Grieger\orcit{0000-0002-9420-4295}\inst{\ref{inst:0135}}
\and R.~Guerra\orcit{0000-0002-9850-8982}\inst{\ref{inst:0003}}
\and R.~Guti\'{e}rrez-S\'{a}nchez\orcit{0009-0003-1500-4733}\inst{\ref{inst:0359}}
\and J.-L.~Halbwachs\orcit{0000-0003-2968-6395}\inst{\ref{inst:0136}}
\and S.~Harnqvist\orcit{0000-0002-6315-5531}\inst{\ref{inst:0106}}
\and M.~Haywood\orcit{0000-0003-0434-0400}\inst{\ref{inst:0008}}
\and A.~Helmi\orcit{0000-0003-3937-7641}\inst{\ref{inst:0363}}
\and S.L.~Hidalgo\orcit{0000-0002-0002-9298}\inst{\ref{inst:0364},\ref{inst:0365}}
\and T.~Hilger\orcit{0000-0003-1646-0063}\inst{\ref{inst:0020}}
\and D.~Hobbs\orcit{0000-0002-2696-1366}\inst{\ref{inst:0022}}
\and C.~Hottier\orcit{0000-0002-3498-3944}\inst{\ref{inst:0007}}
\and H.E.~Huckle\inst{\ref{inst:0041}}
\and P.~Huijse\orcit{0000-0003-3541-1697}\inst{\ref{inst:0036},\ref{inst:0371}}
\and J.~Hurtado Moreno\inst{\ref{inst:0056},\ref{inst:0017},\ref{inst:0018}}
\and M.~Illingworth\inst{\ref{inst:0106}}
\and \'{O}.~Jim\'{e}nez-Arranz\orcit{0000-0001-7434-5165}\inst{\ref{inst:0022}}
\and A.~Jorissen\orcit{0000-0002-1883-4578}\inst{\ref{inst:0154},\ref{inst:0155}}
\and J.~Juaristi Campillo\inst{\ref{inst:0012}}
\and T.~Juhasz\inst{\ref{inst:0162}}
\and Z.~Kaczmarek\orcit{0009-0007-4089-5012}\inst{\ref{inst:0012}}
\and I.N.~Kallimanis\orcit{0009-0003-9842-7087}\inst{\ref{inst:0002},\ref{inst:0194}}
\and P.~Kervella\orcit{0000-0003-0626-1749}\inst{\ref{inst:0008},\ref{inst:0385}}
\and S.~Khanna\orcit{0000-0002-2604-4277}\inst{\ref{inst:0042}}
\and G.~Kordopatis\orcit{0000-0002-9035-3920}\inst{\ref{inst:0013}}
\and A.J.~Korn\orcit{0000-0002-3881-6756}\inst{\ref{inst:0068}}
\and \'{A}.~K\'{o}sp\'{a}l\orcit{0000-0001-7157-6275}\inst{\ref{inst:0162}}
\and Z.~Kostrzewa-Rutkowska\inst{\ref{inst:0001},\ref{inst:0114}}
\and K.~Kruszy\'{n}ska\orcit{0000-0002-2729-5369}\inst{\ref{inst:0392},\ref{inst:0393}}
\and V.~Lainey\orcit{0000-0003-1618-4281}\inst{\ref{inst:0088}}
\and S.~Lambert\orcit{0000-0001-6759-5502}\inst{\ref{inst:0395}}
\and A.F.~Lanza\orcit{0000-0001-5928-7251}\inst{\ref{inst:0131}}
\and C. F. P.~Laporte\inst{\ref{inst:0008},\ref{inst:0398}}
\and A.~Latorre\inst{\ref{inst:0017}}
\and J.-F.~Le Campion\inst{\ref{inst:0014}}
\and Y.~Lebreton\orcit{0000-0002-4834-2144}\inst{\ref{inst:0008},\ref{inst:0402}}
\and T.~Lebzelter\orcit{0000-0002-0702-7551}\inst{\ref{inst:0163}}
\and S.~Leccia\orcit{0000-0001-5685-6930}\inst{\ref{inst:0285}}
\and N.~Leclerc\orcit{0009-0001-5569-6098}\inst{\ref{inst:0007},\ref{inst:0008}}
\and I.~Lecoeur-Taibi\orcit{0000-0003-0029-8575}\inst{\ref{inst:0074}}
\and G.~Lecoutre\inst{\ref{inst:0151}}
\and S.~Liao\orcit{0000-0002-9346-0211}\inst{\ref{inst:0047},\ref{inst:0042},\ref{inst:0411}}
\and L.~Liberato\orcit{0000-0003-3433-6269}\inst{\ref{inst:0013}}
\and E.~Licata\orcit{0000-0002-5203-0135}\inst{\ref{inst:0042}}
\and T.A.~Lister\orcit{0000-0002-3818-7769}\inst{\ref{inst:0392}}
\and Z.~Liu\orcit{0009-0004-6815-5794}\inst{\ref{inst:0088}}
\and J.~L\'{o}pez-Miralles\orcit{0000-0002-6187-2713}\inst{\ref{inst:0238}}
\and C.~Loup\inst{\ref{inst:0136}}
\and M.~Madar\'{a}sz\orcit{0009-0005-4037-5506}\inst{\ref{inst:0162},\ref{inst:0419}}
\and L.~Mahy\orcit{0000-0003-0688-7987}\inst{\ref{inst:0055}}
\and K.~Makan\orcit{0000-0003-3157-1191}\inst{\ref{inst:0159}}
\and H.~Manche\inst{\ref{inst:0088}}
\and R.~Manick\orcit{0000-0001-7633-7038}\inst{\ref{inst:0007}}
\and R.G.~Mann\orcit{0000-0002-0194-325X}\inst{\ref{inst:0106}}
\and M.~Manteiga\orcit{0000-0002-7711-5581}\inst{\ref{inst:0111},\ref{inst:0112}}
\and C.P.~Marcellino\orcit{0009-0004-1508-1218}\inst{\ref{inst:0131}}
\and J.M.~Marchant\orcit{0000-0002-3678-3145}\inst{\ref{inst:0428}}
\and M.~Marconi\orcit{0000-0002-1330-2927}\inst{\ref{inst:0285}}
\and D.~Mar\'{i}n Pina\orcit{0000-0001-6482-1842}\inst{\ref{inst:0017},\ref{inst:0018},\ref{inst:0432}}
\and S.~Marinoni\orcit{0000-0001-7990-6849}\inst{\ref{inst:0066},\ref{inst:0138}}
\and D.J.~Marshall\orcit{0000-0003-3956-3524}\inst{\ref{inst:0435}}
\and J.~Mart\'{i}n Lozano\orcit{0009-0001-2435-6680}\inst{\ref{inst:0101}}
\and L.~Martin Polo\inst{\ref{inst:0101}}
\and J.M.~Mart\'{i}n-Fleitas\orcit{0000-0002-8594-569X}\inst{\ref{inst:0135}}
\and G.~Marton\orcit{0000-0002-1326-1686}\inst{\ref{inst:0162}}
\and C.~Mas\inst{\ref{inst:0016}}
\and D.~Mascarenhas\orcit{0000-0003-1574-4304}\inst{\ref{inst:0204}}
\and A.~Masip\orcit{0000-0003-1419-0020}\inst{\ref{inst:0056},\ref{inst:0017},\ref{inst:0018}}
\and S.~Massalkhi\orcit{0000-0002-7387-9787}\inst{\ref{inst:0445}}
\and T.~Mazeh\orcit{0000-0002-3569-3391}\inst{\ref{inst:0316}}
\and P.J.~McMillan\orcit{0000-0002-8861-2620}\inst{\ref{inst:0197}}
\and J.~Meichsner\orcit{0000-0002-9900-7864}\inst{\ref{inst:0020}}
\and J.~Merc\orcit{0000-0001-6355-2468}\inst{\ref{inst:0449},\ref{inst:0364}}
\and S.~Messina\orcit{0000-0002-2851-2468}\inst{\ref{inst:0131}}
\and Sz.~M\'{e}sz\'{a}ros\orcit{0000-0001-8237-5209}\inst{\ref{inst:0162},\ref{inst:0453}}
\and N.R.~Millar\inst{\ref{inst:0015}}
\and A.~Mints\orcit{0000-0002-8440-1455}\inst{\ref{inst:0159}}
\and D.~Mohamed\inst{\ref{inst:0456}}
\and A.~Mohandasan\orcit{0000-0001-5182-0330}\inst{\ref{inst:0151}}
\and D.~Molina\orcit{0000-0003-4814-0275}\inst{\ref{inst:0024},\ref{inst:0017},\ref{inst:0018}}
\and R.~Molinaro\orcit{0000-0003-3055-6002}\inst{\ref{inst:0285}}
\and L.~Moln\'{a}r\orcit{0000-0002-8159-1599}\inst{\ref{inst:0162},\ref{inst:0463}}
\and G.~Monari\orcit{0000-0002-6863-0661}\inst{\ref{inst:0136}}
\and M.~Mongui\'{o}\orcit{0000-0002-4519-6700}\inst{\ref{inst:0017},\ref{inst:0466}}
\and A.~Montero\inst{\ref{inst:0101}}
\and L.~Monti\orcit{0000-0002-2087-0535}\inst{\ref{inst:0094}}
\and R.~Morbidelli\orcit{0000-0001-7627-4946}\inst{\ref{inst:0042}}
\and S.~Moreira\orcit{0009-0008-5421-9979}\inst{\ref{inst:0139},\ref{inst:0140}}
\and T.~Morel\orcit{0000-0002-8176-4816}\inst{\ref{inst:0104}}
\and D.~Morris\orcit{0000-0002-1952-6251}\inst{\ref{inst:0106}}
\and N.~Mowlavi\orcit{0000-0003-1578-6993}\inst{\ref{inst:0016}}
\and R.~Mudimadugula\inst{\ref{inst:0159}}
\and T.~Muraveva\orcit{0000-0002-0969-1915}\inst{\ref{inst:0094}}
\and C.~Murphy\inst{\ref{inst:0003}}
\and I.~Musella\orcit{0000-0001-5909-6615}\inst{\ref{inst:0285}}
\and Z.~Nagy\orcit{0000-0002-3632-1194}\inst{\ref{inst:0162}}
\and N.~Nardetto\orcit{0000-0002-7399-0231}\inst{\ref{inst:0013}}
\and C.~Navarrete\orcit{0000-0002-4777-9934}\inst{\ref{inst:0013},\ref{inst:0482}}
\and B.~O'Brien\orcit{0009-0004-2026-9952}\inst{\ref{inst:0106}}
\and A.~Ogden\inst{\ref{inst:0015}}
\and J.~Oliveira\inst{\ref{inst:0238}}
\and C.~Ordenovic\inst{\ref{inst:0013}}
\and O.~Orenstein\orcit{0009-0008-5052-6226}\inst{\ref{inst:0316},\ref{inst:0488}}
\and I.~Ortiz de Landaluce\orcit{0000-0003-4899-1184}\inst{\ref{inst:0034}}
\and C.~Pagani\orcit{0000-0001-5477-4720}\inst{\ref{inst:0197}}
\and I.~Pagano\orcit{0000-0001-9573-4928}\inst{\ref{inst:0131}}
\and J.~Palacios Calatayud\inst{\ref{inst:0101}}
\and L.~Palaversa\orcit{0000-0003-3710-0331}\inst{\ref{inst:0318}}
\and P.A.~Palicio\orcit{0000-0002-7432-8709}\inst{\ref{inst:0013},\ref{inst:0364},\ref{inst:0365}}
\and L.~Pallas-Quintela\orcit{0000-0001-9296-3100}\inst{\ref{inst:0111},\ref{inst:0112}}
\and C.~Panem\inst{\ref{inst:0011}}
\and M.~Pawlak\orcit{0000-0002-5632-9433}\inst{\ref{inst:0022}}
\and S.~Payne-Wardenaar\inst{\ref{inst:0012}}
\and S.~Pearson\inst{\ref{inst:0001}}
\and A.~Penttil\"{a}\orcit{0000-0001-7403-1721}\inst{\ref{inst:0142}}
\and X.~P\'{e}rez-Couto\orcit{0000-0001-5797-252X}\inst{\ref{inst:0111},\ref{inst:0112}}
\and S.~Perina\orcit{0000-0001-6189-3883}\inst{\ref{inst:0042}}
\and J.~Phillips\inst{\ref{inst:0015}}
\and M.~Pinamonti\orcit{0000-0002-4445-1845}\inst{\ref{inst:0042}}
\and F.-X.~Pineau\orcit{0000-0002-2335-4499}\inst{\ref{inst:0136}}
\and E.~Plachy\orcit{0000-0002-5481-3352}\inst{\ref{inst:0162}}
\and G.~Plum\inst{\ref{inst:0251}}
\and E.~Poggio\orcit{0000-0003-3793-8505}\inst{\ref{inst:0042}}
\and A.~Polidoro\inst{\ref{inst:0204}}
\and D.~Pourbaix$^\dagger$\orcit{0000-0002-3020-1837}\inst{\ref{inst:0154},\ref{inst:0515}}
\and A.M.~Price-Whelan\orcit{0000-0003-0872-7098}\inst{\ref{inst:0250}}
\and A.~Pr\v{s}a\orcit{0000-0002-1913-0281}\inst{\ref{inst:0517}}
\and L.~Pulone\orcit{0000-0002-5285-998X}\inst{\ref{inst:0066}}
\and M.~Rainer\orcit{0000-0002-8786-2572}\inst{\ref{inst:0519}}
\and C.M.~Raiteri\orcit{0000-0003-1784-2784}\inst{\ref{inst:0042}}
\and P.~Ramos\orcit{0000-0002-5080-7027}\inst{\ref{inst:0521},\ref{inst:0017},\ref{inst:0018}}
\and M.~Ramos-Lerate\orcit{0009-0005-4677-8031}\inst{\ref{inst:0034}}
\and M.~Ratajczak\orcit{0000-0002-3218-2684}\inst{\ref{inst:0393}}
\and P.~Re Fiorentin\orcit{0000-0002-4995-0475}\inst{\ref{inst:0042}}
\and C.~Reyl\'{e}\orcit{0000-0003-2258-2403}\inst{\ref{inst:0151}}
\and L.~Rimoldini\orcit{0000-0002-0306-585X}\inst{\ref{inst:0074}}
\and C.~Rios Diaz\inst{\ref{inst:0110}}
\and V.~Ripepi\orcit{0000-0003-1801-426X}\inst{\ref{inst:0285}}
\and A.~Riva\orcit{0000-0002-6928-8589}\inst{\ref{inst:0042}}
\and H.-W.~Rix\orcit{0000-0003-4996-9069}\inst{\ref{inst:0038}}
\and G.~Rixon\orcit{0000-0003-4399-6568}\inst{\ref{inst:0015}}
\and N.~Robichon\orcit{0000-0003-4545-7517}\inst{\ref{inst:0008}}
\and C.~Robin\inst{\ref{inst:0204}}
\and M.~Romero-G\'{o}mez\orcit{0000-0003-3936-1025}\inst{\ref{inst:0017},\ref{inst:0024},\ref{inst:0018}}
\and J.~Roquette\orcit{0000-0002-0709-4703}\inst{\ref{inst:0016},\ref{inst:0540}}
\and N.~Rowell\orcit{0000-0003-3809-1895}\inst{\ref{inst:0106}}
\and F.~Royer\orcit{0000-0002-9374-8645}\inst{\ref{inst:0008}}
\and D.~Ruz Mieres\orcit{0000-0002-9455-157X}\inst{\ref{inst:0015}}
\and K.A.~Rybicki\orcit{0000-0002-9326-9329}\inst{\ref{inst:0393}}
\and G.~Sadowski\orcit{0000-0002-3411-1003}\inst{\ref{inst:0154},\ref{inst:0155}}
\and A.~S\'{a}ez N\'{u}\~{n}ez\orcit{0009-0001-6078-0868}\inst{\ref{inst:0018},\ref{inst:0017},\ref{inst:0024}}
\and A.~Sagrist\`{a} Sell\'{e}s\orcit{0000-0001-6191-2028}\inst{\ref{inst:0012}}
\and L.~Sairam\orcit{0000-0001-8102-3033}\inst{\ref{inst:0015}}
\and J.~Saiz Santos\inst{\ref{inst:0110}}
\and V.~Sanchez Gimenez\orcit{0000-0003-1797-3557}\inst{\ref{inst:0018},\ref{inst:0017},\ref{inst:0024}}
\and N.~Sanna\orcit{0000-0001-9275-9492}\inst{\ref{inst:0027}}
\and T.~Santana-Ros\orcit{0000-0002-0143-9440}\inst{\ref{inst:0557},\ref{inst:0017}}
\and M.~Sarasso\orcit{0000-0001-5121-0727}\inst{\ref{inst:0042}}
\and M.~Sch\"{o}lch\orcit{0009-0001-3227-2145}\inst{\ref{inst:0017},\ref{inst:0024},\ref{inst:0018}}
\and M.~Schultheis\orcit{0000-0002-6590-1657}\inst{\ref{inst:0013}}
\and E.~Sciacca\orcit{0000-0002-5574-2787}\inst{\ref{inst:0131}}
\and D.~S\'{e}gransan\orcit{0000-0003-2355-8034}\inst{\ref{inst:0016}}
\and M.~Semczuk\orcit{0000-0002-8191-8918}\inst{\ref{inst:0017},\ref{inst:0024},\ref{inst:0018}}
\and E.~Serpell\orcit{0009-0005-2537-1793}\inst{\ref{inst:0569}}
\and S.~Shahaf\orcit{0000-0001-9298-8068}\inst{\ref{inst:0570}}
\and A.~Siebert\orcit{0000-0001-8059-2840}\inst{\ref{inst:0136},\ref{inst:0572}}
\and L.~Siltala\orcit{0000-0002-6938-794X}\inst{\ref{inst:0142},\ref{inst:0574}}
\and E.~Slezak\inst{\ref{inst:0013}}
\and R.L.~Smart\orcit{0000-0002-4424-4766}\inst{\ref{inst:0042},\ref{inst:0185}}
\and O.N.~Snaith\orcit{0000-0003-1414-1296}\inst{\ref{inst:0251},\ref{inst:0579},\ref{inst:0580}}
\and E.~Solano\orcit{0000-0003-1885-5130}\inst{\ref{inst:0359}}
\and T.~Soler-Terricabras\orcit{0009-0004-1989-9754}\inst{\ref{inst:0017},\ref{inst:0024},\ref{inst:0018}}
\and F.~Solitro\inst{\ref{inst:0072}}
\and D.~Souami\orcit{0000-0003-4058-0815}\inst{\ref{inst:0008},\ref{inst:0587}}
\and F.~Spoto\orcit{0000-0001-7319-5847}\inst{\ref{inst:0588}}
\and L.A.~Squillante\orcit{0009-0007-6460-9279}\inst{\ref{inst:0072}}
\and I.A.~Steele\orcit{0000-0001-8397-5759}\inst{\ref{inst:0428}}
\and H.~Steidelm\"{u}ller\inst{\ref{inst:0020}}
\and M.~Stuhlinger\inst{\ref{inst:0101}}
\and L.~Szabados\orcit{0000-0002-2046-4131}\inst{\ref{inst:0162}}
\and M.~Szil\'{a}gyi\orcit{0000-0002-3648-433X}\inst{\ref{inst:0162}}
\and F.~Taris\inst{\ref{inst:0088}}
\and M.B.~Taylor\orcit{0000-0002-4209-1479}\inst{\ref{inst:0596}}
\and R.~Teixeira\orcit{0000-0002-6806-6626}\inst{\ref{inst:0287}}
\and T.~Tepper-Garcia\orcit{0000-0002-1081-883X}\inst{\ref{inst:0219}}
\and W.~Thuillot\orcit{0000-0002-5203-6932}\inst{\ref{inst:0088}}
\and L.~Tolomei\orcit{0000-0002-3541-3230}\inst{\ref{inst:0072}}
\and N.~Tonello\orcit{0000-0003-0550-1667}\inst{\ref{inst:0345}}
\and F.~Torra\orcit{0000-0002-8429-299X}\inst{\ref{inst:0110},\ref{inst:0017},\ref{inst:0018}}
\and G.~Torralba Elipe\orcit{0000-0001-8738-194X}\inst{\ref{inst:0111},\ref{inst:0606},\ref{inst:0112}}
\and M.~Trabucchi\orcit{0000-0002-1429-2388}\inst{\ref{inst:0194},\ref{inst:0002},\ref{inst:0016}}
\and E.~Trentin\orcit{0000-0002-3899-566X}\inst{\ref{inst:0285}}
\and M.~Tsantaki\orcit{0000-0002-0552-2313}\inst{\ref{inst:0027}}
\and C.~Turon\orcit{0000-0003-1236-5157}\inst{\ref{inst:0008}}
\and A.~Ulla\orcit{0000-0001-6424-5005}\inst{\ref{inst:0614},\ref{inst:0615}}
\and N.~Unger\orcit{0000-0003-3993-7127}\inst{\ref{inst:0016}}
\and M.~van Leeuwen\orcit{0000-0001-9698-2392}\inst{\ref{inst:0015}}
\and O.~Vanel\orcit{0000-0002-7898-0454}\inst{\ref{inst:0007},\ref{inst:0008}}
\and A.~Vecchiato\orcit{0000-0003-1399-5556}\inst{\ref{inst:0042}}
\and M.~Dirk\orcit{0009-0000-5181-7924}\inst{\ref{inst:0621},\ref{inst:0042}}
\and D.~Vicente\orcit{0000-0002-1584-1182}\inst{\ref{inst:0345}}
\and E.~Villar\orcit{0009-0004-9526-4224}\inst{\ref{inst:0114},\ref{inst:0017},\ref{inst:0018}}
\and S.~Voutsinas\inst{\ref{inst:0106}}
\and M.~Weiler\inst{\ref{inst:0018},\ref{inst:0017},\ref{inst:0024}}
\and M.~Wicker\orcit{0009-0006-7642-0943}\inst{\ref{inst:0393}}
\and \L{}.~Wyrzykowski\orcit{0000-0002-9658-6151}\inst{\ref{inst:0393},\ref{inst:0633}}
\and A.~Yoldas\inst{\ref{inst:0015}}
\and S.~Zalma\orcit{0009-0000-5991-8113}\inst{\ref{inst:0013}}
\and J.~Zorec\orcit{0000-0003-1257-6915}\inst{\ref{inst:0636}}
\and S.~Zucker\orcit{0000-0003-3173-3138}\inst{\ref{inst:0637},\ref{inst:0316}}
\and A.~\v{Z}upi\'{c}\orcit{0009-0002-0811-2931}\inst{\ref{inst:0111},\ref{inst:0112}}
}
\institute{
\and Leiden Observatory, Leiden University, Einsteinweg 55, 2333 CC Leiden, The Netherlands\label{inst:0001}
\and INAF - Osservatorio astronomico di Padova, Vicolo Osservatorio 5, 35122 Padova, Italy\label{inst:0002}
\and European Space Agency (ESA), European Space Astronomy Centre (ESAC), Camino bajo del Castillo, s/n, 28692 Villanueva de la Ca\~{n}ada, 28692 Madrid, Spain\label{inst:0003}
\and European Space Agency (ESA), European Space Research and Technology Centre (ESTEC), Keplerlaan 1, 2201AZ Noordwijk, The Netherlands\label{inst:0004}
\and Department of Theoretical Physics and Astrophysics, Faculty of Science, Masaryk University, Kotl\'{a}\v{r}sk\'{a} 2, 611 37 Brno, Czechia\label{inst:0005}
\and UNIDIA, Observatoire de Paris, Universit\'{e} PSL, CNRS, 5 Place Jules Janssen, 92190 Meudon, France\label{inst:0007}
\and LIRA, Observatoire de Paris, Universit\'{e} PSL, Sorbonne Universit\'{e}, Universit\'{e} Paris Cit\'{e}, CY Cergy Paris Universit\'{e}, CNRS, 5 Place Jules Janssen, 92190 Meudon, France\label{inst:0008}
\and Univ. Grenoble Alpes, CNRS, IPAG, 38000 Grenoble, France\label{inst:0009}
\and CNES Centre Spatial de Toulouse, 18 avenue Edouard Belin, 31401 Toulouse Cedex 9, France\label{inst:0011}
\and Astronomisches Rechen-Institut, Zentrum f\"{u}r Astronomie der Universit\"{a}t Heidelberg, M\"{o}nchhofstr. 12-14, 69120 Heidelberg, Germany\label{inst:0012}
\and Universit\'{e} C\^{o}te d'Azur, Observatoire de la C\^{o}te d'Azur, CNRS, Laboratoire Lagrange, Bd de l'Observatoire, CS 34229, 06304 Nice Cedex 4, France\label{inst:0013}
\and Laboratoire d'astrophysique de Bordeaux, Univ. Bordeaux, CNRS, B18N, all{\'e}e Geoffroy Saint-Hilaire, 33615 Pessac, France\label{inst:0014}
\and Institute of Astronomy, University of Cambridge, Madingley Road, Cambridge CB3 0HA, United Kingdom\label{inst:0015}
\and Department of Astronomy, University of Geneva, Chemin Pegasi 51, 1290 Versoix, Switzerland\label{inst:0016}
\and Institut de Ci\`{e}ncies del Cosmos (ICCUB), Universitat  de  Barcelona  (UB), Mart\'{i} i  Franqu\`{e}s  1, 08028 Barcelona, Spain\label{inst:0017}
\and Institut d'Estudis Espacials de Catalunya (IEEC), c. Esteve Terradas 1, 08860 Castelldefels (Barcelona), Spain\label{inst:0018}
\and Institut d'Estudis Catalans (IEC), c. del Carme 47, 08001 Barcelona, Spain\label{inst:0019}
\and Lohrmann Observatory, Technische Universit\"{a}t Dresden, Mommsenstra{\ss}e 13, 01062 Dresden, Germany\label{inst:0020}
\and Lund Observatory, Division of Astrophysics, Department of Physics, Lund University, Box 118, 22100 Lund, Sweden\label{inst:0022}
\and Departament de F\'{i}sica Qu\`{a}ntica i Astrof\'{i}sica (FQA), Universitat de Barcelona (UB), c. Mart\'{i} i Franqu\`{e}s 1, 08028 Barcelona, Spain\label{inst:0024}
\and INAF - Osservatorio Astrofisico di Arcetri, Largo Enrico Fermi 5, 50125 Firenze, Italy\label{inst:0027}
\and Nicolaus Copernicus Astronomical Center, Polish Academy of Sciences, ul. Bartycka 18, 00-716 Warsaw, Poland\label{inst:0030}
\and Telespazio UK S.L. for European Space Agency (ESA), European Space Astronomy Centre (ESAC), Camino bajo del Castillo, s/n, 28692 Villanueva de la Ca\~{n}ada, 28692 Madrid, Spain\label{inst:0034}
\and Institute of Astronomy, KU Leuven, Celestijnenlaan 200D, 3001 Leuven, Belgium\label{inst:0036}
\and Department of Astrophysics/IMAPP, Radboud University, P.O.Box 9010, 6500 GL Nijmegen, The Netherlands\label{inst:0037}
\and Max Planck Institute for Astronomy, K\"{o}nigstuhl 17, 69117 Heidelberg, Germany\label{inst:0038}
\and Mullard Space Science Laboratory, University College London, Holmbury St Mary, Dorking, Surrey RH5 6NT, United Kingdom\label{inst:0041}
\and INAF - Osservatorio Astrofisico di Torino, via Osservatorio 20, 10025 Pino Torinese (TO), Italy\label{inst:0042}
\and European Space Agency (ESA, retired), European Space Research and Technology Centre (ESTEC), Keplerlaan 1, 2201AZ Noordwijk, The Netherlands\label{inst:0044}
\and Shanghai Astronomical Observatory, Chinese Academy of Sciences, 80 Nandan Road, Shanghai 200030, People's Republic of China\label{inst:0047}
\and Deutsches Zentrum f\"{u}r Astrophysik, Postplatz 1, 02826 G\"{o}rlitz, Germany\label{inst:0053}
\and Royal Observatory of Belgium, Ringlaan 3, 1180 Brussels, Belgium\label{inst:0055}
\and DAPCOM Data Services, Vilabella, 5-7, 08500 Vic, Barcelona, Spain\label{inst:0056}
\and INAF - Osservatorio Astronomico di Roma, Via Frascati 33, 00078 Monte Porzio Catone (Roma), Italy\label{inst:0066}
\and Observational Astrophysics, Division of Astronomy and Space Physics, Department of Physics and Astronomy, Uppsala University, Box 524, 751 20 Uppsala, Sweden\label{inst:0068}
\and ALTEC S.p.a, Corso Marche, 79,10146 Torino, Italy\label{inst:0072}
\and Sednai S\`{a}rl, Geneva, Switzerland\label{inst:0073}
\and Department of Astronomy, University of Geneva, Chemin d'Ecogia 16, 1290 Versoix, Switzerland\label{inst:0074}
\and Gaia DPAC Project Office, ESAC, Camino bajo del Castillo, s/n, Urbanizaci\'{o}n Villafranca del Castillo, Villanueva de la Ca\~{n}ada, 28692 Madrid, Spain\label{inst:0081}
\and LTE, Observatoire de Paris, Universit\'{e} PSL, Sorbonne Universit\'{e}, Universit\'{e} de Lille, LNE, CNRS, 61 avenue de l'Observatoire, Paris, 75014, France\label{inst:0088}
\and INAF - Osservatorio di Astrofisica e Scienza dello Spazio di Bologna, via Piero Gobetti 93/3, 40129 Bologna, Italy\label{inst:0094}
\and Serco Gesti\'{o}n de Negocios for European Space Agency (ESA), European Space Astronomy Centre (ESAC), Camino bajo del Castillo, s/n, 28692 Villanueva de la Ca\~{n}ada, 28692 Madrid, Spain\label{inst:0101}
\and CRAAG - Centre de Recherche en Astronomie, Astrophysique et G\'{e}ophysique, Route de l'Observatoire Bp 63 Bouzareah 16340 Algiers, Algeria\label{inst:0103}
\and Institut d'Astrophysique et de G\'{e}ophysique, Universit\'{e} de Li\`{e}ge, 19c, All\'{e}e du 6 Ao\^{u}t, B-4000 Li\`{e}ge, Belgium\label{inst:0104}
\and Research Center in Applied Mathematics, CRMA. Sidi Abdellah Scientific and Technological Hub, Algeria\label{inst:0105}
\and Institute for Astronomy, University of Edinburgh, Royal Observatory, Blackford Hill, Edinburgh EH9 3HJ, United Kingdom\label{inst:0106}
\and Starion for European Space Agency (ESA), European Space Astronomy Centre (ESAC), Camino bajo del Castillo, s/n, 28692 Villanueva de la Ca\~{n}ada, 28692 Madrid, Spain\label{inst:0110}
\and Universidade da Coru\~{n}a (UDC), Department of Computer Science and Information Technologies, Campus de Elvi\~{n}a s/n, 15071, A Coru\~{n}a, Galicia, Spain\label{inst:0111}
\and CIGUS CITIC, Centre for Information and Communications Technologies Research, Universidade da Coru\~{n}a, Campus de Elvi\~{n}a s/n, 15071 A Coru\~{n}a, Galicia, Spain\label{inst:0112}
\and ATG Europe for European Space Agency (ESA), European Space Astronomy Centre (ESAC), Camino bajo del Castillo, s/n, 28692 Villanueva de la Ca\~{n}ada, 28692 Madrid, Spain\label{inst:0114}
\and Department of Physics, Section of Astrophysics, Astronomy and Mechanics, National and Kapodistrian University of Athens, University Campus Zografos, GR 15784, Athens, Greece\label{inst:0120}
\and Donald Bren School of Information and Computer Sciences, University of California, Irvine, CA 92697, USA\label{inst:0129}
\and Instituto de Astrof\'{i}sica e Ci\^{e}ncias do Espa\c{c}o, Faculdade de Ci\^{e}ncias, Universidade de Lisboa, Campo Grande, 1749-016 Lisboa, Portugal\label{inst:0130}
\and INAF - Osservatorio Astrofisico di Catania, via S. Sofia 78, 95123 Catania, Italy\label{inst:0131}
\and Dipartimento di Fisica e Astronomia "Ettore Majorana", Universit\`{a} di Catania, Via S. Sofia 64, 95123 Catania, Italy\label{inst:0132}
\and Aurora Technology for European Space Agency (ESA), European Space Astronomy Centre (ESAC), Camino bajo del Castillo, s/n, 28692 Villanueva de la Ca\~{n}ada, 28692 Madrid, Spain\label{inst:0135}
\and Universit\'{e} de Strasbourg, CNRS, Observatoire astronomique de Strasbourg, UMR 7550,  11 rue de l'Universit\'{e}, 67000 Strasbourg, France\label{inst:0136}
\and Space Science Data Center - ASI, Via del Politecnico SNC, 00133 Roma, Italy\label{inst:0138}
\and Universidade de Lisboa - Faculdade de Ci\^{e}ncias, Campo Grande, 1749-016 Lisboa, Portugal\label{inst:0139}
\and LIP, Laboratory for Instrumentation and Experimental Particle Physics, Av. Prof. Gama Pinto 2, Lisbon 1649-003, Portugal\label{inst:0140}
\and Department of Physics, University of Helsinki, P.O. Box 64, 00014 Helsinki, Finland\label{inst:0142}
\and Finnish Geospatial Research Institute FGI, Vuorimiehentie 5, 02150 Espoo, Finland\label{inst:0143}
\and Universit\'{e} Marie et Louis Pasteur, CNRS, Observatoire des Sciences de l’Univers THETA Franche-Comt\'{e} Bourgogne, Institut UTINAM, Observatoire de Besan\c{c}on, BP~1615, 25010 Besan\c{c}on Cedex, France\label{inst:0151}
\and HE Space Operations BV for European Space Agency (ESA), European Space Research and Technology Centre (ESTEC), Keplerlaan 1, 2201AZ Noordwijk, The Netherlands\label{inst:0152}
\and Dpto. de Inteligencia Artificial, UNED, c/ Juan del Rosal 16, 28040 Madrid, Spain\label{inst:0153}
\and Institut d'Astronomie et d'Astrophysique, Universit\'{e} Libre de Bruxelles CP 226, Avenue Franklin Roosevelt 50, 1050 Brussels, Belgium\label{inst:0154}
\and Brussels Laboratory of the Universe (BLU-ULB), Universit\'{e} libre de Bruxelles, Brussels, Belgium\label{inst:0155}
\and Aurora Technology for European Space Agency (ESA), European Space Astronomy Centre (ESAC), Camino bajo del Castillo, s/n, 28692 Villanueva de la Ca\~{n}ada, 28692 Madrid, Spain\label{inst:0158}
\and Leibniz Institute for Astrophysics Potsdam (AIP), An der Sternwarte 16, 14482 Potsdam, Germany\label{inst:0159}
\and Institute of Astronomy and Physics, Inner Mongolia University, Hohhot 010021, People's Republic of China\label{inst:0160}
\and Konkoly Observatory, HUN-REN Research Centre for Astronomy and Earth Sciences, MTA Centre of Excellence, H-1121, Konkoly Thege Mikl\'os \'ut 15-17, Budapest, Hungary\label{inst:0162}
\and University of Vienna, Department of Astrophysics, T\"{u}rkenschanzstra{\ss}e 17, A1180 Vienna, Austria\label{inst:0163}
\and Universidad Complutense de Madrid, Av. Complutense, s/n, Moncloa - Aravaca, 28040 Madrid, Spain\label{inst:0164}
\and Main Astronomical Observatory, National  Academy of Sciences of Ukraine, 27 Akademika Zabolotnoho St, 03143 Kyiv, Ukraine\label{inst:0167}
\and Institute of Astronomy, V.N.Karazin Kharkiv National University, Svobody sq. 4, 61022, Kharkiv, Ukraine\label{inst:0168}
\and CENTRA - Centro de Astrof\'{i}sica e Gravita\c{c}\~{a}o, IST, Universidade de Lisboa, 1049-001 Lisboa, Portugal\label{inst:0172}
\and Institut f\"ur Astrophysik und Geophysik, Georg-August-Universit\"at G\"ottingen, Friedrich-Hund-Platz 1, 37077 G\"ottingen, Germany\label{inst:0180}
\and Centre for Astrophysics Research, University of Hertfordshire, College Lane, AL10 9AB, Hatfield, United Kingdom\label{inst:0185}
\and Department of Physics and Astronomy G. Galilei, University of Padova, Vicolo dell'Osservatorio 3, 35122, Padova, Italy\label{inst:0194}
\and School of Physics and Astronomy, University of Leicester, University Road, Leicester LE1 7RH, United Kingdom\label{inst:0197}
\and Astrophysics Group, Cavendish Laboratory, University of Cambridge, JJ Thomson Avenue, Cambridge CB3 0HE, United Kingdom\label{inst:0201}
\and Department of Physics, Bar-Ilan University, Ramat Gan 5290002, Israel\label{inst:0202}
\and Thales Services for CNES Centre Spatial de Toulouse, 18 avenue Edouard Belin, 31401 Toulouse Cedex 9, France\label{inst:0204}
\and Telespazio for CNES Centre Spatial de Toulouse, 18 avenue Edouard Belin, 31401 Toulouse Cedex 9, France\label{inst:0205}
\and National Observatory of Athens, I. Metaxa and Vas. Pavlou, Palaia Penteli, 15236 Athens, Greece\label{inst:0207}
\and University of Turin, Department of Physics, Via Pietro Giuria 1, 10125 Torino, Italy\label{inst:0210}
\and University of Maryland, College Park, MD, USA\label{inst:0216}
\and EURIX S.r.l., Corso Vittorio Emanuele II 61, 10128, Torino, Italy\label{inst:0217}
\and Institute of Physics, Ecole Polytechnique F\'ed\'erale de Lausanne (EPFL), Observatoire de Sauverny, 1290 Versoix, Switzerland\label{inst:0218}
\and Sydney Institute for Astronomy, School of Physics, University of Sydney, NSW 2006, Australia\label{inst:0219}
\and bombrunbecker GmbH, Bergstr. 6, 69120 Heidelberg, Germany\label{inst:0225}
\and SSC Space for European Space Agency (ESA), European Space Astronomy Centre (ESAC), Camino bajo del Castillo, s/n, 28692 Villanueva de la Ca\~{n}ada, 28692 Madrid, Spain\label{inst:0238}
\and University of Turin, Department of Computer Sciences, Corso Svizzera 185, 10149 Torino, Italy\label{inst:0241}
\and Dpto. de Matem\'{a}tica Aplicada y Ciencias de la Computaci\'{o}n, Univ. de Cantabria, ETS Ingenieros de Caminos, Canales y Puertos, Avda. de los Castros s/n, 39005 Santander, Spain\label{inst:0245}
\and DIO, Observatoire de Paris, Universit\'{e} PSL, CNRS, 61 avenue de
l'Observatoire, 75014 Paris, France\label{inst:0246}
\and Monash University, 10 College Walk, Monash University, Clayton, VIC 3800, Australia\label{inst:0249}
\and Center for Computational Astrophysics, Flatiron Institute, 162 Fifth Ave, New York, NY 10010, USA\label{inst:0250}
\and GEPI, Observatoire de Paris, Universit\'{e} PSL, CNRS, 5 Place Jules Janssen, 92190 Meudon, France\label{inst:0251}
\and IRA, Medicina Radio Astronomical Station, INAF, Via Fiorentina 3513, 40059, Medicina (BO), Italy\label{inst:0256}
\and Universidad Andres Bello, Facultad de Ciencias Exactas, Departamento de Ciencias F\'{\i}sicas - Instituto de Astrof\'{\i}sica, Fernandez Concha 700, Las Condes, Santiago, Chile\label{inst:0260}
\and Centre d’Etudes et de Recherche de Grasse (CERGA), ACRI-ST, Avenue Nicolas Copernic, Grasse, 06130, Provence-Alpes-C\^{o}te-d’Azur, France\label{inst:0273}
\and University of Turin, Mathematical Department "G.Peano", Via Carlo Alberto 10, 10123 Torino, Italy\label{inst:0275}
\and HE Space Operations BV for European Space Agency (ESA), European Space Astronomy Centre (ESAC), Camino bajo del Castillo, s/n, 28692 Villanueva de la Ca\~{n}ada, 28692 Madrid, Spain\label{inst:0276}
\and Department of Physics and Astronomy, Johns Hopkins University, Baltimore, MD 21218, USA\label{inst:0277}
\and University of Antwerp, Onderzoeksgroep Toegepaste Wiskunde, Middelheimlaan 1, 2020 Antwerp, Belgium\label{inst:0281}
\and INAF - Osservatorio Astronomico di Capodimonte, Via Moiariello 16, 80131, Napoli, Italy\label{inst:0285}
\and Istituto Nazionale di Fisica Nucleare (INFN) -- Sezione di Napoli, Complesso Universitario di Monte Sant'Angelo, Edificio G, Via Cinthia, 80126 Napoli, Italy\label{inst:0286}
\and Instituto de Astronomia, Geof\`{i}sica e Ci\^{e}ncias Atmosf\'{e}ricas, Universidade de S\~{a}o Paulo, Rua do Mat\~{a}o, 1226, Cidade Universitaria, 05508-900 S\~{a}o Paulo, SP, Brazil\label{inst:0287}
\and State Secretariat for Education, Research and Innovation (SERI), Switzerland\label{inst:0301}
\and Department of Astronomy, California Institute of Technology, 1200 E. California Blvd., Pasadena, CA 91125, USA\label{inst:0307}
\and Department of Astrophysics, American Museum of Natural History, New York, NY, USA\label{inst:0315}
\and School of Physics and Astronomy, Tel Aviv University, Tel Aviv 6997801, Israel\label{inst:0316}
\and Dipartimento di Fisica "Ettore Pancini'', Universit\`{a} di Napoli Federico II, Via Cintia 80126, Naples, Italy\label{inst:0317}
\and Ru{\dj}er Bo\v{s}kovi\'{c} Institute, Bijeni\v{c}ka cesta 54, 10000 Zagreb, Croatia\label{inst:0318}
\and Finnish Centre for Astronomy with ESO, University of Turku, FI-20014 Turku, Finland\label{inst:0320}
\and Universit\'{e} C\^{o}te d'Azur, Observatoire de la C\^{o}te d'Azur, CNRS, Laboratoire G\'{e}oazur, Bd de l'Observatoire, CS 34229, 06304 Nice Cedex 4, France\label{inst:0324}
\and IMCCE, Observatoire de Paris, Universit\'{e} PSL, CNRS, Sorbonne Universit{\'e}, Univ. Lille, 77 av. Denfert-Rochereau, 75014 Paris, France\label{inst:0325}
\and Forest, Nature and Landscape Unit, KU Leuven, Celestijnenlaan 200E, 3001 Leuven-Heverlee, Belgium\label{inst:0334}
\and Istituto di Astrofisica e Planetologia Spaziali, Istituto Nazionale di Astrofisica, via del Fosso del Cavaliere, 100, Rome, Italy\label{inst:0335}
\and Institute of Astrophysics, FORTH, Crete, Greece\label{inst:0344}
\and Barcelona Supercomputing Center (BSC), Pla\c{c}a Eusebi G\"{u}ell 1-3, 08034-Barcelona, Spain\label{inst:0345}
\and Center for Astrophysics and Cosmology, University of Nova Gorica, Vipavska 13, 5000 Nova Gorica, Slovenia\label{inst:0347}
\and Escola de Enxe\~{n}ar\'{i}a de Telecomunicaci\'{o}n, Universidade de Vigo, Campus Lagoas-Marcosende, 36310 Vigo, Galicia, Spain\label{inst:0350}
\and Asteroid Engineering Laboratory, Lule\aa{} University of Technology, Box 848, 981 28 Kiruna, Sweden\label{inst:0353}
\and Departamento de Astrof\'{i}sica, Centro de Astrobiolog\'{i}a (CSIC-INTA), ESA-ESAC. Camino Bajo del Castillo s/n. 28692 Villanueva de la Ca\~{n}ada, Madrid, Spain\label{inst:0359}
\and Kapteyn Astronomical Institute, University of Groningen, Landleven 12, 9747 AD Groningen, The Netherlands\label{inst:0363}
\and IAC - Instituto de Astrofisica de Canarias, Via L\'{a}ctea s/n, 38200 La Laguna S.C., Tenerife, Spain\label{inst:0364}
\and Department of Astrophysics, University of La Laguna, Via L\'{a}ctea s/n, 38200 La Laguna S.C., Tenerife, Spain\label{inst:0365}
\and Millennium Institute of Astrophysics, Nuncio Monse\~{n}or Sotero Sanz 100, Of. 104, Providencia, Santiago, Chile\label{inst:0371}
\and French-Chilean Laboratory for Astronomy, IRL 3386, CNRS and U. de Chile, Casilla 36-D, Santiago, Chile\label{inst:0385}
\and Las Cumbres Observatory, 6740 Cortona Drive Suite 102, Goleta, CA 93117, USA\label{inst:0392}
\and Astronomical Observatory, University of Warsaw, Al. Ujazdowskie 4, 00-478 Warszawa, Poland\label{inst:0393}
\and SYRTE, Observatoire de Paris, Universit\'{e} PSL, CNRS, Sorbonne Universit\'{e}, LNE, 61 avenue de l'Observatoire 75014 Paris, France\label{inst:0395}
\and Kavli IPMU (WPI), UTIAS, The University of Tokyo, Kashiwa, Chiba 277-8583, Japan\label{inst:0398}
\and Universit\'{e} Rennes, CNRS, IPR (Institut de Physique de Rennes) - UMR 6251, 35000 Rennes, France\label{inst:0402}
\and University of Chinese Academy of Sciences, No.19(A) Yuquan Road, Shijingshan District, Beijing 100049, People's Republic of China\label{inst:0411}
\and Department of Experimental Physics, Institute of Physics, University of Szeged, D\'{o}m t\'{e}r 9, 6720 Szeged, Hungary\label{inst:0419}
\and Astrophysics Research Institute, Liverpool John Moores University, 146 Brownlow Hill, Liverpool L3 5RF, United Kingdom\label{inst:0428}
\and Institut f\"{u}r Theoretische Astrophysik, Zentrum f\"{u}r Astronomie der Universit\"{a}t Heidelberg, M\"{o}nchhofstr. 12-14, 69120 Heidelberg, Germany\label{inst:0432}
\and Institut de Recherche en Astrophysique et Plan\'{e}tologie (IRAP), CNRS, CNES, Universit\'{e} de Toulouse, France\label{inst:0435}
\and Quasar Science Resources, S.L. for European Space Agency (ESA), European Space Astronomy Centre (ESAC), Camino bajo del Castillo, s/n, 28692 Villanueva de la Ca\~{n}ada, 28692 Madrid, Spain\label{inst:0445}
\and Astronomical Institute, Faculty of Mathematics and Physics, Charles University, V Hole\v{s}ovi\v{c}k{\'a}ch 2, 180 00 Prague, Czech Republic\label{inst:0449}
\and ELTE E\"{o}tv\"{o}s Lor\'and University, Gothard Astrophysical Observatory, 9700, Szombathely, Szent Imre H. st. 112, Hungary\label{inst:0453}
\and SII for CNES Centre Spatial de Toulouse, 18 avenue Edouard Belin, 31401 Toulouse Cedex 9, France\label{inst:0456}
\and Institute of Physics and Astronomy, ELTE E\"{o}tv\"{o}s Lor\'and University, H-1117, P\'azm\'any P\'eter s\'et\'any 1A, Budapest, Hungary\label{inst:0463}
\and Dribia Data Research S.L., Pg. de Gr\`acia, 55, 3r 4a, 08007 Barcelona\label{inst:0466}
\and Departamento de F\'{i}sica, Universidad T\'{e}cnica Federico Santa Mar\'{i}a, Vicu\~{n}a Mackenna 3939, San Joaqu\'{i}n, Santiago de Chile, Chile\label{inst:0482}
\and Department of Computer Science and Applied Mathematics, Weizmann Institute of Science, Rehovot 7610001, Israel\label{inst:0488}
\and F.R.S.-FNRS, Rue d'Egmont 5, 1000 Brussels, Belgium\label{inst:0515}
\and Villanova University, Department of Astrophysics and Planetary Science, 800 E Lancaster Avenue, Villanova PA 19085, USA\label{inst:0517}
\and INAF - Osservatorio Astronomico di Brera, via E. Bianchi, 46, 23807 Merate (LC), Italy\label{inst:0519}
\and National Astronomical Observatory of Japan, 2-21-1 Osawa, Mitaka, Tokyo 181-8588, Japan\label{inst:0521}
\and Department of Basic Neuroscience, University of Geneva, Geneva, Switzerland\label{inst:0540}
\and Departamento de F\'{\i}sica, Ingenier\'{\i}a de Sistemas y Teor\'{\i}a de la Se\~{n}al, Universidad de Alicante, Carr. San Vicente del Raspeig, s/n, 03690 San Vicente del Raspeig, Alicante, Spain\label{inst:0557}
\and Telespazio Germany for European Space Agency (ESA), European Space Operations Centre (ESOC), Robert-Bosch Strasse 5, 64293 Darmstadt, Germany\label{inst:0569}
\and Department of Particle Physics and Astrophysics, Weizmann Institute of Science, Rehovot 7610001, Israel\label{inst:0570}
\and Centre de Donn\'{e}es Astronomique de Strasbourg, Strasbourg, France\label{inst:0572}
\and Department of Systems Innovation, University of Tokyo, Tokyo, 113-8656, Japan\label{inst:0574}
\and Research Software Engineering, Newcastle University, Newcastle upon Tyne,  NE4 5TG, England, United Kingdom\label{inst:0579}
\and Astrophysics Group, Department of Physics and Astronomy, University of Exeter, Exeter EX4 4QL, United Kingdom\label{inst:0580}
\and naXys, Department of Mathematics, University of Namur, Rue de Bruxelles 61, 5000 Namur, Belgium\label{inst:0587}
\and Harvard-Smithsonian Center for Astrophysics, 60 Garden St., MS 15, Cambridge, MA 02138, USA\label{inst:0588}
\and H H Wills Physics Laboratory, University of Bristol, Tyndall Avenue, Bristol BS8 1TL, United Kingdom\label{inst:0596}
\and Escuela Superior de Ingenier\'{i}a y Tecnolog\'{i}a - Universidad Internacional de la Rioja, Spain\label{inst:0606}
\and Applied Physics Department, Universidade de Vigo, 36310 Vigo, Spain\label{inst:0614}
\and Centro de Investigaci\~{o}n Mari\~{n}a, Universidade de Vigo, CIM/GEOMA, 36310 Vigo, Galicia, Spain\label{inst:0615}
\and University of Hertfordshire, Hertfordshire, United Kingdom\label{inst:0621}
\and Astrophysics Division, National Centre for Nuclear Research, Pasteura 7, 02-093, Warsaw, Poland\label{inst:0633}
\and Sorbonne Universit\'{e}, CNRS, UMR7095, Institut d'Astrophysique de Paris, 98bis bd. Arago, 75014 Paris, France\label{inst:0636}
\and Department of Earth and Planetary Sciences, Tel Aviv University, Tel Aviv 6997801, Israel\label{inst:0637}
}
\vfill

\date{Received ; accepted }

\abstract{We present the fourth \gaia data release, \gdr{4}, consisting of astrometry, photometry, and radial velocities, as well as all astrometric, photometric, and spectroscopic time series data for $2.8$ billion sources brighter than $G\sim23$. A high-quality curated subset of $2$ billion sources with consolidated source parameters is included.}
{A summary of the contents of \gdr{4} is presented, aimed at orienting the user toward the data products of interest to their science case.}
{The raw data collected by {\gaia} during the first 66 months of the survey have been processed by the {\gaia} Data Processing and Analysis Consortium to produce this fourth data release.}
{The astrometric and broad-band photometric surveys achieve formal uncertainties compatible with pre-launch predictions. The radial velocity survey contains 250 million entries to $\grvs\sim16$, of which 85 million are considered reliable. Among the 33 million non-single star catalogue entries are thousands of potential exoplanets and substellar companions. Low resolution spectrophotometry for $1.8$ billion sources out to $\gmag\sim21$ enables the determination of one billion stellar atmospheric and evolution parameters, while the radial velocity spectrometer spectra allow measuring abundances of 21 chemical species for several million stars. Among 281 million sources considered variable, 27 million are grouped into 36 variability types characterised in detail. Five million quasar and eight million galaxy candidates are presented, including their redshifts and morphological parameters. Amid the 437 thousand solar system objects are comets, natural satellites, and Kuiper Belt Objects. Reflectance spectra are presented for 100 thousands objects and spin period, pole orientation, and shape parameters are determined for 55 thousand asteroids.}
{\gdr{4} is the nominal mission release and the first to contain all data products originally foreseen, along with new products: astrometry and photometry in selected crowded fields; a deeper analysis of the immediate surroundings of each source; and images of diffuse light around bright stars.}


\maketitle
\nolinenumbers

\titlerunning{\gaia Data Release 4: Summary} 
\authorrunning{Gaia Collaboration}

\section{Introduction}
\label{sec:intro}

The \gaia mission \citep{2016A&A...595A...1G} was originally envisioned as a five year survey \citep{2001A&A...369..339P}, referred to as the nominal mission. \gaia in fact completed $10.5$ years of observations between July 2014 and January 2025. \gaia Data Release 4 (DR4), presented in this paper, is the first principal data release in that it contains all originally planned data products (and more) based on $5.5$ years of observations, covering the nominal mission lifetime. \gdr{4} is also the first release to contain all the data that underpins the \gaia catalogue, namely time series astrometry, photometry, radial velocities, blue and red prism photometer spectra, radial velocity spectrometer spectra, and the images from which the astrometry and $G$-band photometry are extracted. This vast collection of epoch data will be a treasure trove of discovery for a wide variety of physical phenomena associated with (possibly irregular) periodic variations in the time series data. Examples of objects to be discovered and/or studied in detail are: stars with variable brightness or variable spectral energy distributions (SEDs); binaries or higher order multiple systems; exoplanets and substellar-mass companions; compact companions such as black holes; and variable active galactic nuclei. The study of outliers in the time series data may uncover many interesting or unexpected phenomena.

The doubling of the time baseline of the observations as compared to \gdr{3} \citep{2023A&A...674A...1G} leads to increases in precision by factors of $\sqrt{2}$ and $2\sqrt{2}$ for parallaxes and proper motions, respectively, thus greatly expanding the volume over which precision phase space studies of the Milky Way can be done. A further boost is given by the significantly deeper radial velocity (RV) survey, now going out to the faint limit of radial velocity spectrometer (RVS) at $\grvs\sim16$. In a major change, with \gdr{4} for the first time the complete source list is released, comprising $2.8$ billion sources, together with many data quality indicators, to help the user select the best subsamples for their science case. The release also contains a high-quality list of 2 billion sources with a curated set of astrometric, photometric, spectroscopic, and astrophysical parameters.

Highlights of the performance verification papers that accompany \gdr{4} include the publication of 8300 candidate exoplanets that probe the under-explored parameter space of Jupiter mass planets at $\sim2000$ day orbital periods; the discovery 23 new dormant black holes, and a direct measurement with parallaxes of the 3D structure of the Large Magellanic Cloud. \gdr{4} will be a transformative release for science ranging from the solar system, to the Milky Way, to the distant universe, even when viewed against the astronomical revolution already realised through previous \gaia data releases.

\begin{figure*}
    \centering
    \includegraphics[width=\textwidth]{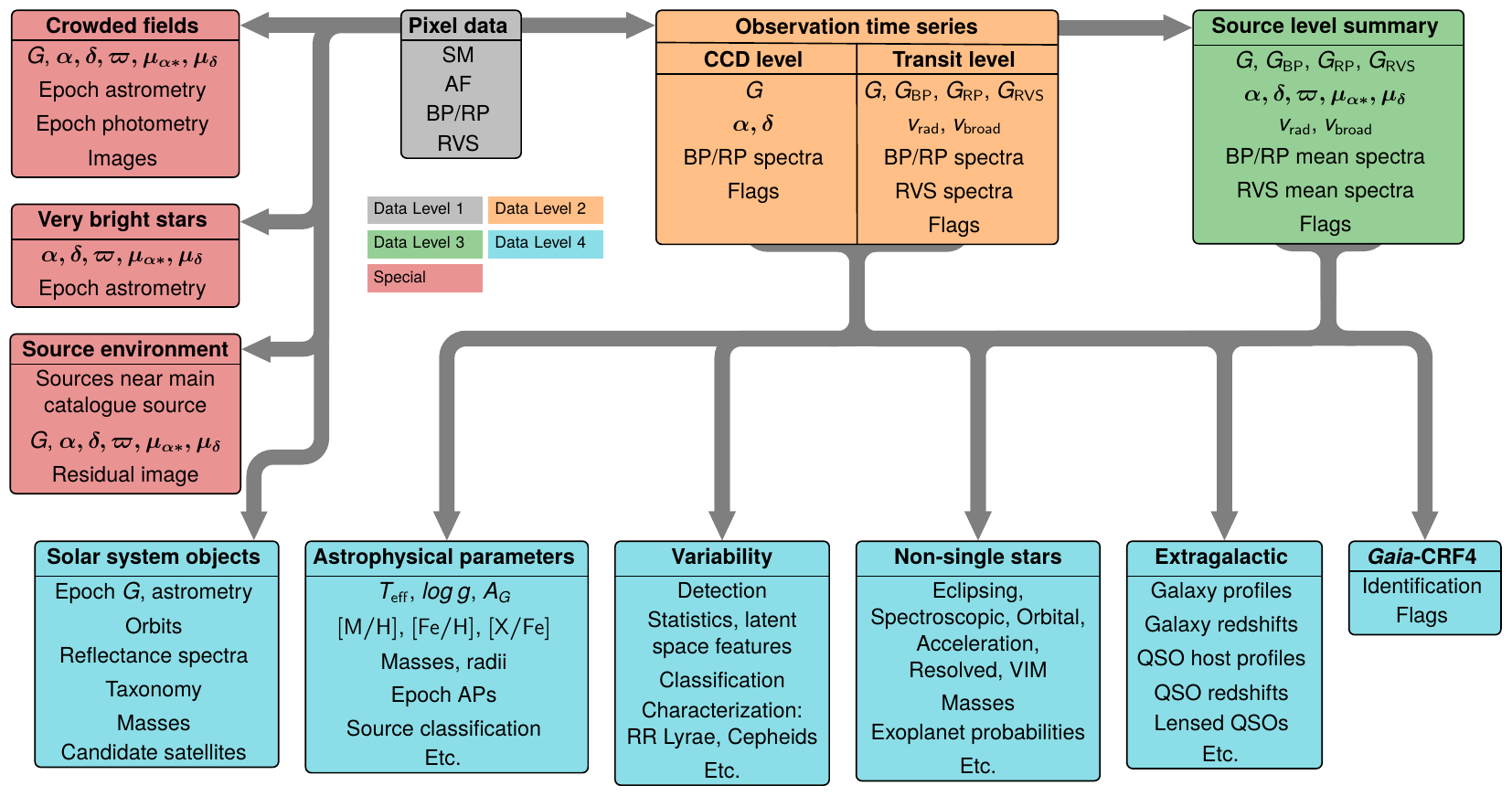}
    \caption{Visual overview of the contents of \gdr{4}. The different coloured blocks represent the four data product levels. \textit{Level~1 (grey):} image data, i.e.\ CCD pixel/sample values in various states of calibration.  \textit{Level~2 (orange):} time series or epoch data, processing results per CCD or per transit. \textit{Level~3 (green):} source level data with summary results per celestial source. \textit{Level~4 (cyan):} derived quantities per source that incorporate some level of astrophysical modelling and priors. The arrows show schematically the flow of input data to data product, starting always from the pixel level data. Flows between, for example, level 4 data products are not shown to keep the diagram clear. The red boxes top right show a number of specialised data products directly derived from the pixel data. \gdr{4} also contains various auxiliary data products which are not visualised here. Acronyms in the figure: quasi-stellar object (QSO), astrophysical parameter (AP), celestial reference frame (CRF), and variability induced mover (VIM).}
    \label{fig:dpoverview}
\end{figure*}

The remainder of this paper is organised as follows. We start in \secref{sec:survey} with an overview of the \gaia survey and the instruments used to collect the data. In \secref{sec:overview} we provide a high level outline of the contents of \gdr{4}, visualised in \figref{fig:dpoverview}, including an explanation of the various levels of data products (from raw data to astrophysical information) and how these are related. \secref{sec:overview} also contains a summary of the main new data products and a description of the major changes in how the various data products are presented in \gdr{4}, specifically the contents of the \gs table. Data processing for \gdr{4} is summarised in \secref{sec:dataprocessing}, with details and results given in \secsref{sec:astrometricdp} to \ref{sec:dl4}, organised by data product, roughly going from lower- to higher-level data. \secrefalt{sec:other} describes a number of other data products, including useful auxiliary information, and software tools. The catalogue validation is summarised in \secref{sec:validation} with pointers to known issues in \gdr{4}. Two specialised processing pipelines provide astrometry and photometry for sources in selected crowded fields on the sky (crowded field processing, \secref{sec:sifcf}) and astrometry for sources detected in a stacked search around sources in the main list (source environment analysis, \secref{sec:seapipe}). In both pipelines sources from the main catalogue are treated but also new sources are created. \secrefalt{sec:sconcoin} describes how the source lists from these two pipelines are incorporated into the overall source list and how the \gs table is subsequently constructed. \secrefalt{sec:pvp} summarises the results from the performance verification papers that accompany \gdr{4}. References to papers that describe particular aspects of \gdr{4} in more detail are provided throughout. The \gdr{4} Archive Documentation \citep{2026gdr4.reptE....V} complements these papers and can be consulted for further details, including a detailed description of every data item in the archive. Appendix \ref{app:acronyms} lists the acronyms and abbreviations used throughout the paper.

\section{Survey summary}
\label{sec:survey}

From its location in orbit around the second Lagrange point (L2) of the Earth-moon-Sun system, \gaia observed the sky through two telescopes pointed along directions separated by the basic angle of $106.5\degr$. The whole sky was repeatedly observed by executing the revolving scanning law in which the spacecraft rotated every 6 hours around the axis perpendicular to the lines of sight of the two telescopes, while the spin axis made a precessing motion around the \gaia-Sun direction every 63 days \citep[see Figs.\ 6 and 7 in][]{2016A&A...595A...1G}. The spinning motion of the spacecraft caused celestial sources to transit across the \gaia focal plane in which data from \gaia's three instruments are recorded. The astrometric instrument collected images in {\gaia}'s white-light $G$-band (330--1050~nm, using the sky mapper, SM, and astrometric field, AF, charge-coupled device, or CCD, detectors). The blue and red prism photometers (BP and RP, together referred to as \xp) collected low resolution spectrophotometric measurements of source SEDs over the wavelength ranges 330--680 nm and 640--1050 nm, respectively. The radial velocity spectrometer collected medium resolution ($R\sim11\,700$) spectra over the wavelength range 845--872 nm centred on the Calcium triplet region \citep{2018A&A...616A...5C}. As the sources transited the focal plane, measurements were collected from up to 15 CCDs \citep[see Fig.\ 4 in][]{2016A&A...595A...1G}. These data are processed by the \gaia Data Processing and Analysis Consortium (DPAC) and turned into the \gaia data releases \citep[see][section 7, for an overview]{2016A&A...595A...1G}.

The full \gaia survey spans $10.5$ years from July 2014 to January 2025. At the end of the nominal phase of the mission (first five years), in August 2019, the spacecraft executed the Whitehead Eclipse Avoidance Manoeuvre to ensure the next five years of the mission would remain free from eclipses of the Sun by the Earth, as seen from \gaia. The occasion of the manoeuvre was used to reverse the direction of the spin axis precession. The corresponding `reverse precession scanning law' was subsequently executed for a period of one year, after which \gaia reverted to following the nominal scanning law. The reversal of the precession direction was needed to break a specific degeneracy between the parallax of a source and its motion across the focal plane in the direction perpendicular to the scan direction \citep[see Appendix B of][]{2021A&A...649A...2L}. The time baseline of observations that serve as inputs to \gdr{4} contains six months of the reverse precession scanning law.

The fuel for \gaia's micro-propulsion system \citep[see][section 3.2]{2016A&A...595A...1G} was predicted to be exhausted by early 2025. Without a functioning micro-propulsion system the \gaia spacecraft would not be able to maintain its pointing and spin rate, making it impossible to continue the survey. It was thus decided to end \gaia science observations on January 15, 2025. The remaining micro-propulsion fuel was used in support of a set of tests to better understand various aspects of the \gaia spacecraft and payload technologies. Special calibrations and observations were made which would have been too disruptive and risky to carry out during the main mission.  Several tests focused in particular on gaining insight into the root cause of the basic angle variations \citep[][section 4.2.3]{2016A&A...595A...1G}. The technology tests were concluded on March 25, 2025 and the spacecraft was passivated on March 27, 2025 after it was moved onto a heliocentric orbit with a period slightly longer than one year. A full overview of the mission from an operational point of view can be found in the \gaia End of Mission Operations Report which is publicly available \citep{LL:GAIA-ESC-RP-2703}. The barycentric position and velocity of \gaia are available from various ephemeris services, for example out to 2049 from ESA's Flight Dynamics group\footnote{\url{https://fd-tasc.info}}.

\section{\gdr{4} overview}
\label{sec:overview}

In this section, we provide a high level overview of the content of \gdr{4} in order to clarify the organization of the release contents and help orient the user towards the data products of most interest to their science case. In addition, we remark on some of the main changes with respect to previous \gaia data releases. \figrefalt{fig:dpoverview} provides a visual summary of the \gdr{4} contents and schematically follows the processing of data, from CCD pixels to the astrophysical characterization of sources. Following reception and unpacking of the telemetry received from \gaia, data processing starts with the image data, i.e.\ the CCD pixels or samples \citep[collections of electronically binned pixels, see][]{2016A&A...595A...1G}. These are referred to here as `Data Level 1' data products (DL1) and are indicated in the grey box at the top, left of centre, in \figref{fig:dpoverview}. The pixel level data are subsequently processed into time series of basic observations, which are the DL2 products (orange box right of centre in \figref{fig:dpoverview}). Image centroids and fluxes are turned into time series of celestial positions and source brightness in $G$, while dispersed images are turned into time series (epoch) \xp and RVS spectra, epoch brightness in \gbp, \grp, and \grvs, and epoch radial velocities \vrad and line broadening parameters \vbroad. The time series are available at the level of individual transits across a CCD and aggregated over the individual CCD measurements (focal plane transit level). The time series data are processed into summary data at the celestial source level (DL3, green box top right in \figref{fig:dpoverview}). These are the source astrometry, mean photometry, mean spectra, and mean \vrad and \vbroad. The DL4 products (cyan boxes at the bottom of \figref{fig:dpoverview}), derived from DL2 and DL3 products, are derived quantities that incorporate astrophysical models and priors (non-single star astrometric solutions, astrophysical parameters, variable star characterizations, etc.). The arrows in the diagram schematically show the flow of the data along the processing chain for \gdr{4}. For clarity, many data flows between, for example, DL4 products are not shown. At the top left of \figref{fig:dpoverview} the red boxes indicate a number of specialised data products which are directly derived from DL1 inputs: astrometry of very bright stars (\secref{sec:vosync}); crowded field astrometry and photometry (\secref{sec:sifcf}); and source environment analysis (\secref{sec:seapipe}). The solar system object (SSO) data products derive directly from the DL1 products but are grouped with DL4 given the specific astrophysical interpretation used in processing these data. Finally, all data products are accompanied by flags that provide additional information, such as data quality indicators or pointers to other data products for a given source. All data products depicted in \figref{fig:dpoverview} are available in \gdr{4}. \figrefalt{fig:dpoverview} does not show the science and solar system alerts (\secref{sec:alerts}) or the auxiliary data products (\secref{sec:aux}).

The four data levels above are only intended as a rough organizational principle. In detail the distinction between levels is not always clear cut. For example, the basic source level astrometry (DL3) is based on the astrophysical assumption that sources behave according to the single star astrometric model \citep[cf.][section 3.2]{2012A&A...538A..78L}. Likewise, the solar system data products constitute a mix of data levels. The DL1 data are provided with \gdr{4} at various calibration levels, from almost raw SM/AF images, to partly calibrated \xp spectra, to fully calibrated RVS spectra.

\subsection{Major changes in \gdr{4}}
\label{sec:releasenotes}

This data release consists of 117 distinct data products, of which 96 are accessible from the \gaia archive through the Table Access Protocol (TAP, for tabular data) and 21 through the DataLink protocol. The latter provides access to data stored in arrays, such as light curves, spectra, or images. More technical details on the data access can be found in \cite{DR4-DPACP-209}. This release features a number of major changes with respect to previous releases, notably the publication of all data for the full -- unfiltered -- main source list, time series for all types of measurements, and a number of new specialised data products. 

Time series data were included in \gaia data releases since \gdr{1}: light curves \citep[e.g.][and references therein]{gaps2023, variDR3}; radial velocity time series for long period variables \citep[][]{FPRLPV}; and astrometric and photometric time series for SSOs \citep[e.g.][]{ssoDR3}. However, \gdr{4} represents a major change in this respect with the publication of epoch data for all types of observations and all (2.8 billion) sources. This means epoch astrometry (\secref{sec:epochastrometric}), broad-band photometry (light curves, \secref{sec:photometry}), \vrad and \vbroad (\secref{sec:vrad}), low resolution \xp prism spectra (\secref{sec:xp}), and RVS spectra (\secref{sec:rvsspectra}). In addition time series of image data from the SM and AF CCDs, from which the astrometry is derived, are provided (\secref{sec:epochastrometric}). Time series data for SSOs are summarised in \secref{sec:sso}.

There are several new specialised data products available in \gdr{4}: astrometry for very bright stars observed in a special mode (\secref{sec:vosync}); astrometry and photometry in nine specially observed crowded areas (\secref{sec:sifcf}), extending the Focused Product Release for the $\omega$ Centauri region \citep{2023A&A...680A..35G}; and a deeper analysis of the immediate surroundings of every source (source environment analysis) done by `stacking' the individual images in order to detect additional faint sources close to the main \gaia source (\secref{sec:seapipe}). The source environment analysis also resulted in the creation of residual light images around about 7 million bright ($G<13$) sources (\secref{sec:residual}). These images can reveal the presence of, for example, dust disks around stars. Other changes and new additions in \gdr{4} are noted in the relevant sections below.

\subsection{\gdr{4} source list and \texttt{\small gaia\_source}}
\label{sec:gaiasource}

\begin{figure}
    \resizebox{\hsize}{!}{\includegraphics[width=\hsize]{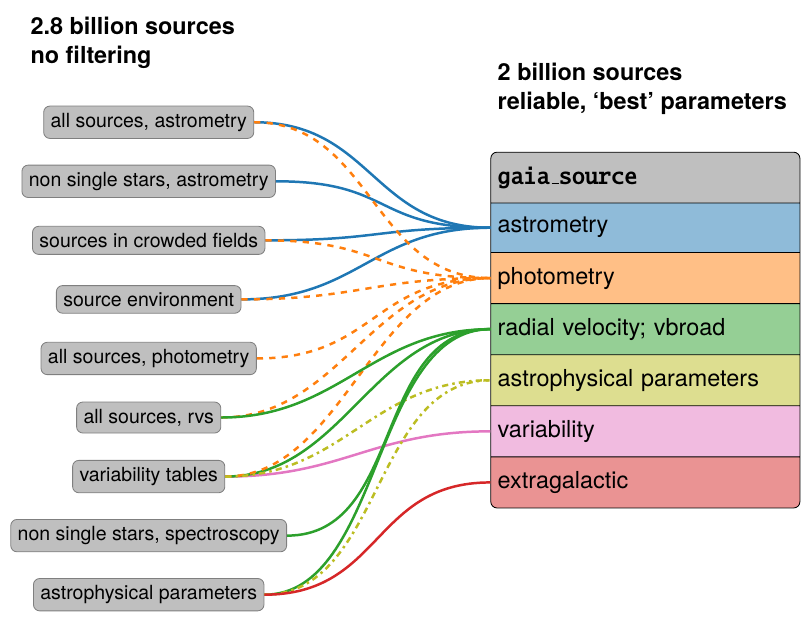}}
    \caption{Schematic illustration of the construction of the \gs table. On the left, the data product groups are shown from which \gs is derived (simplified view, data is extracted from the corresponding \gdr{4} archive tables). On the right the \gs table is shown schematically with its different data product sections. The lines indicate the possible origins of a given field in \gs.}
    \label{fig:gaia_source_construction}
\end{figure}

In contrast to previous releases in which a fraction of sources in the DPAC working catalogue was removed from the release for data quality reasons, in \gdr{4} no such filtering is applied and the full list of $2.8$ billion sources that were processed is published. The subset of two billion sources with the most reliable astrometry and photometry are flagged and listed in the \gs table (see \figref{fig:gaia_source_construction}). These can be considered robust, real, sources. Among the remaining 800 million sources there are many potentially spurious sources, so this subset should be treated with care. The complete list of sources from the main processing pipelines can be found in the \asa, \asp, and \asr tables (from hereon referred to as ASA, ASP, and ASR), with a corresponding \asf table containing all flags of interest. The pipelines that treat the special crowded field observations (referred to as SIF-CF\footnote{SIF stands for `service interface function', a special functionality on-board \gaia that allows among others the full frame read-out of SM CCDs. CF stands for `crowded field'.}, \secref{sec:sifcf}) and more deeply analyse the close environment of sources (referred to as SEAPipe\footnote{Source Environment Analysis Pipeline.}, \secref{sec:seapipe}) also produce new sources. These are listed in separate tables (\fieldName{crowded_field_source} and \fieldName{gaia_source_environment}) but a subset also appears in \gs. The SSO data can be found in \fieldName{sso_source} and corresponding tables.

In all \gaia data releases so far the \gs table was provided as a convenient way to access the source parameters that were anticipated to be most frequently used for scientific investigations. Up to \gdr{3} this table featured the astrometric, broad-band photometric, and RVS data products, as well as an extract from the astrophysical parameter tables and pointers to the variability, non-single star, and extragalactic tables. The summary data in \gs originated from single processing pipelines. For example, all astrometric data came from the astrometric global iterative solution (AGIS) pipeline \citep[cf.][]{DR4-DPACP-208}, while for the astrometric parameters of binary stars one had to refer to specific non-single star (NSS) tables. Thus when looking for the best proper motions to use for, e.g., Milky Way kinematics applications, a manual join between the \gs and NSS tables had to be made to replace the AGIS proper motions with those from the NSS solutions. In \gdr{4} there are multiple pipelines that provide astrometry that is in principle better than the standard single star solution, either because a better source model is applied (NSS) or a deeper analysis of the raw data is done (crowded field processing, see \secref{sec:sifcf}; source environment analysis, see \secref{sec:seapipe}). The same is true for the broad-band photometry and radial velocities.  For the convenience of the user the `best' source parameters are now collected in \gs in the sense that these parameters were derived from the best suited model or analysis method applied to a given source. This means that the \gs data is inhomogeneous, the data products stemming from from different pipelines. The table should be seen as the Gaia Collaboration's recommendation on which sources are the most reliable and which source parameters are best used for general applications at the level of stellar populations.

\begin{figure}
    \centering
    \resizebox{\hsize}{!}{\includegraphics[width=\hsize]{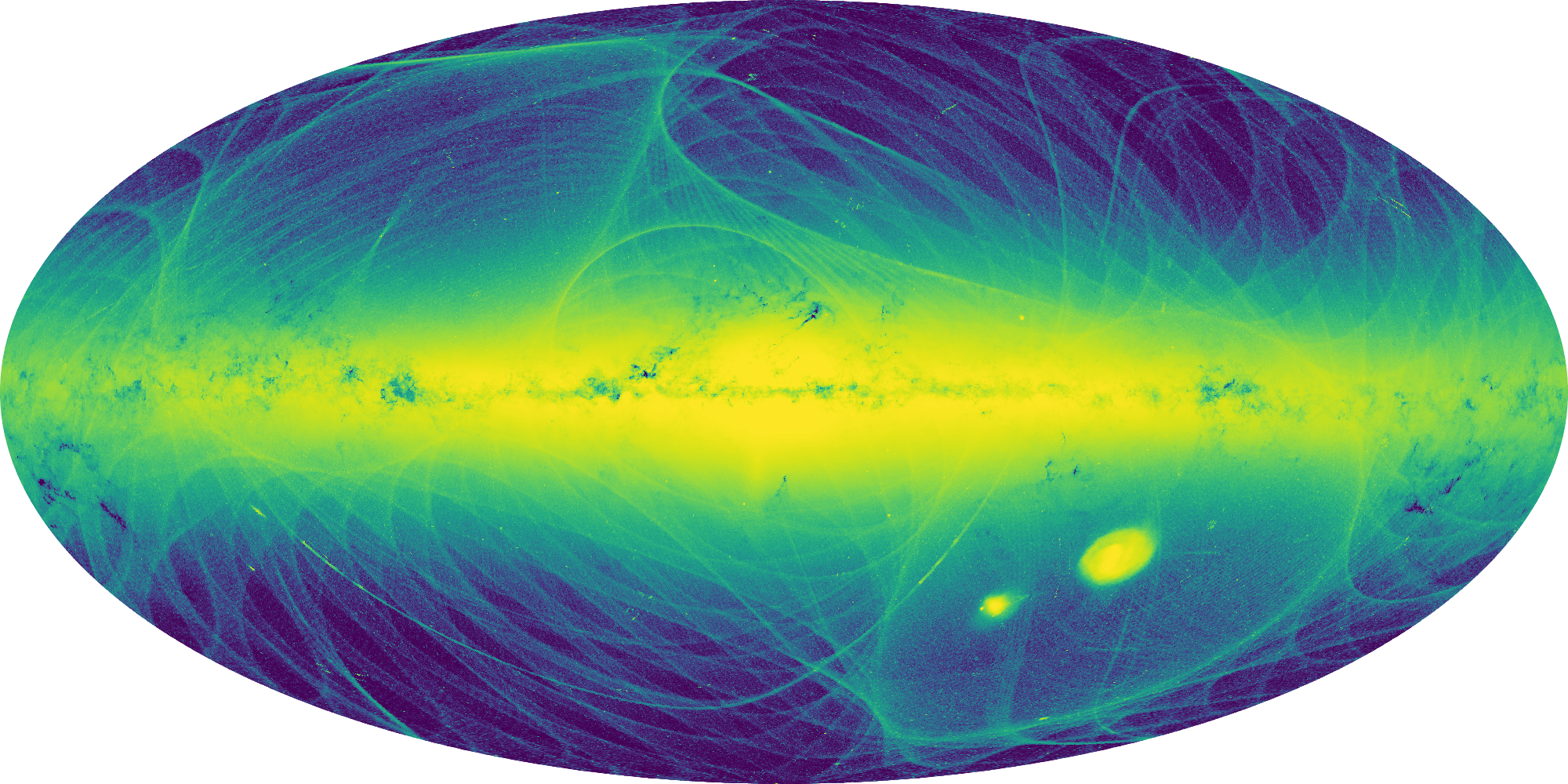}}\\[1em]
    \resizebox{\hsize}{!}{\includegraphics[width=\hsize]{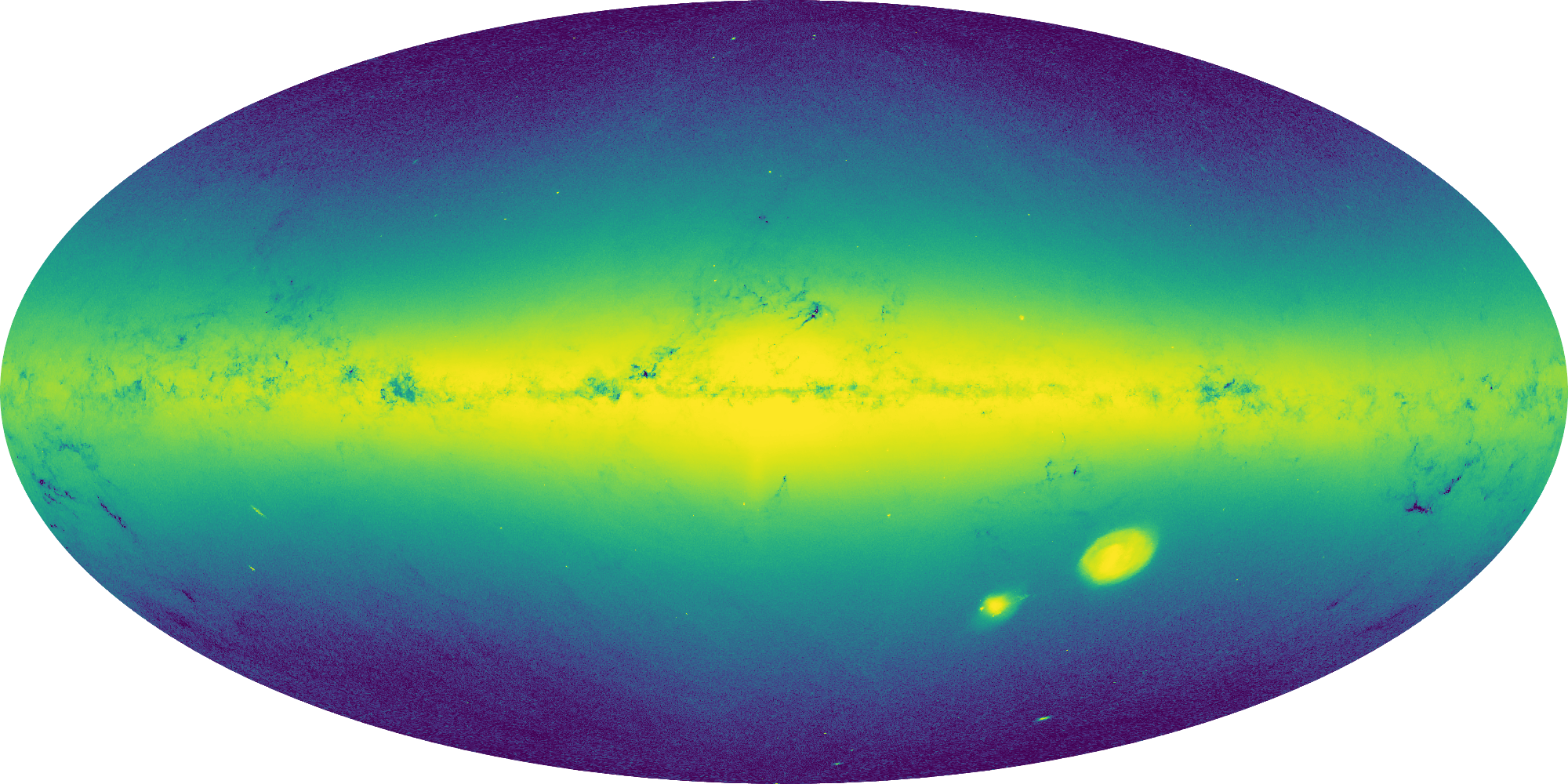}}
    \caption{Sky distribution of sources in \gdr{4}. Top panel: the $2.8$ billion sources listed in ASA. Bottom panel: the subset of two billion sources listed in \gs. The sky maps show the source counts at a sampling of approximately $47$ square arcminutes \citep[HEALPix level 9,][]{healpix:2005}. The maps have been individually scaled using histogram equalization to maximise the contrast and illustrate that \gs is cleaned from spurious sources. The counts range from a few up to about $10^5$ sources per pixel. The maps show the sky in Hammer projection in Galactic coordinates, with $(l,b)=(0\degr,0\degr)$ at the centre and longitude increasing to the left.}
    \label{fig:asa_vs_gs}
\end{figure}

The construction of \gs is illustrated in \figref{fig:gaia_source_construction} and \figref{fig:asa_vs_gs}. More details are provided in \secref{sec:sconcoin}. \figrefalt{fig:asa_vs_gs} shows the distributions on the sky of the sources in ASA and \gs. From the top panel it is clear that ASA contains a mix of real sources (following the know Milky Way features on the sky) and spurious sources. The strong concentrations of sources along scanning law features are due to sources that have only one matched observation and their number correlates strongly with the number of scans (as expected for faint sources that are only occasionally above the detection threshold). The bottom panel of \figref{fig:asa_vs_gs} (\gs) still contains scan law features but these are much less prominent. ASA provides flags, in the form of bitmasks, to indicate whether a source is potentially spurious and what the reason for this assessment is. Some $8.6$ million of the sources classified as spurious are in fact SSOs\footnote{SSOs can be recognised from bit 5 being set in the ASA flag \fieldName{spurious_class}.} for which one should use the dedicated solar system results tables. Some $333$ million sources in ASA not listed in \gs are not considered spurious and could thus be used for scientific analyses, although the astrometry and photometry are considered less reliable. The interpretation of all bitmasks used in \gdr{4} is documented in the data model which can be accessed online \citep{2026gdr4.reptE..25H} and through the tooltips provided with each field in the \gdr{4} archive web interface \citep[for an extensive description of the archive, see][]{DR4-DPACP-209}.

\begin{figure}
    \centering
    \resizebox{\hsize}{!}{\includegraphics[width=\linewidth]{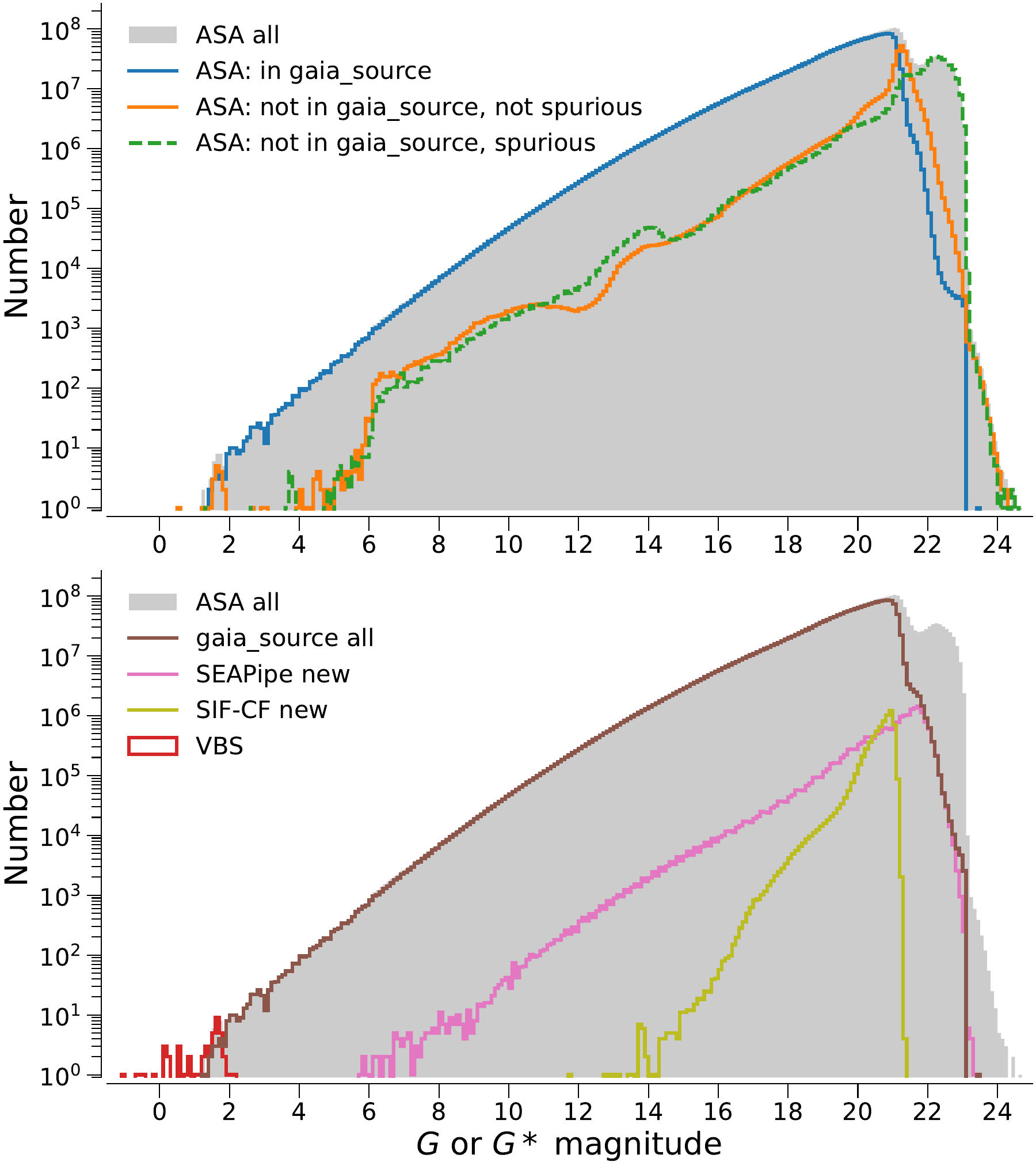}}
    \caption{Histograms of the distribution of sources in \gmag or \gstar. The grey histogram in the shows the distribution of \gstar for all sources in ASA, corresponding to  the source list created by IDU. The other histograms are indicated in the legend. The horizontal axis shows \gstar for the ASA sources and $G$ otherwise.}\label{fig:gmaghistos}
\end{figure}

In this paper we distinguish three versions of the \gband magnitude. The value originating from the photometric processing pipeline (PhotPipe, \secref{sec:photometry}) is indicated with \gmag, as in previous releases.  \cite{DR4-DPACP-208} define \gstar as equal to \fieldName{phot_g_mean_mag} (\gmag) as listed in ASP, whenever it is available and flagged as reliable, otherwise \gstar is equal to \fieldName{raw_g_mean_mag} listed in ASA. The \gband magnitudes listed in \gs have been consolidated from a variety of origins (see \secref{sec:gsconstruction}) and are indicated as \gcon (`consolidated \gmag'). \figrefalt{fig:gmaghistos} shows the magnitude distributions of the main source classes in \gdr{4}. In both panels the filled grey histogram shows the distribution of \gstar for all sources in ASA, corresponding to  the source list created by intermediate data update (IDU) pipeline. The top panel shows the magnitude distributions for sources in ASA that appear in \gs (blue), those not in \gs but not considered spurious (orange), and those not in \gs and considered spurious (green dashed). The histograms illustrate that sources not considered for \gs and/or considered spurious are dominantly found at the very faint end of the survey. The bottom panel compares the magnitude distribution of \gs (brown) to ASA, and also shows the distribution of new sources created by SEAPipe (magenta) and SIF-CF (olive). For completeness the magnitude distribution of the very bright stars (VBS) is also shown (red histogram at the bottom left). Keep in mind that the new sources from SEAPipe and SIF-CF partly overlap (\secref{sec:scon}) and that not all new sources enter \gs. The faint end of \gs is different from ASA and is dominated by new sources from SEAPipe, as expected for a pipeline dedicated to finding faint companions to sources in ASA (\secref{sec:seapipe}). Appendix \ref{app:gstarhistos} shows examples of Astronomical Data Query Language (ADQL) queries that can be used to generate the histograms in \figref{fig:gmaghistos}. 

\subsection{Beware spurious periodic signals in time series data}
\label{sec:spurious-signal}

The revolving scanning law used to execute the \gaia survey  imprints artificial periodic signals onto the time series data, such as the six hour spacecraft spin period or the 63-day precession period of the spacecraft spin axis. It was extensively shown in \cite{2023A&A...674A..25H} that periodic signals are imprinted at a variety of periods with a dependency on the angle at which the telescope fields of view scan across a source. For example a slightly resolved fixed-orientation optical pair, or an elongated source such as a galaxy, will appear point-like in the one-dimensional AF CCD images when the scan angle is perpendicular to the pair position angle or the major axis of the galaxy. On the other hand, when scanning along the position angle of the optical pair or galaxy major axis the sources will appear slight extended and this can cause photocentre shifts and photometric variability which are not related to orbital motion or intrinsic variability \citep{2023A&A...674A..25H}.  These artificial periodic signals should be accounted for when, for example, analysing source variability or solving for orbital parameters of non-single stars. To help users of \gdr{4} identify such spurious signals in the astrometric and photometric time series, the \fieldName{spurious_signal} table was introduced. The \gdr{4} online documentation \citep[][section 15.19]{2026gdr4.reptE..15A} and \cite{DR4-DPACP-298} can be consulted for guidance on the use of this table. This includes a discussion on how to filter out sources with potentially spurious periodic signals using the \fieldName{spurious_signal} table. Examples of source models that account for the possible presence of spurious signals can be found in the online documentation \citep{2026gdr4.reptE..11A} and in \cite{DR4-DPACP-223}.

\section{Data processing for \gdr{4}}
\label{sec:dataprocessing}

The 66 month observation time interval at the basis of \gdr{4} starts at OBMT 1078.3795 rev = J2014.5624599 TCB (barycentric coordinate time, approximately July 25, 2014, 10:30:00 UTC) and ends at OBMT 9100.2963 rev = J2458869.417711 TCB (approximately January 20, 2020, 22:00:00 UTC). Here, OBMT refers to times given in terms of the on board mission timeline (OBMT) which was generated by the {\gaia} on board clock and is used to time events on board {\gaia}, including data collection. By convention, OBMT is expressed in units of six hour ($21\,600$~s) spacecraft revolutions \citep{DR4-DPACP-208}. The approximate relation between OBMT (in revolutions) and TCB (in Julian years) at {\gaia} is
\begin{equation}
  \text{TCB} \simeq \text{J}2015.0 + (\text{OBMT} - 1717.6256~\text{rev})/(1461~\text{rev yr}^{-1})\,.
\end{equation}
The observation time interval contains gaps caused by spacecraft events and a very small fraction of telemetry losses. Additional gaps are introduced in the on-ground data processing for stretches of time containing input data that is of insufficient quality. The data considered unusable varies across the {\gaia} data processing systems, which means that the effective amount of input data as well as the time span used differs from one system to the other. We refer to the specific \gdr{4} data processing papers for the details. The \fieldName{gaia_gaps} table lists all time intervals excluded from the astrometric, photometric, and spectroscopic pipelines. Data processing for \gdr{4} follows the structure outlined in Section 7 of \cite{2016A&A...595A...1G}. More organisational and technical details on DPAC operations are provided in \cite{DR4-DPACP-213}. 

The first step is the preprocessing of the SM and AF CCDs image data which form the raw input for the astrometry and \gmag-band photometry. The calibration and mitigation of non-uniform electronic offsets (bias) in the data is described in \citep{2018A&A...616A..15H}. The modelling and calibration of the \gaia effective line and point spread functions (\elsf) for the astrometric instrument are described in \cite{2021A&A...649A..11R}. Improvements introduced in the \gdr{4} data processing to mitigate systematic errors due to drift-scan related effects on the \elsf are described in \cite{2026A&A...708A.174R}. Together with information on the CCD cosmetics \citep{2016A&A...595A...6C} and the calibration of the background illumination in the CCD images, these first steps enable the image parameter determination (IPD). This step determines the locations and fluxes of sources detected in SM and AF CCD images by fitting appropriate \elsf models. As of \gdr{4} a local background is also fitted to the data in the IPD step, making the above mentioned global background calibration less critical. The image observation times (i.e.\ the along-scan image locations) form the basis of the astrometric data processing. 

A significant improvement in \gdr{4} concerns the handling of close source pairs. Depending on the source separation and scan angle, close pairs can be observed as resolved, partially resolved, or even fully blended. This can result in more than one \elsf peak being present in an AF observation window. The treatment of such multi-peak windows has been improved for \gdr{4} by introducing a peak detection stage before the IPD step. In case multiple peaks are detected they are all fitted with the \elsf model in order to derive fluxes and positions for the peaks. This results in an improved source list, including some 12 million sources that consist only of detections as secondary sources in blended images. For the latter no mean photometry was produced by the PhotPipe pipeline but the value of the \fieldName{raw_g_mean_mag} is available for these sources from ASA. More details on the treatment of close source pairs can be found in \cite{DR4-DPACP-234}. The above described processing steps are all carried out within IDU. 

Charge transfer inefficiency in CCDs leads to distortions of the images and spectra, which lead to systematic errors in astrometry and photometry if not accounted for in the \elsf models. Likewise, parameters derived from the \xp and RVS spectra can also contain systematic errors due to charge transfer inefficiency (CTI). Studies of the \gaia CCDs in-flight performance, cosmetics, and effects of charge transfer inefficiency caused by radiation damage were presented in \cite{2016A&A...595A...6C} and \cite{2016SPIE.9915E..0KC}. A recent study on the effects of CTI in the serial (read-out) register of the \gaia CCDs can be found in \cite{2026A&A...707A.218P}, while the impact of the radiation environment at L2 on the \gaia detectors throughout the complete mission is discussed in \cite{DR4-DPACP-135}. The CTI effects were mitigated on-board \gaia through regular charge injections in the CCDs and in the on-ground data processing through ad-hoc calibrations \citep{DR4-DPACP-208, DR4-DPACP-281, DR4-DPACP-282, DR4-DPACP-240}. No explicit modelling or correction of CTI effects was attempted.

\subsection{Source list}
\label{sec:sourcelist}

The main \gaia source list is constructed in IDU by projecting all source detections in the sky using a preliminary spacecraft attitude solution and then assigning clusters of these detections to celestial sources. This results in a list of sources with their associated focal plane transits and corresponding images and spectra, the working catalogue that forms the basis of the \gaia data processing. The observation to source matching process is complicated by effects such as crowding, high proper motions, and spurious detections \citep[such as features in the PSF spikes of bright stars picked up as point sources by the on-board detection algorithms,][]{2015A&A...576A..74D} and requires a sophisticated clustering process to derive a clean source list. This process is described in \cite{2021A&A...649A..10T}. The details for \gdr{4} can be found in the online documentation \citep{2026dr4reptE...3C}. In \gdr{4} the complete list of $2.8$ billion sources produced by IDU is published without any filtering on the quality of astrometry and photometry. These sources are listed in the \fieldName{all_source_*} tables.  With the source list and associated pixel level data in place (DL1, including SM/AF image locations and fluxes), the production of observation time series (DL2) and the source level summary data products (DL3) was done in the astrometric, photometric, and RVS processing pipelines.  Following the production of these basic data products, the pipelines for the astrophysical characterization of sources were executed (DL4), followed by the validation of all data products before publishing the results as \gdr{4}. In the sections below, we summarise the \gdr{4} data products, commenting on improvements in data processing and highlighting new products or aspects.

\gdr{4} includes for the first time sources that were created by modules other than IDU, namely SIF-CF and SEAPipe (\secsref{sec:sifcf} and \ref{sec:seapipe}). The sources created in these two processes partly overlap with the sources from the main source list, but also new sources, not present in ASA, are created. How this was handled is described in \secref{sec:sconcoin}. The 49 very brightest stars are not present in the main source list but are provided in a separate table (\secref{sec:vosync}). As described in \secref{sec:gaiasource}, a high quality subset of 2 billion reliable sources is listed in \gs, which includes sources from the IDU, SIF-CF, and SEAPipe. 

\section{Astrometric data products}
\label{sec:astrometricdp}

We summarise in this section the astrometric data products from the AGIS pipeline that uses a single star model to treat all sources observed in \gaia's standard observing mode. AGIS also produced two major new data products, time resolved astrometry at the CCD level, epoch astrometry, and the corresponding epoch images. These are summarised in \secref{sec:epochastrometric}. Astrometry based on the single star models is also produced by specialised pipelines described in \ref{sec:specialproc}. The non-single star pipeline produces astrometric parameters based on more complex sources models and is described in \secref{sec:nss}.

\subsection{Astrometric global iterative solution}
\label{sec:agis}

The global astrometric data processing for \gdr{4} is described in \cite{DR4-DPACP-208}, who stress the following improvements compared to the processing for \gdr{3}.
\begin{itemize}
    \item The initial IDU run was made independent of AGIS, ensuring that no imprints of systematic errors in AGIS are carried over from \gdr{3} to DR4.
    \item As mentioned above, the IPD step in IDU includes a better handling of close source pairs in the process called DIPD (Detection \& IPD or Double-Peak IPD). IDU and AGIS were iterated several times, with AGIS solutions providing updated starting points for \elsf calibration and DIPD, and the IDU results providing improved inputs (observation times) for a subsequent AGIS run.
    \item After convergence of the AGIS and IDU results, the AGIS pipeline was run repeatedly to introduce calibration models improvements aimed at suppressing systematic errors as much as possible.
    \item An important improvement concerns the correction of errors introduced by the motion of sources across the \gaia focal plane in the direction perpendicular to the scanning direction. 
    \item The way source colours are accounted for in the astrometric processing was also improved. The main chromatic effects are now almost entirely absorbed in the \elsf calibrations and all sources now receive a six-parameter (6p) astrometric solution, in which an estimate is made of the source colour, the pseudocolour expressed as effective wavenumber \nueff in units of $\mum^{-1}$. 
\end{itemize}
For \gdr{4} AGIS only produced 2p (two-parameter) or 6p solutions, where for a 6p solution the pseudocolour is estimated along with the five standard astrometric parameters \citep[for details see][]{DR4-DPACP-208}. All AGIS results can be found in the \asa table which lists a total of \allsourcetotal sources of which 1.85 billion have a 6p solution, 865 million a 2p solution, and 73 million have an astrometric solution from a previous data release or from IDU. The latter group was included in order to preserve the associated time series observations.

The much more relaxed criteria for including sources in \gdr{4} does mean that there are many problematic astrometric solutions (cf.\ \figref{fig:asa_vs_gs}) and several indicators have been included to help the user. Sources in ASA for which the astrometry is considered unreliable have the field \fieldName{unreliable_astrometry} set to true, with the field \fieldName{quality_flag} providing the reason. In addition, statistical quality indicators familiar from previous releases are included: \fieldName{astrometric_chi2_al}, \fieldName{astrometric_gof_al}, \fieldName{astrometric_excess_noise}, and \fieldName{ruwe}. The latter three parameters have been rescaled to make them more useful and \fieldName{astrometric_chi2_al} should be used instead of the no longer existing \fieldName{astrometric_excess_noise_sig}. See Sect.~4.5 and Appendix C in \cite{DR4-DPACP-208} for more details on astrometric data quality indicators.

We refer to \cite{DR4-DPACP-208} for a detailed characterization of the astrometric properties of the AGIS solution for \gdr{4} (i.e.\ the contents of ASA). Apart from the reduction in formal uncertainties on the positions, parallaxes, and proper motions, the strong reduction of the variation in systematic errors is a major achievement. This is illustrated in Figs.~18 and 19 in \cite{DR4-DPACP-208} and quantified in their Table 11. The root mean square (RMS) variation of the systematic errors is reduced by factors of $0.7$--$0.9$ to $7$--$8\muas$ for parallaxes on angular scales larger than one degree, while for small angular scales reduction factors of up to $0.3$--$0.4$ are achieved ($3$--$4$\muas RMS). For proper motions the reduction factors over scales $>1\degr$ are $0.3$--$0.4$ leaving variations of $3$--$4$\muaspyr RMS.  The proper motion residuals as mapped with the \gaia reference frame sources are in fact dominated by aberration effects due to the acceleration of the solar system barycentre! As discussed in \cite{DR4-DPACP-207}, the parallax bias is not only more uniform over the sky, but also over source magnitude and colour. A parallax bias correction recipe for \gdr{4} is presented in \cite{DR4-DPACP-207} and the values for each source are listed in ASA and \gs as \fieldName{tentative_parallax_bias}. This value should be \emph{subtracted} from the parallax value to get the corrected parallax. The median parallax bias for \gdr{4} is $-46\muas$ which is larger in an absolute sense than the \gdr{3} median bias \citep[see][for a tentative explanation]{DR4-DPACP-208}.

The reference epoch for the \gdr{4} astrometry for all sources is J2017.5 (TCB), which is $1.5$ years after the \gdr{3} reference epoch and this should be taken into account when comparing source positions between the two releases. The \gaia Celestial Reference Frame (\gaia-CRF) was updated to its fourth realization, \gcrf{4}, using \usedforcrforientation sources for aligning the orientation of frame to the third realization of the International Celestial Reference Frame \citep[ICRF3][]{2020A&A...644A.159C}, and \usedforcrfspin sources to fix the frame rotation. For details, see \cite{DR4-DPACP-208} and \cite{DR4-DPACP-229}.

\begin{figure}
    \resizebox{\hsize}{!}{\includegraphics[width=\linewidth]{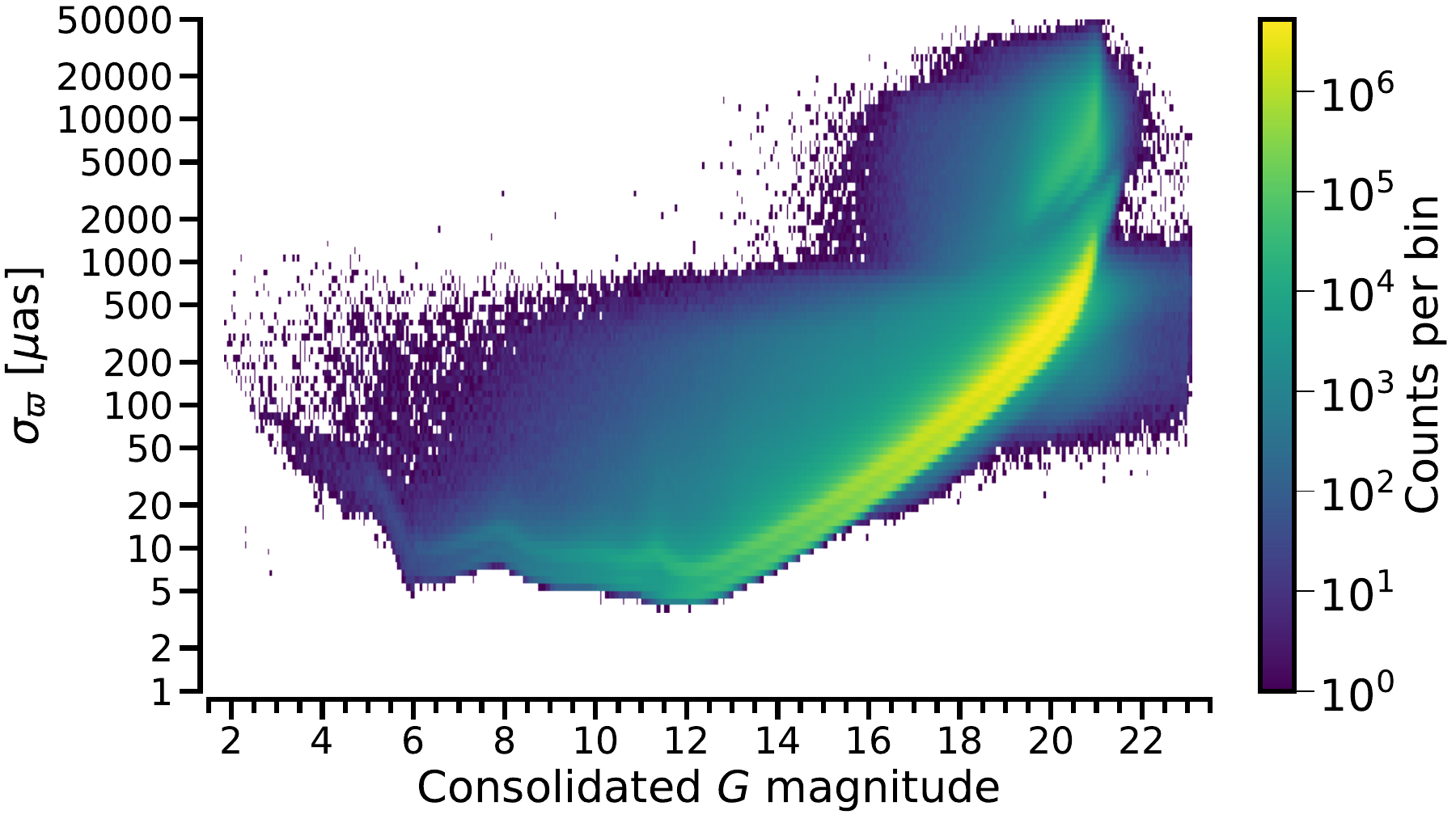}}\\
    \resizebox{\hsize}{!}{\includegraphics[width=\linewidth]{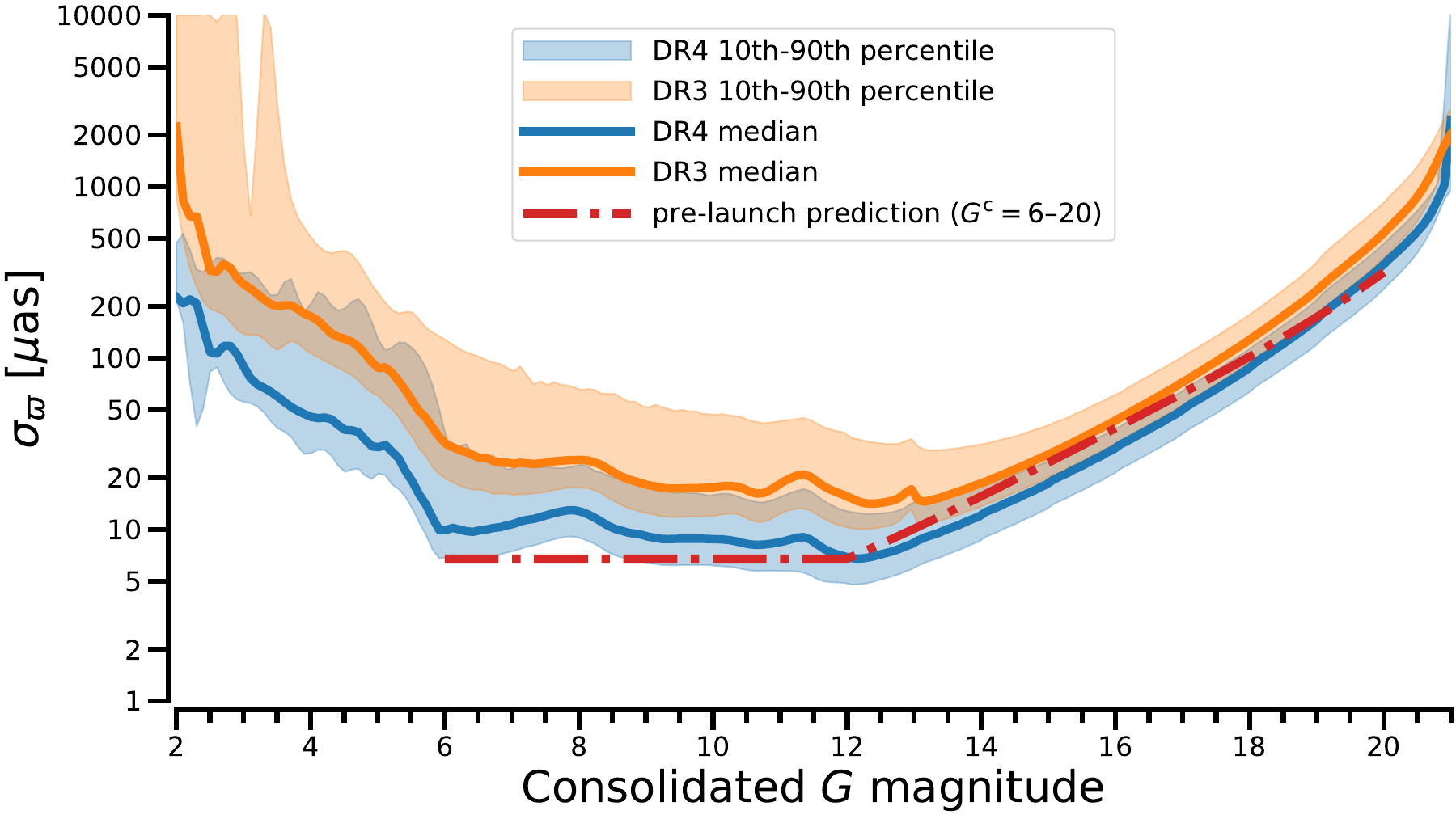}}\\
    \resizebox{\hsize}{!}{\includegraphics[width=\linewidth]{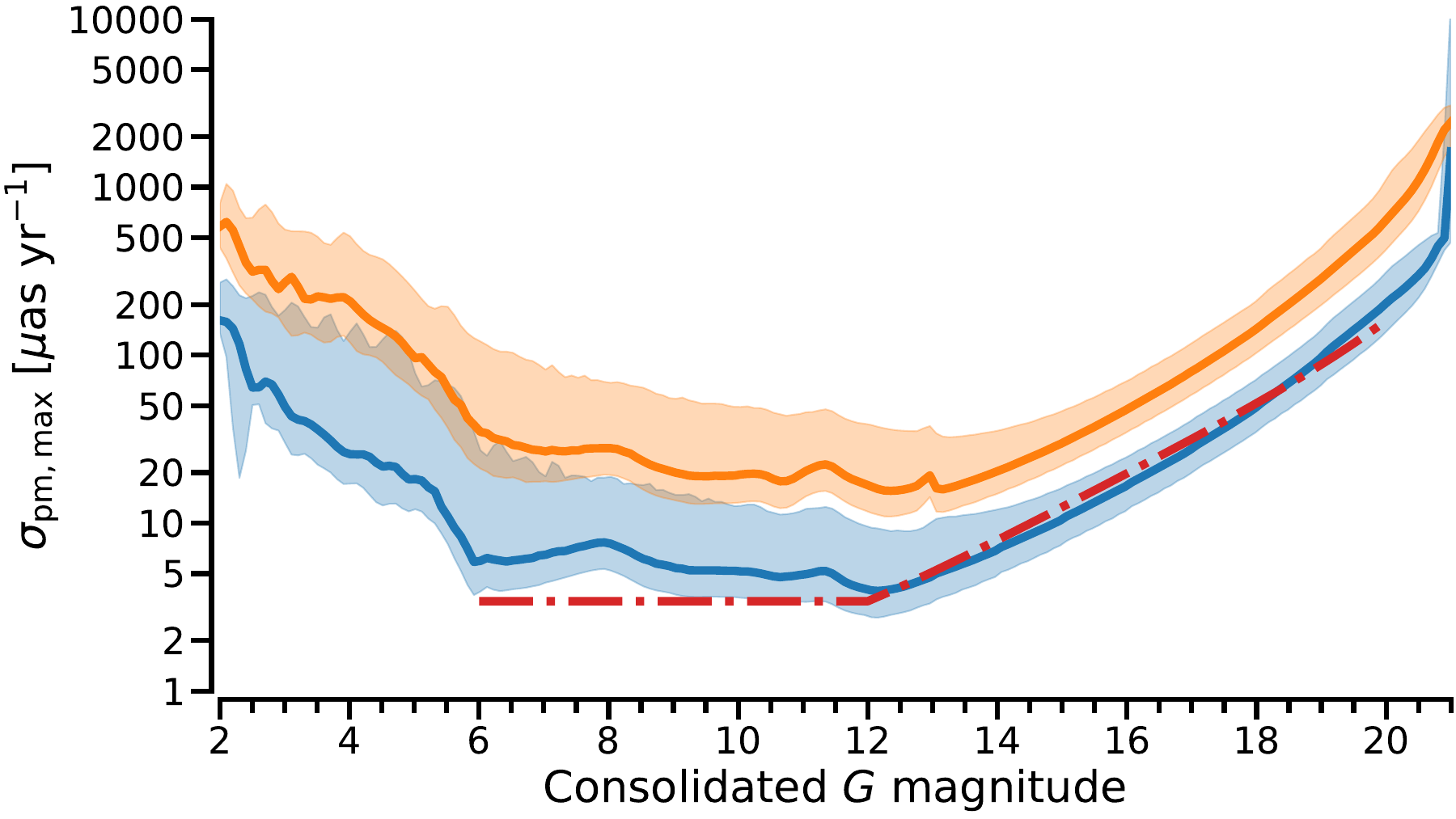}}
    \caption{Parallax and proper motion uncertainties vs $G$ as listed in \gs. Top panel: standard parallax uncertainties for the $1.4$ billion sources for which the astrometry is not explicitly marked as unreliable. The two-dimensional histogram shows the number of sources in bins of $0.05$ mag $\times$ $0.05$ $\log(\sigma_\varpi)$, with a logarithmic colour scale indicating the source counts. The middle and bottom panels show the median standard uncertainties (lines), along with the 10$^\text{th}$ and 90$^\text{th}$ percentile ranges (shades), for the parallaxes and proper motions. The magnitude range is restricted at the faint end to $G=21$, beyond which the uncertainties are unreliable (see text). For the proper motions the value of the semi-major axis of the proper motion uncertainty ellipse, $\sigma_{\text{pm},\text{max}}$ \citep[see][]{2016A&A...595A...4L}, is shown. Blue lines and shades indicate the \gdr{4} uncertainties, while the orange colour indicates \gdr{3}. Uncertainties predicted before the launch of \gaia are indicated with the dot-dashed red lines.}
    \label{fig:gs_astrometric_unc}
\end{figure}

\subsection{\texttt{gaia\_source} astrometric properties}
\label{sec:gsastrometry}

As explained in \secref{sec:gaiasource}, \gs contains the results from a variety of pipelines producing astrometry. The number of astrometric solution types in \gs is larger than in ASA, and the numbers of sources per solution type are different. The flag \fieldName{unreliable_astrometry} in \gs  is set to `true' if the astrometry for a given source is considered of lower quality. The value of this flag is not necessarily the same as the equivalent flag in ASA (see \secref{sec:gsconstruction}) and is set to `null' for sources without enough information to assess the reliability of the astrometry. \figrefalt{fig:gs_astrometric_unc} summarises the formal uncertainties on the parallaxes and proper motions of \num{1411167239} sources in \gs for which the astrometry was not explicitly marked as unreliable (95\% with astrometry from ASA). The top panel of \figref{fig:gs_astrometric_unc} shows the parallax uncertainties as a function of \gcon and is similar to the middle panel of Fig.~13 in \cite{DR4-DPACP-208} except for two groups of sources at the faint end. The group with uncertainties above $1\mas$ at $\gcon\gtrsim16$ consists mostly of sources with astrometry from the SIF-CF pipeline \citep[][and \secref{sec:sifcf}]{DR4-DPACP-204}. The group of sources at $20\lesssim\gcon\lesssim21$ with uncertainties below the main distribution, and at $\gcon\gtrsim21$ with $\sigma_\varpi<1$\mas, are mainly sources from SEAPipe \citep{DR4-DPACP-283} for which the uncertainties are known to be underestimated\footnote{This is explained on the \gdr{4} `know issues' web pages \url{https://www.cosmos.esa.int/web/gaia/dr4-known-issues\#SourceEnvUnderestimatedError2ndSources}}. For an explanation of the four sources around $G\sim2.5$ with very small uncertainties, refer to \cite{DR4-DPACP-208}. Other major groups are sources with astrometry from the NSS and SEAPipe pipelines which overlap with the main distribution of sources with astrometry from ASA. A detailed accounting of the origins of the astrometric parameters in \gs can be found in the online documentation \citep{2026gdr4.reptE..18U}. 

The two lower panels in the \figref{fig:gs_astrometric_unc} show the median parallax and proper motion uncertainties over the range $2\leq G\leq21$ and illustrate the improvement with respect to \gdr{3}. The expected reduction in the uncertainties by factors of $0.72$ and $0.38$ for parallaxes and proper motions (from the longer time baseline of the observations) is achieved or exceeded across the entire magnitude range, as also shown in \cite{DR4-DPACP-208}. However, at $G\gtrsim20.5$ the astrometric uncertainties in \gs are dominated by the larger uncertainties in the crowded field astrometry so a comparison with \gdr{3} is not meaningful at the faint end of the magnitude range. \figrefalt{fig:gs_astrometric_unc} also shows the pre-launch predictions of the uncertainties scaled to a 5.5 year time baseline. The predictions were calculated using realistic parametrizations of the \gaia spacecraft and instruments, including margins for various anticipated calibration error terms \citep{2012Ap&SS.341...31D}, but were still idealised and obviously did not account for the issues encountered during the commissioning of \gaia, in particular the strong stray light all over the focal plane \citep{2016A&A...595A...1G}.  It is thus remarkable that the \gdr{4} performance is almost as good as the predictions at $G<12$ and comparable at faint magnitudes. The pre-launch predictions are only shown for $G=6$--$20$, reflecting the brightness range for which the mission was originally designed.

As in previous \gaia data releases the standard uncertainties on the astrometric parameters are generally underestimated, for the AGIS astrometry in \gdr{4} by factors of $1.03$ to $1.3$ \citep{DR4-DPACP-208}. Users of the \gdr{4} data should keep this in mind and correct the uncertainties by applying an appropriate inflation factor and/or quadratic addition of a constant uncertainty term. No general prescription can be given for the correction terms.

\subsection{Astrometric epoch data}
\label{sec:epochastrometric}

As advertised in the introduction and illustrated in \figref{fig:dpoverview}, with \gdr{4} for the first time all measurement time series underlying the source level summary data products are released. We summarise here the available astrometric epoch data for the sources listed in ASA \citep[the SSO epoch astrometric data have to be treated differently and are described in][]{DR4-DPACP-262}. For details and precise mathematical definitions refer to \cite{DR4-DPACP-208}. Available epoch data relevant to astronomical applications are the epoch astrometry, epoch images, and the on-board detections. The epoch astrometry provides source celestial positions time-resolved at the level of individual CCD observations for all sources listed in ASA and can be used, for example, to look for multiple star systems, dark companions, exoplanets, and other types of systems that do not conform to the single star astrometric model. The epoch astrometry is presented as \gaia-centric coordinate directions as a function of time, meaning that spacecraft attitude, geometric calibration, stellar aberration due to \gaia's motion, and light bending by the Sun and objects in the solar system have already been removed. Specifically, the positions are presented as coordinates in the plane tangent to the celestial sphere with respect to a fixed reference point (the catalogue position of the source). These are referred to as local plane coordinates and are presented as coordinates in the along- and across-scan directions at the time of observation. For \gdr{4} the across scan coordinate is calculated from the astrometric parameters of the source and should not be treated as an observation.

The epoch astrometry as presented also formed the input for the non-single star processing and can thus be used to reproduce the solutions and explore alternatives. The AGIS solutions cannot be reproduced exactly, but the deviations are very minor in the vast majority of cases. The Python package \fieldName{gaiasupdate}\footnote{{\url{https://www.cosmos.esa.int/web/gaia/gaia-source-update}}} demonstrates how to use epoch astrometry to (almost) reproduce AGIS solutions. Fitting the epoch astrometry (with alternative source models) should only be done with the along scan observations and it is strongly advised to ignore the SM positions \citep{DR4-DPACP-208}. \gaia epoch astrometry can also be combined with other astrometry or other kinds of data (from \gaia or other sources), for example in joint analyses of radial velocities, photometry, and astrometry for eclipsing systems. In addition the epoch astrometry from different sources, such as resolved binaries, can be combined to make joint solutions. Some care should then be taken to use the same reference position for both sources \citep[see][]{DR4-DPACP-208}. A concrete example is worked out in \cite{DR4-DPACP-234}. Because the epoch astrometry is presented as coordinate directions, it cannot be used to study light bending in the solar system, for example. Any analysis that seeks to interpret the epoch astrometry residuals of sets of sources with respect to some model should take into account that subtle astrophysical effects (for example, gravitational waves) may have been partially or fully absorbed into the calibration or source terms in the AGIS solution. Great care must also be taken not to mistake the systematic, time-dependent nuisance effects, like the remnants of the thermo-mechanical basic angle variations, for such astrophysical effects \citep[see e.g.,][]{2025A&A...695A.172G}.

To complement the epoch astrometry, the image data that forms the basis of \gaia astrometry, the SM and AF CCD images, is also released with \gdr{4}. The epoch images present the CCD image samples correctly projected onto the sky, also in local plane coordinates, with respect to a fixed reference point. The sample values are given in electrons and have only been calibrated for electronic bias \citep{2018A&A...616A..15H}. Background and dark signals have not been removed and the sample values have not been calibrated photometrically. These images are intended to enable qualitative deeper investigations of the nature of sources or the reasons why certain data points were excluded from an astrometric fit. The images should be used with care as, for example, the calibrated \elsf models are not available (they will be made available with \gdr{5}) and fully exploiting the images will require an understanding of the data at the level that DPAC has painstakingly built up over many years. Before undertaking an independent investigation of the image data one should consult the available data products in \gdr{4} based on the detailed understanding of the data, such as \fieldName{gaia_source_environment} (\secref{sec:seapipe}), \fieldName{residual_image} (\secref{sec:residual}), \fieldName{galaxy_candidates} and \fieldName{grav_lens_combination} (\secref{sec:extragalactic}). For technical details on accessing the epoch astrometry and images, refer to \cite{DR4-DPACP-209} and the \gaia archive online resources\footnote{\url{https://www.cosmos.esa.int/web/gaia- users/archive/help}}.

\begin{figure}
    \resizebox{\hsize}{!}{\includegraphics[width=\linewidth]{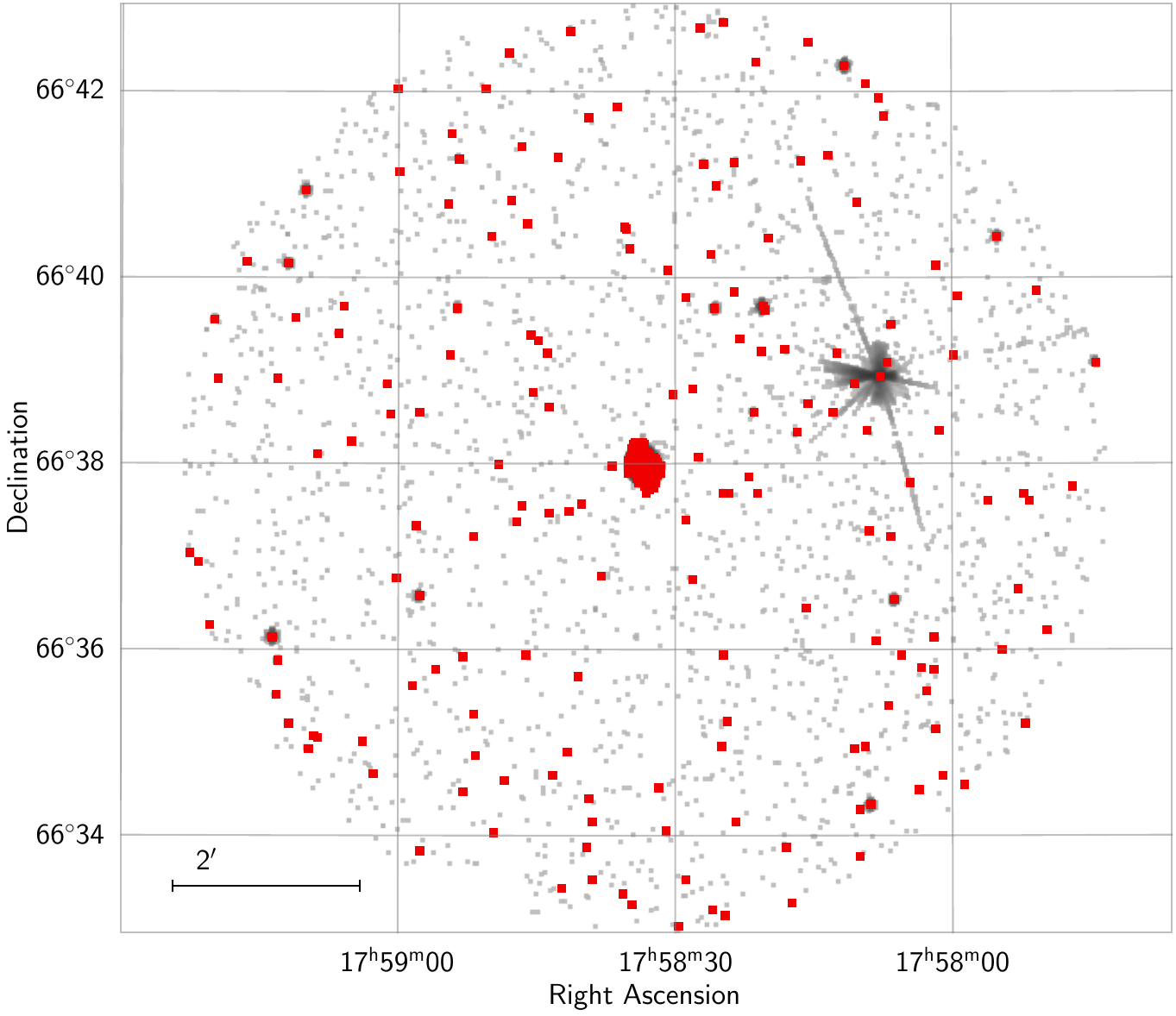}}\\
    \resizebox{\hsize}{!}{\includegraphics[width=\linewidth]{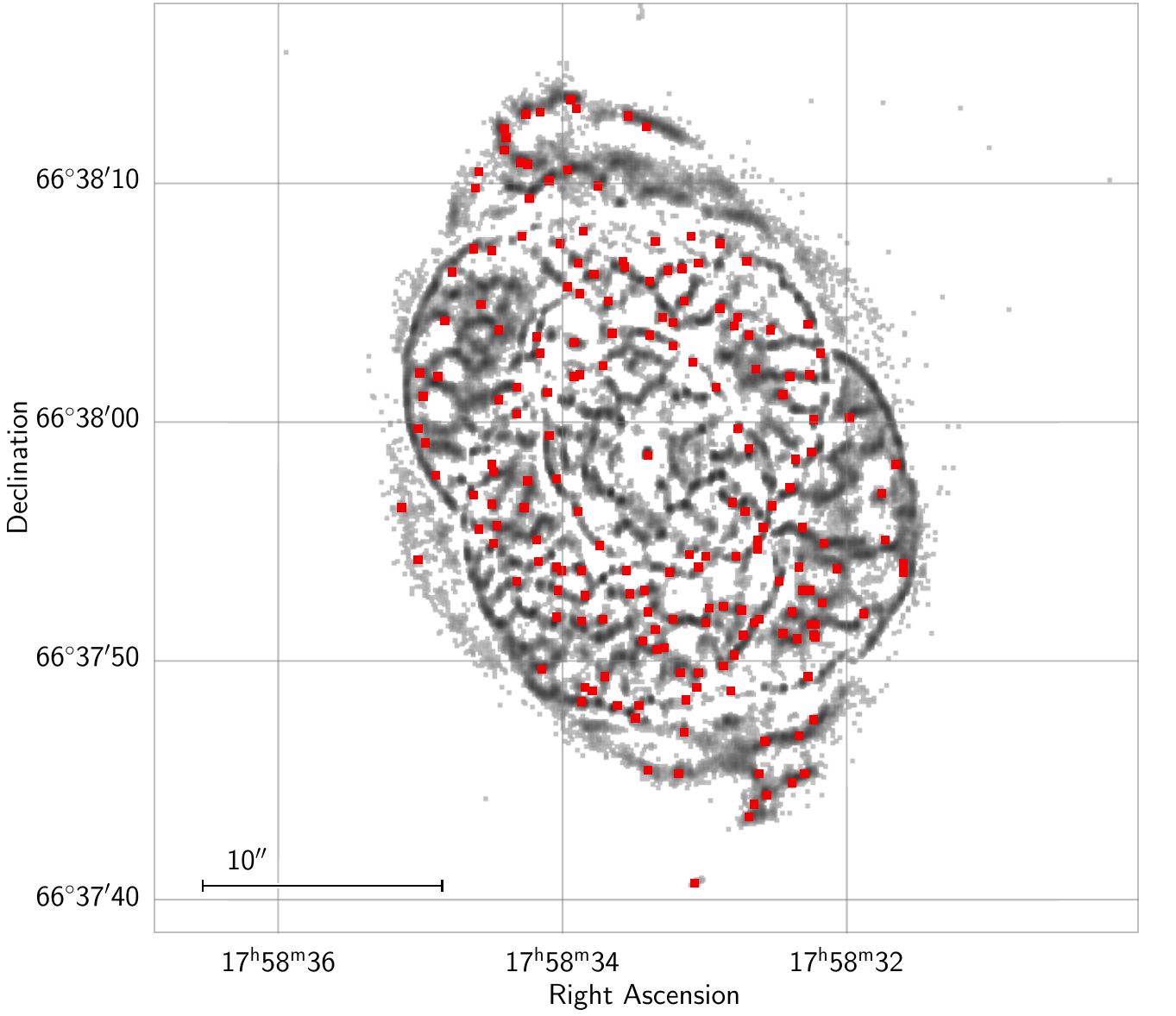}}
    \caption{On-board detections (grey dots) and sources listed in \gs (red squares) in the sky area centred on NGC~6543. The top panel shows a 5 arcminute radius area and the bottom panel zooms in on the nebula.}
    \label{fig:catseye}
\end{figure}

Before a source was considered for observation by \gaia, it first had to be detected in one of the SM CCDs and then confirmed (detected again) in the first strip of AF CCDs \cite{2016A&A...595A...1G}. \gdr{4} presents a very nearly complete record of confirmed detections in the \fieldName{onboard_detections_af_xp} table. This includes detections that did not result in observations (due to on-board limitations) or were not used in the on-ground data processing. The table contains the list of source detections projected onto the celestial sphere to an average precision of about $50$\mas, with worst case precision corresponding to the across-scan pixel size of $0.18$\arcsec. This data can be used to make sky statistics of detections and, for example, to study diffuse objects such as planetary nebulae which will show up as clusters of detections centred on bright knots and filaments. For RVS a separate table, \fieldName{onboard_detections_rvs}, is included because of the second RVS detection stage that used RP data to make an on-board assessment of source brightness in the RVS band. \figrefalt{fig:catseye} illustrates the content of the AF/XP on-board detections table by showing with grey dots all on-board detections in the sky area around the Cat's Eye nebula (NGC~6543) and in red squares the sources in the same area that are listed in \gs. The bright star ($\gmag\sim9.8$) BD+66 1065 at top right in the top panel is a surrounded by a large number of spurious detections but correctly resolved into only one source in \gs (the two directly adjacent sources are real). The bottom panel zooms in on the nebula. The on-board detections nicely outline the features in the nebula, which are resolved into a small number of sources which correspond to bright compact features in the nebula.

\section{Astrometry, $G$-band photometry, and residual images from specialised data processing}
\label{sec:specialproc}

In this section, we discuss four data products that were directly derived from the image level data. The astrometry for very bright stars (VBS) and for sources in a selected set of crowded fields (SIF-CF) was made possible through special observing modes. A deeper analysis of the immediate environment of sources by `stacking' individual AF CCD images (SEAPipe) led to the identification of companion sources as well as diffuse light structures. Astrometry for the companion sources was derived (as well as improved astrometry for the main source) and the images of diffuse structures are presented for some 7 million sources at $G<13$. We summarise the resulting data products in the following sub-sections. As discussed in \ref{sec:gsastrometry}, a subset of results from the SIF-CF and SEAPipe processing are included in \gs, see \secref{sec:sconcoin} for more details.

\subsection{Very bright star astrometry}
\label{sec:vosync}

In the original \gaia mission design it was not foreseen to observe sources brighter than $G=6$, implying that no naked eye stars would be present in the \gaia catalogue. Already before the launch of the spacecraft, modifications to the on-board source detection process were proposed to enable the extension of the survey down to $G\approx2$--$3$. These modifications are summarised in \cite{DR4-DPACP-268}.  Additional modifications eventually made it possible to acquire data for sources all the way down in magnitude to the brightest star on the sky, Sirius. Data on the 51 very brightest stars in the sky at $G\lesssim2$ were collected through the placement of specially programmed  virtual object (VO) windows, synchronised with the expected transit times of these stars. This `VO sync' procedure is described in detail in \cite{DR4-DPACP-268}. The data effectively consists of enlarged observation windows covering the complete (saturated) image of a bright star, including the PSF wings. The data were treated to allow the images to be processed by the default IDU pre-processing pipeline and subsequently by AGIS to derive both a single star astrometric solution and epoch astrometry.

The processing was successful for 49 of the 51 sources and the results are listed in a separate \fieldName{bright_source_astrometry} table. The two missing sources are $\alpha$ Cen A and B, for which insufficient data were collected over the \gdr{4} time span. There are 21 sources with a 6p astrometric solution (including parallax and proper motion) and 20 sources with a 2p solution (only positions). A subset of 20 sources is also present in ASA and \gs and these were used in the validation of the very bright star astrometric solution. Although the very bright stars data were acquired under suboptimal conditions and were not trivial to process, the resulting astrometry is of good quality. The positions are more precise in many cases than the \hip positions propagated to J2017.5, thus adding valuable astrometric measurements for the study of very bright stars \citep{DR4-DPACP-268}.

\subsection{Crowded field astrometry and photometry}
\label{sec:sifcf}

The characteristics of the \gaia CCD read-out scheme and on-board data processing lead to limitations on the density of sources on the sky that can be handled, which, depending on the instrument, leads to incompleteness in the catalogue for regions with densities above a few $10^4$--$10^5$ stars per square degree \citep{2016A&A...595A...1G}. These limitations are visible, for example, in the \gdr{3} source count maps of the 47 Tuc globular cluster in which a `hole' in the centre is seen, which indicates a much brighter survey limit due to crowding effects. To overcome this limitation for a selected set of scientifically interesting dense regions, an observing mode was prepared in which the SM CCDs were read-out in full-frame mode while the \gaia telescopes scanned across these regions The nine regions so observed are: the densest areas of the Large and Small Magellanic Cloud, Baade's window and the Sagittarius I region in the bulge, and the globular clusters 47 Tuc, NGC 4372, Omega Centauri, M4, and M22. This enables the detection and processing of sources that would otherwise be lost due to crowding limitations. The \gaia Focused Product Release contained the first results for the $\omega$ Centauri region \citep{2023A&A...680A..35G}.

\gdr{4} presents the crowded field processing results for each of the nine regions. The processing of SM images followed
the steps outlined in \cite{2023A&A...680A..35G}, with updates and improvements as described in \cite{DR4-DPACP-204}.
Astrometry and photometry is presented for some 20 million sources in the selected regions, leading to a survey limit in
the densest areas that is $\sim3$ magnitudes deeper than the standard crowded field limits in \gdr{4}. The astrometric
precision that can be obtained from the SM images is limited by the shorter exposure time ($2.8$ instead of
$4.4$\second), lower image resolution ($2\times2$ on-chip binning of the pixels), higher CCD read-out noise compared to
AF, and having only one observation per transit. Nevertheless the astrometric performance is consistent with that of
AGIS after accounting for these effects. \cite{DR4-DPACP-204} provide a recipe to correct for a slight bias in the astrometry with respect to AGIS. In addition to astrometry, the $G$-band magnitudes of the crowded field sources are provided as well as epoch astrometry and photometry. Furthermore, the SM images are also released to allow for independent processing of the raw data. For details refer to \cite{DR4-DPACP-204}.

\subsection{Source environment analysis}
\label{sec:seapipe}

The collection of multiple SM and AF CCD images for each source makes it possible to `stack' these images and make deeper observations of the immediate surroundings of a source (within $\sim1$--$2$\arcsec) to detect additional sources that are too faint to be detected in individual images from the SM and AF CCDs. Identifying faint neighbours near a \gaia catalogue source increases the completeness of the survey and improves the photometry and astrometry of the target source. The principles and details of this source environment analysis process (SEAPipe) are presented by \cite{2011ExA....31..157H}, \cite{2023A&A...679A.158H} and \cite{DR4-DPACP-283}. The results are improved photometry and astrometry of the central source as well as photometry and astrometry of the neighbouring sources detected in the stacked images. The \fieldName{gaia_source_environment} table contains the results from SEAPipe. About 109 million components were found in the environment of 99 million main catalogue sources, meaning that in the vast majority of cases only one additional component was found. The \fieldName{gaia_source_environment} table also indicates whether a source shows signs of being extended (besides having additional components in its surroundings).

\subsection{Diffuse light images}
\label{sec:residual}

In the process of stacking the AF CCD images and examining the source environment it became clear that \gaia is capable of detecting diffuse light in the immediate surroundings of a target source \citep[as is also clear from the detection of host galaxies of quasars and the modelling galaxy surface brightness profiles,][]{2023A&A...674A..41G, DR4-DPACP-205}. Thus a specific process was developed in which the stacked images built from PSF-subtracted two-dimensional AF observation windows were further processed in order to reveal the diffuse, or residual, light around the target source, a technique similar to Reference Differential Imaging \citep{2009ApJ...694L.148L}. This processing was only applied to sources that were judged to be isolated in SEAPipe. The resulting new data product represents a unique all-sky survey for diffuse light within a $\sim1.3\arcsec$ radius around 7 million stars brighter than $\gmag=13$ (for fainter objects only 1D observation windows are obtained from the AF CCDs). This is by far the largest survey of extended emission around stars in the optical. The spatial resolution of the inner $0.5\arcsec$ of the residual light images is $\sim0.1\arcsec$. The production of these residual images is described in \cite{DR4-DPACP-284}. Among the resulting residual images well-known circumstellar disks can be identified and new discoveries of disks and other circumstellar structures can be expected. A caveat is that neighbouring point sources moving relative to the central source and PSF modelling deficiencies can also create diffuse structures in the residual image. As demonstrated in \cite{DR4-DPACP-284}, the residual images can in fact reveal nearly resolved binaries that are missed by the renormalised unit weight error (RUWE) criterion or the NSS pipeline. Guidance on the use of the residual images, in particular on identifying the most interesting ones to follow-up is provided in \cite{DR4-DPACP-284}.

\section{Photometric data products}
\label{sec:photometricdp}

The photometric data products in \gdr{4} comprise integrated (broad-band) photometry, \gmag, \gbp, \grp, and \grvs -- derived from the total source flux measured in the AF, BP, RP, and RVS instruments, respectively -- as well as low resolution prism spectrophotometry in the BP and RP bands, the \xp spectra for short. The details of the \grvs photometry are given in \secref{sec:rvsspectra}. In this section we focus on the photometric data products from the PhotPipe pipeline \citep{DR4-DPACP-281, DR4-DPACP-282}.

\subsection{Integrated photometry}
\label{sec:photometry}

The processing and validation of the broad-band photometry from AF/BP/RP is described in \cite{DR4-DPACP-281}. The resulting data products can be found in the \asp (ASP) table, while \gs contains the consolidated version of the photometry, where values of \gmag, \gbp, and \grp may come from pipelines other than PhotPipe. Like the ASA table, ASP contains a large fraction of sources that are considered spurious (as flagged in ASA) and the same caveats about the use of these sources apply. The integrated photometry benefits from several improvements. The longer time baseline of the observations leads to better precision. Improvements in the IPD process, including better background treatment, better masking of bad pixels, and the handling of multi-peak images results in significant gains in the overall quality of the $G$-band photometry. The \gbp and \grp photometry likewise benefit from improvements in the \xp spectra processing (see below).

As with every \gaia data release, also for DR4 the photometric passbands will differ from the passbands published with previous releases. This is caused by a combination of evolving average instruments (to which the photometry is reduced in the internal calibration step) and improvements in the data treatment. The passbands and the corresponding zero points are provided along with \gdr{4}\footnote{\url{https://www.cosmos.esa.int/web/gaia/dr4-passbands}} and they are described in \cite{DR4-DPACP-281}. An important caveat on the passbands is the following. For operational reasons the DPAC systems that characterise the astrophysical properties of sources (in particular the Apsis pipeline, see \secref{sec:objchar}) worked with a preliminary version of the passbands. The official \gdr{4} passbands were produced later, after further validation and investigations following the photometric processing. Alongside \gdr{4} \emph{both} passband versions are published. For any scientific work the latest passbands version should be used, which is referred to as `v3.5' or \fieldName{passbands_at_release}. If one is interested in retracing how the Apsis results were obtained, for example, the passbands referred to as `v3.4' (\fieldName{passands_used_in_processing}) should be used. The latter were in fact also the passbands used to calculate the \gmag, \gbp, and \grp magnitudes listed in the \gdr{4} tables. To get magnitudes consistent with the v3.5 passbands users should make the following simple transformations \citep{2026dr4reptE...5B}:
\begin{equation}
    \begin{aligned}
    \gmag_\mathrm{true} & =\gmag_\mathrm{archive}+0.0036 \\
    \gmag_\mathrm{BP,true} & =\gmag_\mathrm{BP,archive}+0.0060 \\
    \gmag_\mathrm{RP,true} & =\gmag_\mathrm{RP,archive}
    \end{aligned}\,.
\end{equation}
We stress that the integrated photo-electron fluxes in the \gmag, \gbp, and \grp bands are independent of the passband version.

\begin{figure}
    \resizebox{\hsize}{!}{\includegraphics[width=\linewidth]{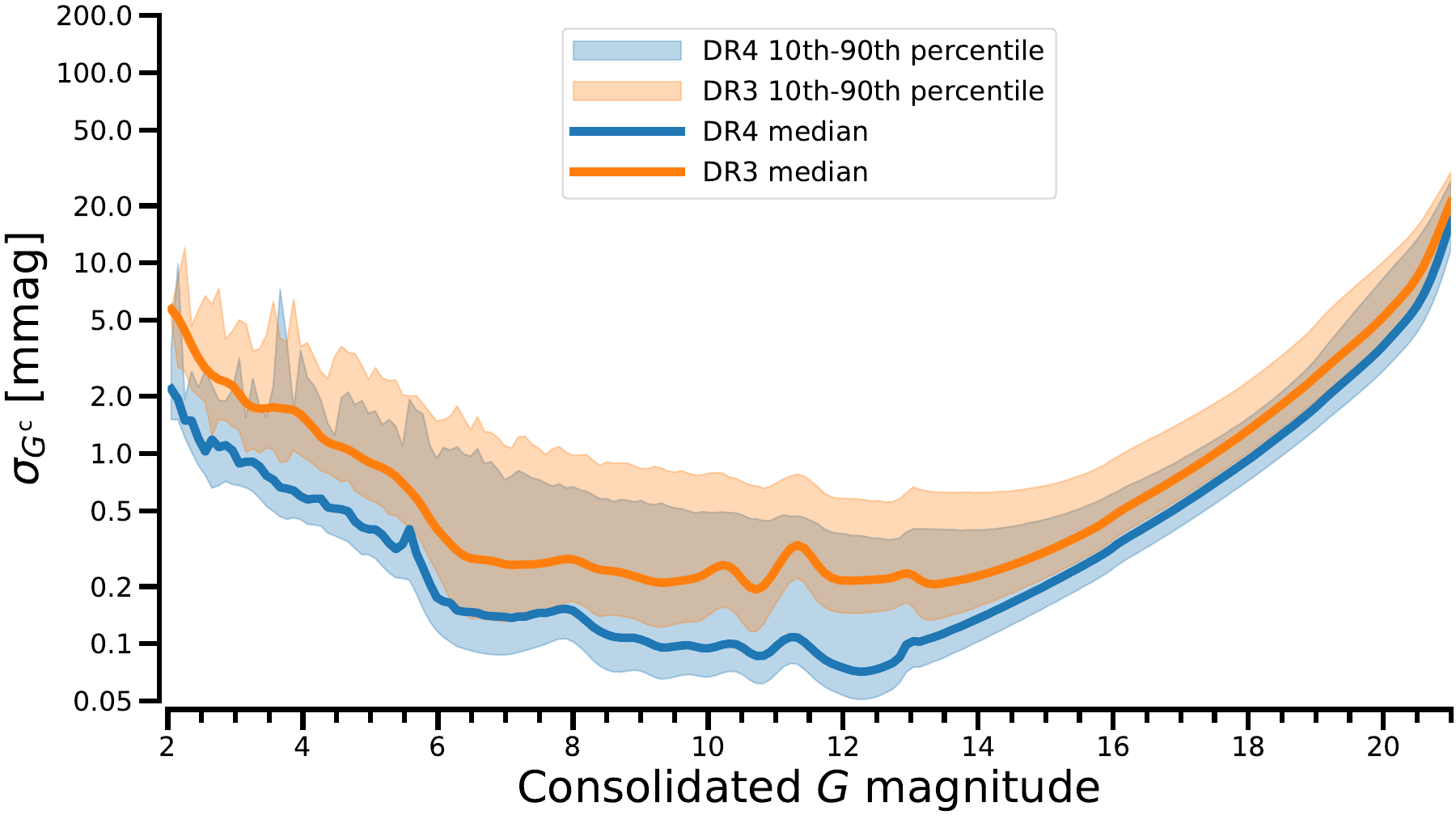}}\\
    \resizebox{\hsize}{!}{\includegraphics[width=\linewidth]{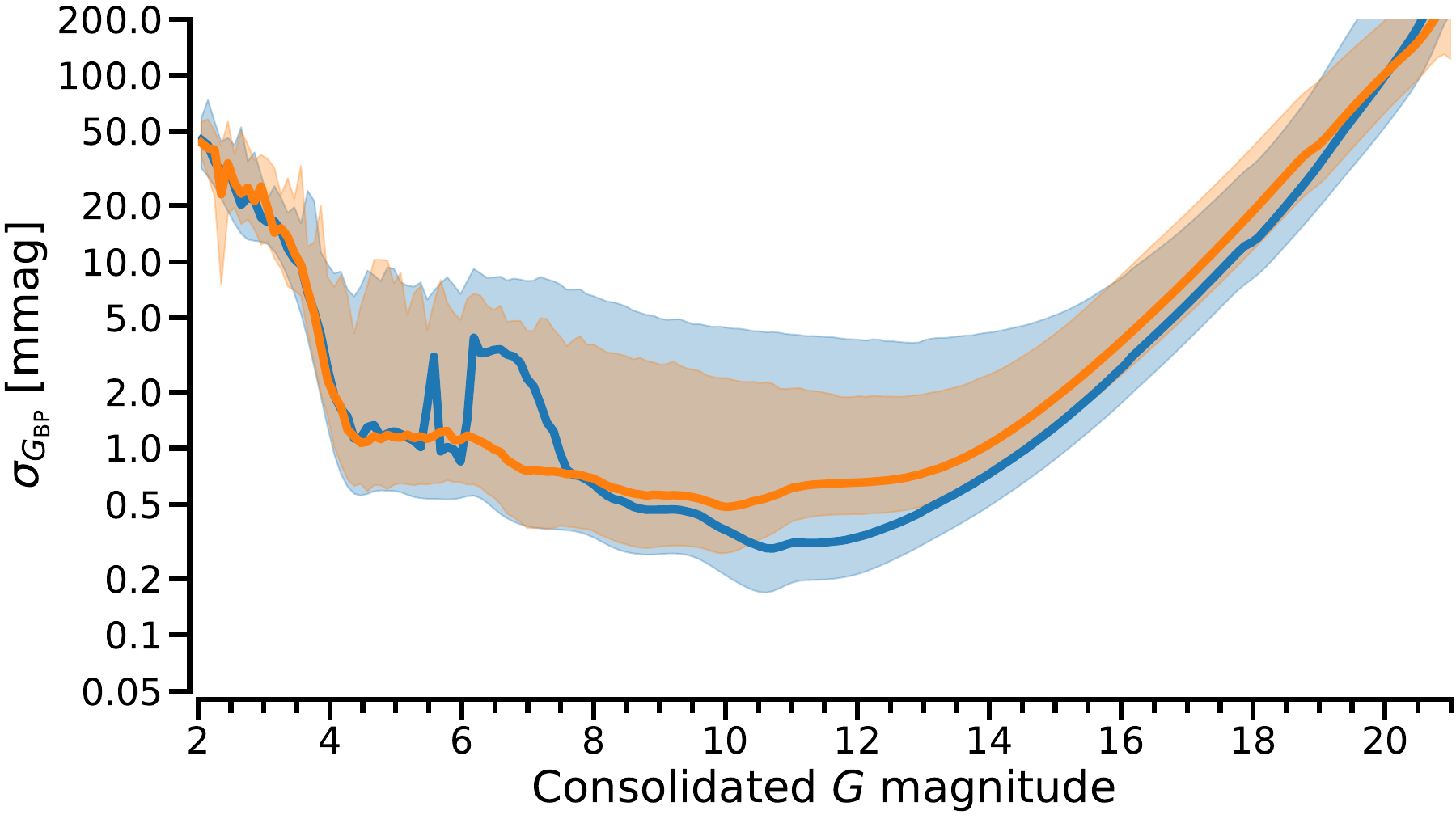}}\\
    \resizebox{\hsize}{!}{\includegraphics[width=\linewidth]{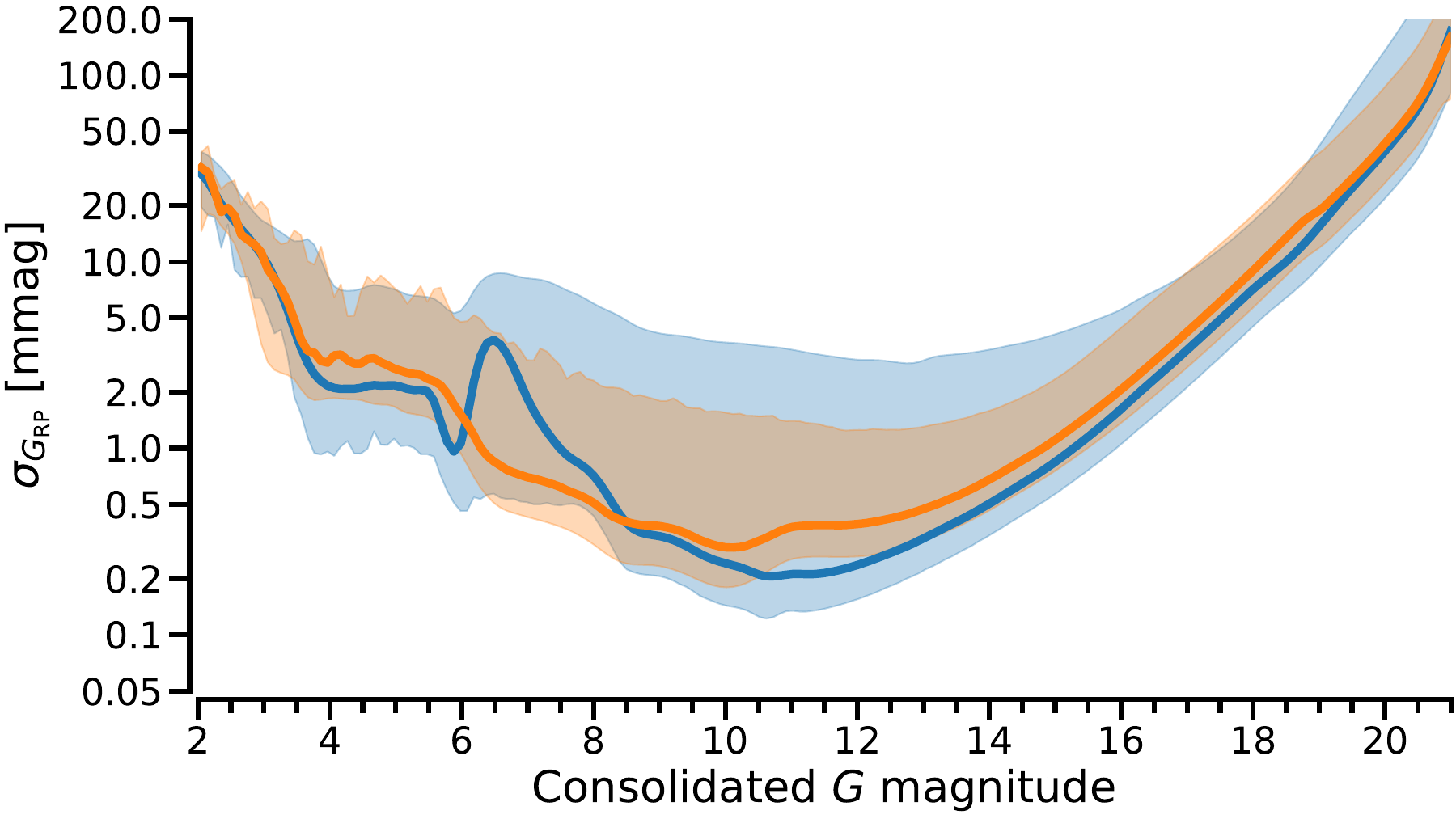}}\\
    \caption{Photometric uncertainties vs.\ consolidated \gmag as listed in \gs. Here only sources with \gcon/\gbp/\grp photometry not explicitly marked as unreliable are included in the statistics. Top panel: uncertainty in consolidated \gmag. Middle panel: uncertainty in \gbp. Bottom panel: uncertainty in \grp. Uncertainties above $0.2$ mag are not shown as in those cases the simple conversion from flux to magnitude uncertainties no longer applies. The meaning of the lines and shaded areas is the same as in the bottom panels of \figref{fig:gs_astrometric_unc}.}
    \label{fig:gs_phot_performance}
\end{figure}

\subsection{\texttt{gaia\_source} photometric properties}
\label{gsphotprop}

\figrefalt{fig:gs_phot_performance} shows the photometric uncertainties for the sources in the \gs table. The origin of the photometry is mostly from PhotPipe (ASP) but for a small fraction of sources the photometry is taken from SIF-CF, SEAPipe, the variable sources pipeline (in the case of RR Lyrae, Cepheids, and eclipsing variables), or from IDU. The horizontal axis in \figref{fig:gs_phot_performance} thus indicates the consolidated version of $G$. The performance is shown only for sources for which the photometry is not explicitly marked as unreliable (in ASP) and is compared to that of \gdr{3}. For the $G$-band photometry the uncertainty improves by the expected factor of $\sqrt{2}$ for all but the faintest magnitudes, and for stars at $\gcon<13$ the improvement is significantly better at factors of 2--3. For the BP and RP photometry the $\sqrt{2}$ improvement is achieved in the range $10\lesssim\gcon\lesssim19$, but the median performance is worse than \gdr{3} at bright magnitudes. This can be traced to a miscalibration of the photometry of sources not used for the internal photometric calibrations \citep[the so-called secondaries,][]{DR4-DPACP-281} which causes an artificial floor of $40$--$50\mmag$ on the uncertainties. If one selects photometric primaries only (bit 1 set in the \fieldName{phot_proc_flag} field) the BP/RP photometric performance is in fact better than that for \gdr{3} over most of the magnitude range (except for the range $6\lesssim\gcon\lesssim8$ in the case of RP). The epoch photometry in BP and RP was also affected by the calibration issue, but an ad-hoc correction has been applied in that case. Refer to \cite{DR4-DPACP-281} for more details.

\subsection{Spectrophotometry}
\label{sec:xp}

Processing of the \xp spectra follows the same principles as for the broad-band photometry. All spectra are first reduced to an internal reference system, which represents the mean instrument over the observational time baseline. Subsequently the transformation from this internal system to an external system is made which puts the spectra on a physical flux and wavelength scale. The internal calibration for \gdr{4} features a number of improvements in the pre-processing steps, such as a better treatment of the sky-background removal and improved handling of \xp spectra obtained in crowded regions. The latter includes de-blending of overlapping spectra and recovery of flux lost from truncated observation windows. Details are given in \cite{DR4-DPACP-288}. A subset of the pre-processed spectra is then further treated in order to produce an internal calibration which is applied to all sources to bring their \xp spectra onto the same mean internal reference system. Although the algorithm adopted for \gdr{4} is largely similar to one used for \gdr{3}, the instrument model definition has been enhanced to better capture the extended wings of the line spread function (LSF), thus allowing for a better characterization of the different features of the LSF in the two focal planes \citep{DR4-DPACP-282}. The internally calibrated spectra are published in the \gaia archive and they are represented in terms of basis functions for which the coefficients and their covariance matrix are provided. This was done also for \gdr{3} \citep{2023A&A...674A...2D} but in \gdr{4} B-splines are used as basis functions instead of Hermite functions. Details of the internal calibration are provided in \cite{DR4-DPACP-282}.

The next step is the external calibration which puts the spectra on and absolute wavelength and flux scale. This is extensively described in \cite{DR4-DPACP-287}. Many improvements were introduced in the calibration process, such as the use of quasar (QSO) and planetary nebula spectra to improve wavelength calibration; an LSF model that accounts for the broad wings of the line spread function; and various improvements to the dispersion and response components of the instrument model. The resulting external calibration of the \xp spectra in \gdr{4} is much better than for \gdr{3}, solving in particular the problems at the blue end of the BP spectra. A magnitude driven systematic remains at the red wavelength end of RP for very bright sources ($\gmag\lesssim8$). The above mentioned change in the representation of the internally calibrated spectra also translates into less unphysical wiggles in the continuum of  \xp spectra represented as SEDs.

In \gdr{4} mean \xp spectra are only published in their representation as basis function coefficients and the corresponding covariance matrix (i.e., the table \fieldName{xp_sampled_mean_spectrum} from \gdr{3} no longer exists). There are two reasons for this choice. The covariance matrix of basis function coefficients cannot be transformed to a covariance matrix on the fluxes in the sample spectra which means that any type of model fitting against the \xp spectra that relies on a likelihood can only be done in the coefficient space. Sampled \xp spectra should only be used for visualization and machine learning applications that do not rely on a likelihood \citep{DR4-DPACP-282,DR4-DPACP-287}. Secondly, transformation of the \xp spectra from their basis function coefficients representation to the externally calibrated sampled form requires a regularization of the transformation matrix. The choice of regularization is not unique. In the DPAC data processing (PhotPipe and the pipelines that make use of the \xp spectra) this matrix was regularised through a hard truncation of the singular values obtained from a singular value decomposition. This choice was made at the stage that PhotPipe data products had to be frozen to meet processing schedule deadlines. Subsequent investigations showed that a hybrid scheme using Tykhonov regularization combined with Savitzky-Golay spatial filtering leads to much better preservation of spectral features in especially the blue end of BP through the suppression of unphysical ringing \citep[details in ][]{DR4-DPACP-287}. Publishing mean spectra as coefficients and their covariance matrix allows users to apply the most suitable external calibration model, including alternative models that might be derived with different choices by the scientific community. A tutorial on working with XP spectra in their coefficient form is provided by \cite{XP-tutorial}.

For users who want to work with sampled \xp spectra in their externally calibrated form the GaiaXPy Python package\footnote{\url{https://www.cosmos.esa.int/web/gaia/gaiaxpy}} \citep{DPACP-311} implements both the transformation matrix used in the DPAC processing and the optimally regularised version. The latter is recommended for scientific use of the \xp spectra, while the version regularised through hard truncation of the singular values is intended to reproduce the spectra used, for example, in the Apsis pipeline (see \secref{sec:objchar}). Again, for modelling applications one should work in the \xp coefficient space. GaiaXPy includes the capability to forward model the coefficients starting from an SED (observed or synthetic). Refer to \cite{DR4-DPACP-287} for more details on using GaiaXPy. 

The external calibration improvements also lead to better synthetic photometry generated from the \xp spectra as shown in \cite{DR4-DPACP-287} and \cite{DR4-DPACP-286}. The synthetic photometry is available directly from \gdr{4} in the \fieldName{synthetic_photometry_gspc} table. Synthetic photometry for passbands other than listed in that table can be generated with the GaiaXPy package.

\subsection{Photometric epoch data}
\label{sec:epochphotpipe}

Time series integrated photometry is included for practically all $2.8$ billion sources in \gdr{4}. This concerns \gmag time series at both the field of view (transit) and CCD level, and \gbp and \grp time series, where available. Time series \grvs are also provided as described in \secref{sec:rvsspectra} and \ref{sec:epochrvs}. This vast set of light curves covers $5.5$ years, including at time scales of less than one minute. A significant new data product is the time series \xp spectra, available for $2.1$ billion sources. The epoch \xp spectra, unlike the mean spectra, are stored in the \gaia archive in a partially calibrated form as arrays of fluxes at each pseudo-wavelength. These are essentially the \xp spectra as obtained after the processing steps that precede the production of the internally calibrated mean spectra (see above). Although epoch spectra are all aligned onto the same pseudo-wavelength grid, they are not flux calibrated and can thus not directly be averaged or compared. To work with epoch spectra one must forward model them (using GaiaXPy) in terms of the SED of the source, which may include a component that varies with time (e.g., brightness, \teff, \logg, for pulsating variables). A worked example of the modelling of a Cepheid variable is presented in \cite{DR4-DPACP-282}.

\section{Spectroscopic data products}
\label{sec:spectroscopicdp}

\gdr{4} contains a very large increase in the RVS spectroscopic data. Some 27 billion CCD spectra were processed, from which the following data products were derived: $6.9$ billion epoch spectra for 296 million sources at the field of view (FOV) transit level (combining up to three CCD transits), 250 million mean source spectra, 250 million radial velocities, and 7 million line broadening parameters (\vbroad in the \gaia archive), and \grvs magnitudes for 230 million sources. These data products are provided without any filtering but with extensive data quality indicators which are used to identify the 85 million robust radial velocities, the 2.6 million robust \vbroad values, and the 130 million valid \grvs magnitudes. Summary data for all 312 million sources processed by the RVS pipeline \citep{DR4-DPACP-241} can be found in the ASR table.

RVS spectra were processed differently, depending on the \grvsext magnitude of the sources, leading to various discontinuities in the statistical properties of the spectroscopic data products. The \grvsext magnitude is estimated from $G$ and \grp photometry and is used in branching decisions in the RVS processing pipeline. Table 1 in \cite{DR4-DPACP-241} provides a convenient overview of the \grvsext boundaries at which the RVS pipeline switches processing method. These should be kept in mind when using the \gdr{4} spectroscopic data (including derived data products such as astrophysical parameters). The vast majority of RVS data products are for sources at $\grvs>14$, implying that most epoch spectra and a large fraction of the mean spectra have signal to noise ratios below unity. These data should be treated with care. The extensive set of data quality indicators is described in \cite{DR4-DPACP-241} and the \gdr{4} online documentation \citep{2026dr4reptE...6S}.

\subsection{RVS spectra and \grvs}
\label{sec:rvsspectra}

The processing steps to turn raw RVS CCD spectra into epoch spectra and mean spectra per source are summarised in \cite{DR4-DPACP-241}. Further details on epoch spectra processing are provided in \cite{DR4-DPACP-240}. The resulting deblended (when needed) and calibrated spectra are published in the form of epoch spectra at the FOV transit level, combining up to three CCD transits, and as per source mean spectra by combining the epoch spectra. The spectra are published as flux vs.\ wavelength tables through the DataLink protocol \citep{DR4-DPACP-209}. Different continuum normalization methods are used depending on the magnitude of the source, the effective temperature of the template spectrum used, and the flux recorded in the spectrum. Details are given in \cite{DR4-DPACP-241} and \cite{DR4-DPACP-240}. The wavelength scale of the epoch spectra is only corrected for the barycentric velocity of \gaia, while the wavelengths of the mean spectra are in the stellar reference frame, except for emission line stars where no radial velocity could be computed. For the latter, mean spectra are in the barycentric frame. In total $6.9$ billion epoch spectra and 250 million mean spectra are published, of which 83\% and 40\%, respectively, have $\snr<1$. Guidance on data quality indicators can be found in \cite{DR4-DPACP-241}. 

Fluxes of the epoch and mean spectra are summed to obtain the magnitude in the RVS passband, \grvs. Details of this process are given in \cite{DR4-DPACP-241}, including how the epoch and mean magnitudes are marked as valid or not. For sources that are suspected double-lined spectroscopic binaries (SB2) and emission line stars no mean magnitudes are provided, even if the published epoch magnitudes are valid. For faint sources the background (over-)subtraction may lead to negative flux values. In that case, no magnitudes or uncertainties are calculated. Uncertainties on the valid epoch fluxes and magnitudes are empirically scaled to account for underestimation of raw uncertainties. The time series \grvs magnitudes represent a valuable new resource for variability studies. Statistical properties of these data are described in \cite{DR4-DPACP-243}.

\subsection{Radial velocities and \vbroad}
\label{sec:vrad}

The spectra discussed above form the basis for deriving time series and per source mean radial velocities and line broadening parameters. The results are listed in the ASR table with a flag indicating whether a \vrad or \vbroad value is considered valid. For the majority of sources with a radial velocity the value was determined using the single star model. Some $1.5$ million sources were assumed to be astrometric binaries from a preliminary NSS pipeline solution. For these sources the spectra are corrected for the apparent wavelength shift induced by the astrometric orbital motion of the photocentre (the Doppler shift due to the orbital motion is not removed). For a subset of 640 thousand of these sources, the astrometric orbital parameters were used to derive a systemic radial velocity \citep[for details see][]{DR4-DPACP-241,DR4-DPACP-236}. A specific treatment of double-lined spectra was also included in order to derive optimal epoch and mean radial velocities. Sources with a high fraction of double lined spectra were marked as SB2 and further processed by the NSS pipeline (see \ref{sec:nss}). For these sources no mean radial velocities are listed, only time series are provided. Guidance on how to handle the latter is provided in \cite{DR4-DPACP-241}.

Epoch radial velocities from single lined spectra are derived through a comparison to template spectra, using a variety of methods. For each epoch RV a flag indicates whether it is invalid and for what reason. In addition, statistics of the time series for each source are given in ASR. For details, see \cite{DR4-DPACP-240} and \cite{DR4-DPACP-243}. Outputs of the processing at transit level are combined into per source mean radial velocities. Different combination methods are used for sources brighter and fainter than $\grvsext=11$, and a specific treatment is done for a small number of sources where the epoch RVs appear to depend strongly on the scan angle, which could be due to partially resolved binaries or extended sources (cf.\ \secref{sec:spurious-signal}). The radial velocity uncertainties are externally calibrated against APOGEE DR17 \citep{2022ApJS..259...35A}. Both raw and calibrated uncertainties are provided in ASR. An extensive validation of the mean radial velocities was done. This resulted in the classification of RVs as valid or invalid, the details of which can be found in \cite{DR4-DPACP-233}, \cite{DR4-DPACP-249} and \cite{DR4-DPACP-241}. The latter paper illustrates how the median of the invalid RVs as a function of position in the sky very clearly reveals the expected pattern from differential Galactic rotation and the Sun's peculiar velocity, thus demonstrating that the large collection of RVs at the faint end of the survey contains statistically valuable information \citep[see also][]{DR4-DPACP-215}.

For sources at $\grvsext<12$ the CCD level spectra allow for an estimation of the line broadening parameter \vbroad, which indicates a broadening of spectral lines beyond that expected from the RVS line spread function. This broadening can be indicative of stellar rotation, but may also include effects such as unmodelled instrumental broadening or unresolved binarity \citep{2025A&A...693A.214H}. Line broadening is estimated at the transit level, thus providing time series \vbroad measurements, and combined into a mean \vbroad value per source. Details of how \vbroad is derived and validated can be found in \cite{DR4-DPACP-241} and \cite{DR4-DPACP-242}. Some $2.6$ million valid \vbroad measurements are available for sources at $\grvsext<11$ out of a total of 7 million out to $\grvsext=12$.

\begin{figure}
    \resizebox{\hsize}{!}{\includegraphics[width=\linewidth]{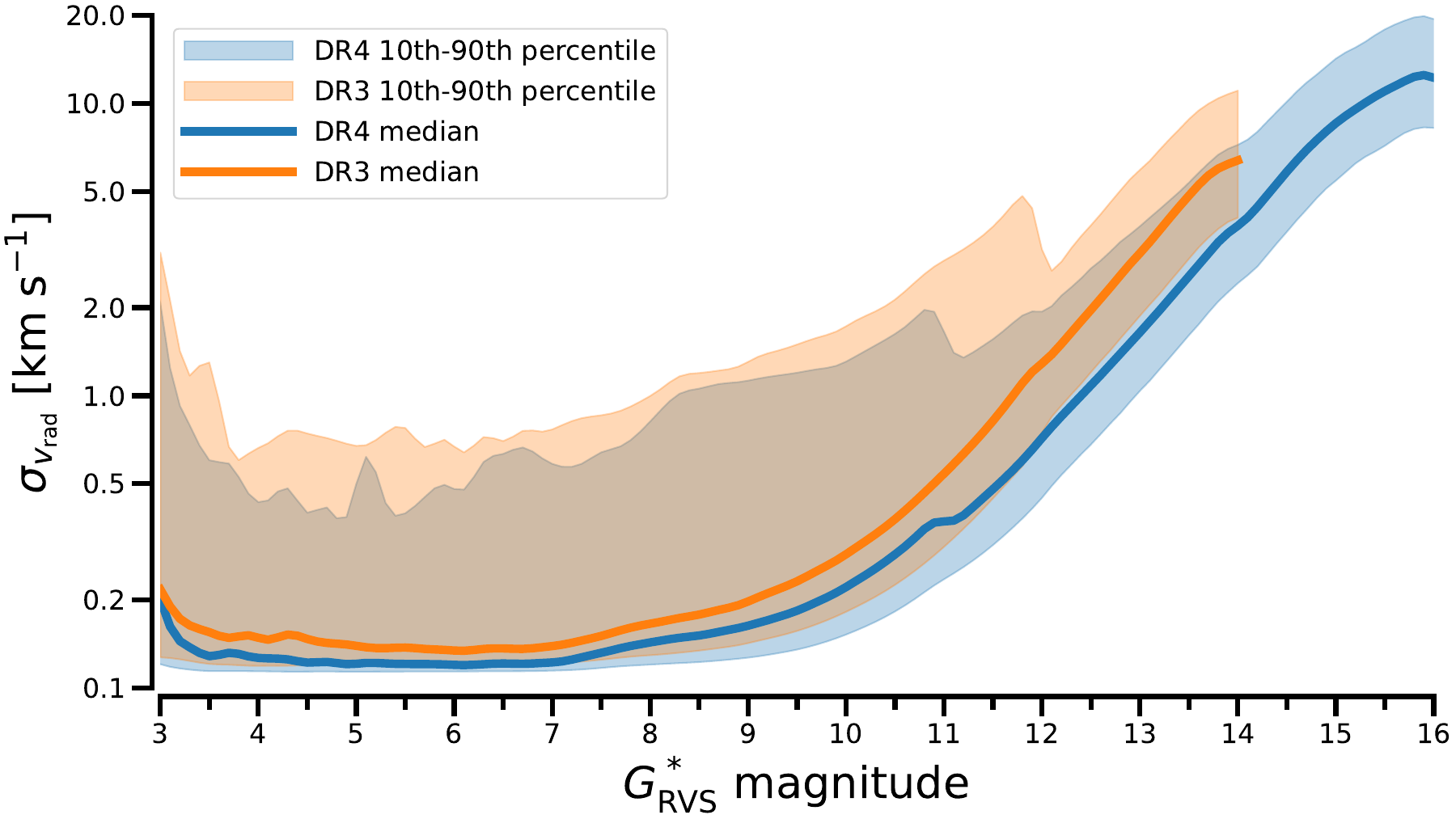}}
    \caption{Radial velocity uncertainties vs.\ \grvs as listed in \gs. The value of \grvs was replaced by \grvsext in cases where the \grvs magnitude was marked as invalid in ASR. The meaning of the lines and shades is the same as in the bottom panels of \figref{fig:gs_astrometric_unc}.}
    \label{fig:gs_rv_performance}
\end{figure}

\subsection{\texttt{gaia\_source} spectroscopic properties}
\label{sec:gsspectroscopic}

\cite{DR4-DPACP-241} give some examples of the ways in which users of \gdr{4} can put together more complete spectroscopic samples by relaxing some of the filtering and include data products marked as invalid. The sample recommended for use by the Gaia Collaboration is included in the \gs table and we summarise the properties here. \figrefalt{fig:gs_rv_performance} shows the radial velocity uncertainties as listed in \gs. All sources with a radial velocity in \gs are included. The horizontal axis shows \grvsstar which is equal to \grvs if it is marked as valid in ASR, otherwise it is replaced by \grvsext. The performance is compared to that of \gdr{3} and it can be seen how at the faint end ($\grvsstar>11$) the expected $\sqrt{2}$ gain in precision, or better, is achieved. Note also that the \gdr{4} radial velocity survey is two magnitudes deeper. The kinks in the performance curves seen at $\grvsstar\sim11$ and $\grvsstar\sim12$ mark changes in the observation or processing strategy \citep{DR4-DPACP-241}. The performance is shown for a mix of different effective temperatures, surface gravities and metallicities. Refer to the online documentation for figures of the performance differentiated by spectral type \citep{2026dr4reptE...6S}.

\subsection{Spectroscopic epoch data}
\label{sec:epochrvs}

Time series radial velocities were published for a small sample of variable stars as part of \gdr{3} \citep{2023A&A...674A...1G} and for some ten thousand long period variables as part of the Focused Product Release \citep{2023A&A...680A..36G}. \gdr{4} contains time series for all spectroscopic data products; radial velocities, \vbroad, \grvs, and RVS spectra. Seven billion epoch spectra at the FOV transit level are provided for 296 million sources, from which some $1.4$ billion epoch RVs were extracted for 40 million sources brighter than $\grvsext=14$ (at fainter magnitudes no epoch RVs are provided). Epoch RVs are provided separately for double and single lined spectra. Time series RVS spectra in \gdr{4} are a combination at the field of view transit level of up to three CCD spectra. Individual CCD spectra are not provided. Time series \grvs data are provided for all sources but at $\grvsext>14.4$ all values are flagged as invalid. Likewise, time series \vbroad data exist for all sources at $\grvsext\leq12$ but the values are all marked invalid for sources with $\grvsext>11$.

This enormous set of epoch data from the RVS will surely contain many scientific gems but does mostly concern faint sources with spectra at signal to noise ratios below one. Before using the time series it is therefore prudent to make pre-selections of sources based on the data quality indicators. Guidance on this aspect is provided in \cite{DR4-DPACP-240} (epoch RVs and spectra), \cite{DR4-DPACP-243} (statistical properties of time series RVs, \vbroad, \grvs), \cite{DR4-DPACP-241} (overview RVS data processing), and \cite{DR4-DPACP-242} (\vbroad determination). Users of the RVS time series data are strongly encouraged to consult these papers and the \gdr{4} online documentation.

\section{Astrophysical characterization of sources}
\label{sec:dl4}

\subsection{Non-single stars}
\label{sec:nss}

\begin{figure}[t]
    \resizebox{\hsize}{!}{\includegraphics[width=\columnwidth]{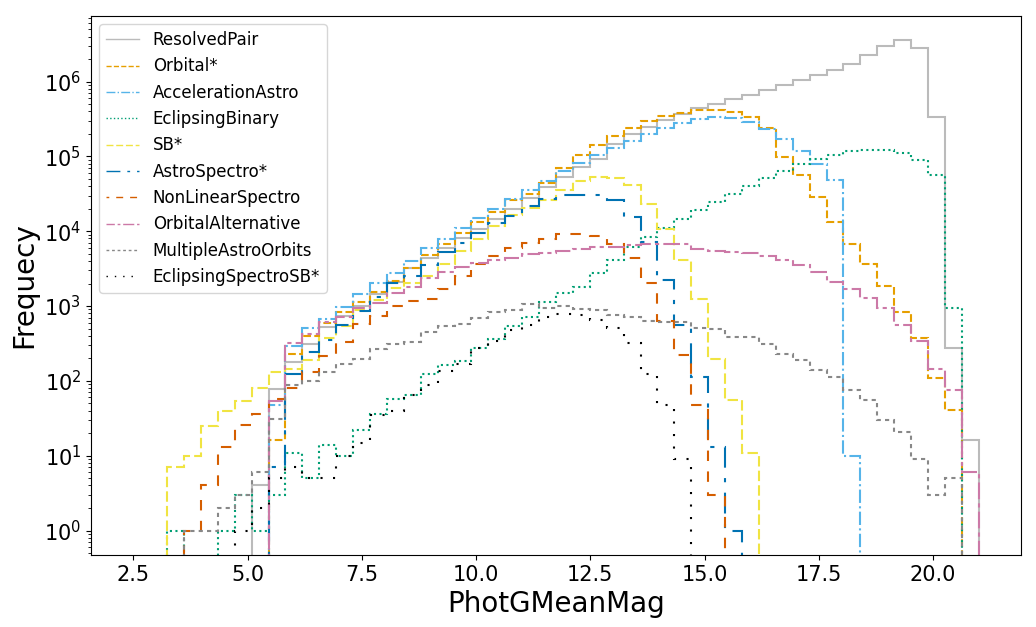}}
    \caption{Histograms of the magnitude distribution of non-single stars of various solution types. Figure adapted from \cite{2026gdr4.reptE..11A}.}
    \label{fig:nss_gmag_histo}
\end{figure}

\gaia's third data release for the first time featured a catalogue of non-single stars, including double stars, stars with substellar mass companions, and stars with compact companions \citep{2023A&A...674A..34G}. The hidden treasure that \gdr{3} hinted at is now fully revealed with the vastly expanded non-single star catalogue in \gdr{4}. Availability of all the underlying time series complements the NSS catalogue and allows for further discovery beyond the parameter space probed in the \gaia data processing, including through combining with other data sets. \gdr{4} features the following subsets of NSS, illustrated in \figref{fig:nss_gmag_histo}, built from the astrometric, radial velocity, or photometric time series, and combinations thereof. Two-body orbital solutions are provided for $5.9$ million sources for a large variety of solution types, including $4$ million unresolved astrometric binaries (`Orbital*' in \figref{fig:nss_gmag_histo}), $1.2$ million eclipsing binaries, 370 thousand spectroscopic binaries (`SB*'), and 260 thousand solutions that combine photometry and radial velocities (`EclipsingSpectroSB*') or astrometry and radial velocities (`AstroSpectro*'). Acceleration solutions for unresolved binaries are provided for some $3.5$ million sources. This includes about 80 thousand spectroscopic solutions with a radial velocity trend (`NonLinearSpectro') while the rest are astrometrically detected accelerations (`AccelrationAstro'). A few thousand variability induced mover (VIM) solutions are also presented, as well as solutions compatible with more than two bodies being involved (e.g., `MultipleAstroOrbits' for astrometric solutions in \figref{fig:nss_gmag_histo}). New in \gdr{4} are the 23 million resolved pair solutions (`ResolvedPair'). These are mostly common proper motion pairs (20 million) with the rest showing various degrees of measurable orbital motion effects. Among the resolved pairs there are candidate triples or even higher order systems \citep{DR4-DPACP-299}. Additional orbital solutions for a small set of resolved pairs (not included in \gdr{4}) can be found in \cite{DR4-DPACP-234}. \gdr{4} also lists, in a separate table, 10 million optical pairs considered unbound chance alignments of stars on the sky.

Astrometric NSS processing for \gdr{4} starts from the epoch astrometry presented in \secref{sec:epochastrometric}. Various sample selection and data quality filtering criteria are applied which are described in detail in the online documentation \citep{2026gdr4.reptE..11A}. Subsequently, the epoch astrometric data is averaged per field of view transit (i.e.\ over up to nine AF CCD transists) before analyzing the time series. Processing explicitly accounts for the possible presence of spurious periodic features due to the scanning law (\secref{sec:spurious-signal}). For \gdr{3} the least complex NSS model was preferred as the published solution. For \gdr{4} several models were tried for a given source and then the best one was selected for publication based on the Bayesian Information Criterion. Acceleration solutions were tried for all sources as part of the AGIS processing and a subset was retained for publication. Processing details for unresolved astrometric binaries can be found in \cite{DR4-DPACP-216}. For resolved pairs and substellar companions refer to \cite{DR4-DPACP-299} and \cite{DR4-DPACP-223}, respectively.

Spectroscopic NSS processing starts from the epoch radial velocities and epoch RVS spectra to arrive at several types of solutions for single- and double-line spectroscopic binaries. Details can be found in \cite{DR4-DPACP-269} and \cite{DR4-DPACP-270}. In a separate process, known orbital parameters of astrometric binaries were used to extract from cross-correlation functions of RVS spectra against a template spectrum the spectroscopic orbit parameters even when the individual RVS spectra appear too noisy for an independent spectroscopic solution. This line integral analysis (LIA) process led to spectroscopic parameters for 640 thousand astrometric binaries which are published in a separate table (\fieldName{rvs_two_body_orbit}). Details are given in \cite{DR4-DPACP-236}. Astrophysical characterization of eclipsing binaries started from an input list of $2.4$ million sources identified in the variable source pipeline (\secref{sec:vari}). For $1.2$ million cases the solution is published in \gdr{4}. Details of the processing can be found in \cite{DR4-DPACP-300}.

A highlight in \gdr{4} are catalogues of substellar companions and candidate exoplanets described extensively in \cite{DR4-DPACP-248} and \cite{DR4-DPACP-292} (included in the `OrbitalAlternative' category in \figref{fig:nss_gmag_histo}). These two catalogues are based on a separate astrometric NSS pipeline, the `exoplanet pipeline' which is an upgrade from the pipeline presented in \cite{2023A&A...674A..10H} and is described in detail in \cite{DR4-DPACP-223}. Exoplanets and substellar companions were searched for in a large sample that is volume complete within 200 pc and complemented by the list of objects that was processed for \gdr{3} \citep{2023A&A...674A..10H}. After several filtering steps on the astrometric solutions, \num{150059} orbit solutions with astrometric mass function less than $0.5$~\msun were retained for publication in \gdr{4} (of which only a fraction are genuine substellar objects or exoplanets). We stress that with the publication of the epoch astrometry for all sources in \gdr{4}, users of the data will have ample opportunity to reproduce and/or improve the orbital solutions, combine \gaia astrometry with their own data sets (radial velocities, transits, imaging), and search for exoplanets beyond the parameter space covered by \gdr{4}. In this context it is important to note that due to an oversight in the data filtering for NSS processing, the epoch astrometry collected before November 29, 2014 was not used. These data can (and should) of course be included in analyses of the epoch astrometry. Finally, additional effort was dedicated to producing orbital solutions for known exoplanets by combining existing radial velocities with \gaia's astrometry \citep{DR4-DPACP-293}, and to the production of a second catalogue of transiting exoplanet candidates \citep{DR4-DPACP-256}. A dedicated analysis was done to look for dormant black holes in binaries, resulting in 23 new systems \citep{DR4-DPACP-225}. Again, there is a vast scope for users of \gdr{4} to make their own discoveries of compact objects in binary systems, either starting from the NSS solution in \gdr{4} or making new searches in the time series data.

We end this section by pointing out a few noteworthy items. Additional information on stellar multiplicity is provided in the \fieldName{nss_multiplicity} table which lists for a given source all pairs in which it was analysed jointly with another source. The chain of links between source pairs can indicate the presence of triples or higher order multiples (for a small list of pairs), or can alert the user to source pairs that have been processed together in very crowded regions (leading to many optical pairs that are linked in this table). For details consult the online documentation. Masses of NSS components are provided in the \fieldName{nss_masses} table. Details of the derivation of the masses are given in the online documentation \citep{2026gdr4.reptE..11A}. As discussed in \secref{sec:gaiasource}, in the \gs table the NSS barycentre parameters (parallax, proper motion, radial velocity) may supersede the values from AGIS and the RVS processing. A misconfiguration of the filtering rules at the input stage of the NSS pipeline prevented the processing of stars brighter than $G=5.7$. This was remedied by an additional processing run which corrected the filtering process. The resulting NSS solutions can be found in the tables ending in `\fieldName{_supp}', including sources at fainter magnitudes which were also affected by the filtering issue. Lastly, the production of the overall NSS catalogue prioritised purity over completeness, leaving a large discovery space for the users of \gdr{4}. To facilitate explorations of NSS data, the software package \texttt{nsstools}\footnote{\url{https://www.cosmos.esa.int/web/gaia/dr4-nss-tools}} will be updated and enables users to: convert the correlation matrix and uncertainties into the covariance matrix of the NSS solutions; compute transit astrometry from the CCD data; fit orbits and produce plots of orbits.

\subsection{Solar system objects}
\label{sec:sso}

Solar system object (SSO) astrometry based on the \gdr{4} observation time baseline was presented in preliminary form as part of the Focused Product Release \citep[FPR][]{2023A&A...680A..37G}. \gdr{4} SSO astrometry is based on the same \gaia measurements but presents several major improvements \citep{DR4-DPACP-262} and a number of new data products, the latter including an asteroid taxonomy based on \xp reflectance spectra \citep{DR4-DPACP-271} and physical properties of asteroids inferred from the analysis of the \gmag, \gbp, and \grp epoch photometry \citep{DR4-DPACP-272}. The \gdr{4} view of asteroid families is described in \cite{DR4-DPACP-263}. 

Improvements in the \gdr{4} SSO pipeline consist of: a better centroiding of the images of SSOs by accounting for image motion during a focal plane transit, leading to more accurate image locations and more realistic uncertainties at the bright end; a correction of the issues with orbit production for the FPR \citep{2023A&A...680A..37G}; and a more complete dynamical model accounting for perturbations from the planets, Pluto, and the 22 largest asteroids. The SSO archive table structure has been revised for \gdr{4}, all tables are linked exclusively through the \fieldName{source_id} which can be used to join tables \citep[see][]{DR4-DPACP-262}, and object categories are now identified through the \fieldName{type} field. 

Overall there are \num{436551} SSOs in \gdr{4}, including 314 comets, 42 natural satellites, 192 Kuiper Belt Objects, and 1957 unidentified SSOs. The latter are objects which have no counterpart in the Astorb database\footnote{\url{https://asteroid.lowell.edu/astorb/}} as of January 15, 2025. The large majority of objects are asteroids, spanning the range from near-Earth asteroids to Trojans. The \gdr{4} sample is more complete compared to the FPR at the expense of including some objects with only one focal plane transit. As a complement to the main SSO tables a table containing all the on-board detections corresponding to known SSO transits (\fieldName{onboard_sso_af_detection}) is presented which lists low accuracy epoch coordinates $(\ra,\dec)$ derived from the observation times in SM and the spacecraft attitude. Although less accurate (at $\sim45$\mas along-scan and $\sim50$ across-scan) this table presents a homogeneous and more complete list of SSO observations, including the cases where the AF measurements were discarded from the processing. This table forms a valuable complement to the main SSO astrometry with uncertainties that are significantly better than most ground based SSO astrometry.

SSO photometry in \gmag, \gbp, \grp is presented and discussed in \cite{DR4-DPACP-272}. Asteroid light curves collected by \gaia allow for a successful inversion of the brightness variations in terms of a spin period, pole orientation, and asteroid shape parameters in \num{55510} cases. The physical parameters were validated against the Light Curve Data Base \citep[version 4.0,][]{2021pds..data..187W} and the Database of Asteroid Models from Inversion Techniques \citep{2010A&A...513A..46D}. Good agreement in spin periods and pole orientations demonstrates the good quality of the inversions, also for asteroids where \gdr{4} is the only or most important source of brightness measurements. The accuracy of the asteroid measurements was further verified against high resolution models of (21) Lutetia and (2867) \v{S}teins to be of order $0.01$--$0.02$ magnitudes in \gmag. Physical parameters of the inversion should be interpreted in the context of the assumed asteroid shape model of a triaxial ellipsoid.

Reflectance spectra for SSOs, built from the XP spectra of these objects, divided by the mean spectrum of solar type stars, were first presented with \gdr{3} \citep{2023A&A...674A..35G}. \gdr{4} contains reflectance spectra for \num{100648} SSOs, including 15 comets and 21 natural satellites. Several improvements in the quality of the reflectance spectra are mentioned in \cite{DR4-DPACP-271}: the systematic reddening of the spectral slope below 550~nm, noticed by \cite{2023A&A...669L..14T}, has largely been removed by using a better choice of the solar analogue spectrum used to compute the reflectance; the overlap region between the BP and RP spectra is now avoided in the construction of the reflectance spectra which solves the problem of spurious bands occurring in that region \citep[cf.][]{2023A&A...671A..40G}; and the shift of the centre of the V-band around 900~nm and the underestimation of its depth, noted by \cite{2023MNRAS.519.2917O}, have been mitigated. Users of the data are still advised to avoid the spectral bands towards the blue and red edges of the spectra where the BP and RP fluxes are rather noisy. Validation of the spectra in \cite{DR4-DPACP-271} shows much better agreement with the literature and the large number of spectra allows for an unsupervised taxonomic classification. The fuzzy classification used in \cite{DR4-DPACP-271}, where spectra are assigned to multiple classes with some probability, results in 33 taxonomic classes. It is shown that using the most probable and second most probable class pairs is more informative and can be used to look for intermediate spectral types revealed by the rich \gdr{4} set of reflectance spectra. Spectra for comets and natural satellites offer interesting new information which, for example, in the case of some moons of Jupiter can contribute to tracing their origins as captured and disrupted asteroids.

\subsection{Variables}
\label{sec:vari}

\gaia has collected a unique set of time series data that encompasses quasi-simultaneous, imaging, astrometry, photometry, spectra at low and intermediate resolution, and radial velocities. \gdr{4} exposes the full power of this survey for the first time and the variability processing brings together many of the time series data products in the largest classified variable source survey to date \citep{DR4-DPACP-255}. The resulting \gdr{4} variability catalogue is mostly based on the \gmag/\gbp/\grp time series, but for specific classes of sources the radial velocity and \grvs time series, the astrometric time series, as well the RP spectral time series were employed. \gdr{4} contains 281 million sources considered variable and another 111 million considered as possibly variable \citep{DR4-DPACP-244}. This supervised general variability detection step was followed by a general classification of variable sources which resulted in the grouping of 27 million sources into 36 variability types \citep{DR4-DPACP-258}. For 102 million sources a neural network was employed to provide a latent space representation of their variability characteristics, using the $G$-band time series in combination with mean \xp and RVS spectra \citep{DR4-DPACP-298}. This resulted in a latent space of 18 dimensions which can be exploited by the user for applications such as finding similar variable sources, outlier detection, or selection of variable types as groups in the latent space.

Specialised modules focused on characterizing specific types of variable sources. The variability of 2 million active
galactic nuclei is studied in \cite{DR4-DPACP-267}. The characterization of \num{246380} RR Lyrae and \num{19339} Cepheids variables is described in \cite{DR4-DPACP-274} and \cite{DR4-DPACP-275}, while \cite{DR4-DPACP-304} present a study of machine learning applied to RR Lyrae which is aimed at improving the sample completeness. A search for compact companions through ellipsoidal modulations in light curves is described by \cite{DR4-DPACP-266} who present 6224 candidates. The detection and parametrization of $2.4$ million eclipsing binaries is presented in \cite{DR4-DPACP-264}, while the astrophysical modelling of a large subset ($1.2$ million) of these systems is described in \cite{DR4-DPACP-300}. As demonstrated already by \cite{2022A&A...663A.101P}, the \gaia survey is also capable of detecting transiting exoplanets. In \gdr{4} 1007 systems are presented in \cite{DR4-DPACP-256}, including 362 previously unreported transiting-planet candidates. The characterization of $4.4$ million long period variables is detailed in \cite{DR4-DPACP-254}, while the variability in $18$ million solar like stars from rotational modulation, magnetic activity cycles, and flares is presented in \cite{DR4-DPACP-305}. A catalogue of variability in 323 pre-main sequence oscillators and \num{218341} young stellar objects is presented in \cite{DR4-DPACP-276} and \cite{DR4-DPACP-250}, respectively. Newly featured in \gdr{4} is a catalogue of 468 symbiotic stars, including 75 newly discovered cases \citep{DR4-DPACP-291}. The epoch astrometry was exploited in combination with photometry to identify 1360 micro-lensing candidates, among which 482 were previously unknown \citep{DR4-DPACP-251}. Lens mass estimates are provided in  192 cases and these include eight brown dwarfs, 17 neutron stars, and 11 black holes. Finally, the publication of CCD-level \gmag-band time series allows for studying variability on very short time scales. Short-time scale variability was characterised for $8.4$ million sources in \gdr{4} using the methods outlined in \cite{2017MNRAS.472.3230R} and \cite{2018A&A...620A.197R}. Refer to \cite{DR4-DPACP-255} for an extensive overview of the variability processing, which includes a table with the number of objects per variability type.

We point out a number of things to keep in mind when using the variability contents of \gdr{4}, of which the spurious variability signals were already discussed in \secref{sec:spurious-signal}. The best class labels in the \gs table are a merger of the labels assigned in \cite{DR4-DPACP-258} and those assigned in the specialised processing modules. The labels in \gs thus cover more sources, 46 million in total. Contrary to previous \gaia data releases, the \gmag-band time series as used in the variability processing is not published, instead the raw time series for each source are published with \gdr{4}. In the variability processing the transit level \gmag-band magnitudes were recomputed from the CCD-level magnitudes. This recomputed value can be reconstructed from the published time series and the processing flags provided in the table \fieldName{vari_epoch_flags}.

\subsection{Astrophysical parameters and object characterization}
\label{sec:objchar}

\gdr{2} presented astrophysical parameters (APs) for stellar sources based on integrated photometry and parallaxes \citep{2018A&A...616A...8A}, which was extended in \gdr{3} to parameters based on the \xp and RVS spectra, as well as extragalactic sources \citep{2023A&A...674A..26C}. \gdr{4} features a large increase in the number of sources for which APs are provided thanks to \xp and RVS spectra being available to fainter magnitudes with increased completeness. The APs cover the classic stellar physical parameters and stellar atmospheric composition measures such as global metallicity, global alpha-element abundance, and specific abundances for 21 chemical species (of which eight are new in \gdr{4}). Interstellar medium parameters are given in the form of several estimates of the extinction and reddening per source, a total galactic extinction map, and parameters of diffuse interstellar bands derived from stacked RVS spectra \citep[cf.][]{2023A&A...680A..38G}. Specialised APs are provided for hot stars, emission line stars, and ultra-cool dwarfs. Parameters are also provided for galaxies and quasars (for more on the extragalactic content of \gdr{4} see \secref{sec:extragalactic}). Source classifications are provided by various modules, including an unsupervised classification and outlier detection. New in \gdr{4} are epoch APs for ultra-cool dwarfs, Cepheids, and RR Lyrae based on epoch \xp and RVS spectra.

When using the rich set of astrophysical parameters in \gdr{4} one should keep in mind that in most cases APs are derived from the mean \xp/RVS spectra. The APs for variable and non-single stars should thus be treated with care. As is the case for all the higher level data products, the quality depends not only on the analysis methodology and the models employed, but also on the quality of the input data. The table structure has been revised for \gdr{4} in order to make it easier to find specific data products from the names of the Apsis module that produced these. Details can be found in the papers listed below and in the online documentation. The \gs table also features a consolidated set of astrophysical parameters, meaning that the `best' parameters for a given source are listed, originating from different Apsis modules, where up to \gdr{3} the astrophysical parameters came exclusively from the Generalised Stellar Parametrizer Photometry (GSP-Phot) module. The origin of APs listed in \gs is indicated with flags (\fieldName{ap_origin}, \fieldName{extinction_origin}).

An overview of the astrophysical parameter pipeline (Apsis) and its outputs is contained in \cite{DR4-DPACP-237}. \cite{2026A&A...711A..62J} present the updated version of the Discrete Source Classifier (DSC) module. \cite{DR4-DPACP-265} describe the derivation of APs from the RVS spectra for some 35 million stars, including abundances for 21 chemical species for a few hundred up to 3 million stars, depending on the species. \cite{DR4-DPACP-239} describe the emission line stars module, and \cite{2026A&A...714A.344C} present the updated final luminosity, age, and mass estimator (FLAME) module, which determines luminosities, masses, and ages. Apsis relies extensively on stellar atmospheric models and simulated spectra, as described in \cite{DR4-DPACP-192}. Validation of Apsis results is described in \cite{DR4-DPACP-245} and in \cite{DR4-DPACP-215}. More information can be found in the online documentation \citep{2026gdr4.reptE..16U} and in technical notes that will be made publicly available with \gdr{4}\footnote{\url{https://www.cosmos.esa.int/web/gaia/public-dpac-documents}}. The above papers should be consulted for detailed guidance on the use of the astrophysical parameter contents of \gdr{4}, including caveats and how to filter on data quality.

\subsection{Extragalactic content}
\label{sec:extragalactic}

As in \gdr{3} \citep{2023A&A...674A..41G}, the extragalactic content of \gdr{4} is published in the tables \fieldName{qso_candidates} and \fieldName{galaxy_candidates}. These tables integrate the results from all processing modules dedicated to extragalactic sources and the way they are built from these inputs is described in the \gdr{4} on-line documentation \citep{2026gdr4.reptE..17T}.  They consist of classifications based on the photometric light curves and \xp spectra, as well as source characterisations such as redshifts or host galaxy morphology. The QSO table also flags sources selected for the celestial reference frame \gcrf{4} \citep{DR4-DPACP-229}. Overall, \gdr{4} contains \num{5370820} and \num{8120093} quasar and galaxy candidates respectively.

\begin{figure}
    \resizebox{\hsize}{!}{\includegraphics[width=\columnwidth]{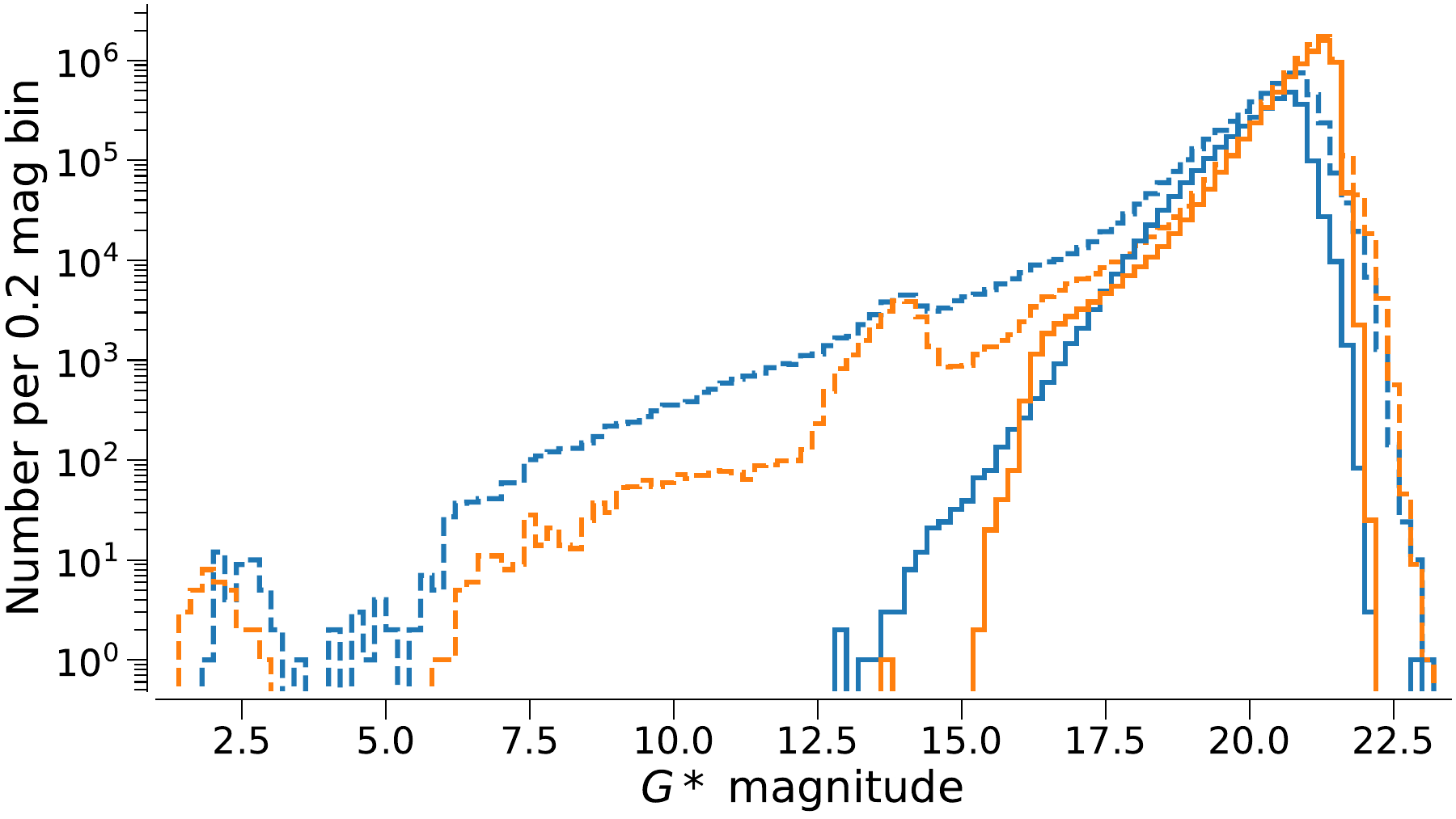}}
    \caption{Histograms of the magnitude distribution for sources from the  \fieldName{qso_candidates} and \fieldName{galaxy_candidates} (dashed blue and orange lines, respectively). The full lines show the resulting distribution after selecting purer samples following the recipes given in Appendix~\ref{app:pure-egal-queries}.}
    \label{fig:gmag_egal}
\end{figure}

For \gdr{3}, the extragalactic tables were built in a completeness-driven fashion, which led to significant stellar contamination. While the purity of all contributing modules has improved in \gdr{4}, the completeness is still considered high. This means that a sizeable fraction of genuine stars is still present in the tables. This is illustrated in Figure~\ref{fig:gmag_egal} showing the magnitude distribution of the sources in the two tables. Purer samples can be isolated through dedicated queries, which we indicate in Appendix~\ref{app:pure-egal-queries}. Magnitude distributions resulting from these filters are also shown in Figure~\ref{fig:gmag_egal}, demonstrating the absence of bright sources in the purer samples.

The module dedicated to the analysis of the surface brightness distribution around quasars was shifted in focus towards the detection and morphological characterisation of host galaxies. This resulted in an increase of such sources by a factor 10 with respect to \gdr{3}, implying also that those sources are elongated and mostly classified as galaxies. Most of those are found among the half million sources in common between the two extragalactic tables.
The unresolved galaxy classifier (UGC) module now performs its own source classification rather than selecting sources from the DSC module. It resulted in a noticeable increase in the number of galaxy candidate sources and of the corresponding redshifts. The extragalactic tables also feature results from a new module, unsupervised classification analysis (UCA), based on self-organised maps \citep{DR4-DPACP-245}. There are known limitations in the redshifts derived from the QSO classifier (QSOC) and UGC modules. Recommendations on their usage are given in \cite{DR4-DPACP-245} and in the relevant sections of the \gdr{4} on-line documentation.

Complementary to the above extragalactic summary tables, more detailed information is available in \gdr{4} on both galaxies and quasars. \cite{DR4-DPACP-205} describe the modelling of the AF CCD images of galaxies and quasars in terms of the surface brightness profiles of the galaxies and, where detected, the host galaxies of quasars (all at $z<0.45$). The morphology has been been determined for $3.4$ million galaxies using de Vaucouleurs, S\'ersic, and bulge+disk surface brightness profiles. Host galaxies were detected around \num{167880} QSOs and fitted with a S\'ersic profile. Morphological parameters are provided in the tables \fieldName{galaxy_candidates} and \fieldName{qso_candidates}.

As described in \cite{2024A&A...685A.130G}, \gaia's high angular resolution enables an all-sky search for lensed quasars by looking for compact configurations of point sources. This was implemented through an independent clustering of the source detections projected on the sky, examining small regions around a list of known quasars. \cite{2024A&A...685A.130G} identified 49 very promising candidate lensed quasars. \cite{DR4-DPACP-206} describe the improvements made to the lensed QSO pipeline. A larger input list of quasars was used in combination with a slightly larger search radius (seven instead of six arcseconds) around each quasar. The clustering algorithm was optimised for better completeness in detecting lensed quasars, at the expense of creating more sources that are not lensed quasars, which can be filtered out using the information in the \gdr{4} tables. For a first confirmation that pairs or multiples of sources indeed represented  lensed quasars, the epoch \xp spectra were used together with a bespoke algorithm for producing mean spectra in the \xp instrument system to verify that the spectra of lensed quasars components are the same. The longer time baseline of \gdr{4} also allows to use the time series flux measurements of the candidate lensed systems to verify that the light curves of the sources are the same up to a time delay. Altogether $4.5$ million quasar surroundings were searched for additional point sources, resulting in 67 new high confidence lensed quasar candidates, of which for 27 cases a reliable time delay could be determined. A total of $7.3$ million sources were found in the areas around the quasars, of which $1.1$ million are not present in the main source tables (i.e.\ they were not identified as sources by the standard pipeline that links observations to sources). The vast majority of the sources identified around quasars are not quasar images but, for example, spurious sources or features in extended galaxies and planetary nebulae (cf.\ \figref{fig:catseye}). An examination of these non-quasar sources is also of interest and left to the user of \gdr{4}. The redshifts and mean \xp spectra of the candidate lensed quasar systems are provided through the \fieldName{grav_lens_redshift} and \fieldName{grav_lens_mean_xp_spectrum} tables.

\section{Other data products and software tools}
\label{sec:other}

\gdr{4} is complemented by additional data products, including many auxiliary products that are useful for a deeper understanding of various aspects of the mission, the spacecraft, its instruments, and the data processing. In addition simulated data and software tools are provided to aid the interpretation and scientific exploitation of the \gdr{4} data. Part of the auxiliary data are included in the \gdr{4} archive. The rest of the auxiliary data and the software tools can be found on the \gdr{4} web pages\footnote{\url{https://www.cosmos.esa.int/web/gaia/dr4-auxiliary-data}, \url{https://www.cosmos.esa.int/web/gaia/dr4-software-tools}}.

\subsection{Alerts}
\label{sec:alerts}

Over the course of the mission science alerts were issued for sources showing a sudden change in brightness to allow for quick community follow-up. In addition alerts were issued for sources identified as unknown SSOs for which rapid follow-up is required to ensure that an orbit can be obtained for the object in question. The pipeline that was developed to discover and publish transient photometric events as seen by \gaia is described in detail in \cite{2021A&A...652A..76H}. The solar system alerts pipeline is described in \cite{2021A&A...648A..96C}. For both alert systems \gdr{4} preserves the historical record of all alerts (photometric and solar system) issued over the $5.5$ year time span covered by \gdr{4}. The data can be found in the \fieldName{science_alerts} and \fieldName{sso_alerts} tables. Because the photometric alerts were based on a preliminary matching of transits to sources, it may be that a given alert consists of transits from multiple sources in the \gdr{4} catalogue. The source identifiers (IDs) associated with a given photometric alert can be found in the table \fieldName{alerts_mixedin_sourceids}.

\subsection{Auxiliary data products}
\label{sec:aux}

Auxiliary data products included in the \gdr{4} archive are: data from the Basic Angle Monitor, the processing of which
is described in \cite{DR4-DPACP-290}, while an independent processing of the same data is presented in
\cite{DR4-DPACP-308}; the commanded scan law, i.e.\ the pointing of the \gaia telescopes as a function of time; a table
listing all the time intervals that were excluded from the astrometric, photometric, or spectroscopic processing; a log
of the observations collected of \gaia's position in the sky in support of the orbit reconstruction of the spacecraft
\citep{DPACP-53}; and the on-board detection records for the AF/XP and RVS instruments (cf.
\secref{sec:epochastrometric}). Other auxiliary data sets can be found on the \gdr{4} web pages and these include: the
\gaia photometric passbands in \gmag, \gbp, \grp, and \grvs; data that was used in support of various processing
pipelines, such as training sets for classification modules, radial velocity data culled from other surveys to use in
calibration and validation of the \gaia radial velocities, or models and simulations used in the astrophysical
parametrization. To help trace oddities in the (epoch) data to events on the spacecraft, an event log table is
provided\footnote{\url{https://www.cosmos.esa.int/web/gaia/dr4-event-log}} which includes payload events that caused
interruptions, but also the times of passages of bright sources such as planets in the solar system near one of \gaia's
FOVs (leading to extra stray light and/or spurious source detections). For a deeper understanding of the RVS spectra the
along-scan LSF for the RVS instrument is provided along with a Python notebook illustrating use cases\footnote{\url{https://www.cosmos.esa.int/web/gaia/dr4-radial-velocity-spectrometer-line-spread-functions}}.

\subsection{Ephemerides and time scales}
\label{sec:ephems}

Various ephemerides are also provided as part of the auxiliary data on the \gdr{4} web pages. The spacecraft ephemerides (orbit) as determined by the European Space Agency's (ESA) Flight Dynamics group is provided, as well as the ephemerides for the Sun, the Moon, the major planets, and natural satellites that were used in the data processing (e.g.\ to account for the effects of gravitational light bending on the astrometry) can be found on dedicated pages. Time ephemerides as used in \gaia data processing are also provided. The basic datation label for all data collected by \gaia is OBMT which is a modified version of the on-board time OBT \citep[see][section 5.3.]{2016A&A...595A...1G}. The conversion of OBMT to physical time scales that can be used in the processing and scientific interpretation of the \gaia data is a matter of calibration and is referred to as the High-Accuracy Time Transformation (HATT). The HATT is provided as auxiliary data and can be used, for example, to transform OBMT to TCB, and vice versa. Details on the calibration of the on-board clock and the derivation of the HATT can be found in \cite{2015jsrs.conf...55K} and \cite{2017SSRv..212.1423K}. Details on the transformations between various relativistic time scales as used for \gaia data processing can be found in a public technical note by \cite{LL:SK-012}. All ephemerides data is accompanied by Python code to validate and use the data\footnote{\url{https://www.cosmos.esa.int/web/gaia/dr4-spacecraft-ephemeris-orb2-esoc}}.

\subsection{Simulated data}
\label{sec:sims}

The \gaia Universe Model Snapshot \citep{2012A&A...543A.100R} and the corresponding simulated \gaia catalogue \citep[\gaia Object Generator,][]{2014A&A...566A.119L} have been updated to their version 21. While the simulations published with \gdr{3} only contained  Galactic stars, \gdr{4} in addition contains simulations of the extragalactic content for unresolved galaxies (\fieldName{gum_galaxy}), QSOs (\fieldName{gum_qso}) and supernovae (\fieldName{gum_sn}). The simulation of Milky Way stars has been updated and is available in the table \fieldName{gum_mw}. All tables are described in detail in the on-line documentation \citep{2026dr4reptE...2B}.

\subsection{Software tools}
\label{sec:swtools}

To aid the user of the \gdr{4} archive, various software tools have been developed and will be provided through the \gdr{4} web pages\footnote{\url{https://www.cosmos.esa.int/web/gaia/dr4-software-tools}}. A number of tools have already been mentioned, such as GaiaXPy (\secref{sec:xp}), the tool to reproduce AGIS astrometric solutions from epoch astrometry (\secref{sec:epochastrometric}), and the tools for the treatment of NSS data (\secref{sec:nss}). The auxiliary data is in some cases also accompanied by software, such as for example the \gaia Event Explorer tool which makes it easy to explore the event log table. The calculation of the parallax bias correction as a function of magnitude and position on the sky is also provided as a Python tool. A number of software tools will be provided as Python notebooks that offer tutorials on the \gdr{4} data and these will be integrated into the ESA Datalabs science platform\footnote{\url{https://www.cosmos.esa.int/web/datalabs}}.

\section{Catalogue validation and known issues}
\label{sec:validation}

\gdr{4} to date is the largest and most complex data release from the \gaia mission and was produced under a very tight schedule. This made it difficult to deeply validate all the data products and document any issues that could not be fixed before the publication of the release. Nevertheless, as for previous releases, an overall validation of the release was performed which takes advantage of the insights that can be gained from a cross-pipeline view of the release contents. The results of the validation are described in \cite{DR4-DPACP-215} and users of \gdr{4} are strongly encouraged to read this paper, as well as the papers describing the validation done at the DPAC pipeline level. The tight data release schedule and the complexity of the release means that there are likely to be many issues in the data products that were not caught before the publication of \gdr{4}. Undoubtedly these will be uncovered as the community uses the data, and everyone is encouraged to bring as yet undocumented issues to the attention of the Gaia Collaboration through the \gaia help desk\footnote{\url{https://www.cosmos.esa.int/web/gaia/gaia-helpdesk}}. Confirmed issues will be added to the online known issues pages\footnote{\url{https://www.cosmos.esa.int/web/gaia/dr4-known-issues}} which already contain issues found during the validation of \gdr{4}. To further draw the attention to known issues, the affected archive tables are marked as such both in the archive (through the tooltip text that appears when hovering a pointer over the table name) and in the online documentation (at the start of the relevant data model section). We mention a few prominent known issues here.

In the \gs table the parallax and proper motions are missing for about 3 million sources with astrometry from the NSS pipeline. This concerns mainly sources with `JerkColour' solutions, as well as sources with `OrbitalPoorlyConstrained' or `AstroSpectroSB2' solutions. The parallaxes and proper motions for these sources can be found in the \fieldName{nss_acceleration_astro} and \fieldName{nss_two body_orbit} tables. 

A bug in the Extended Stellar Parametrizer Emission-Line Stars (ESP-ELS) module led to some 77 thousand sources that were intended to be processed to be excluded from the pipeline. The missing data will be provided separately through the known issues web pages.

The synthetic photometry tables \citep{DR4-DPACP-286} are limited in completeness at the blue end of the source colour range, and some of the photometric systems intended for publication are missing. The complete tables will be made available elsewhere. Refer to the known issues pages for the details.
 
Previous \gaia data releases contained pre-computed cross matches between the \gaia catalogue and other large surveys \citep{2017A&A...607A.105M,2022gdr3.reptE..15M}. These were not generated for \gdr{4}. A work-around is presented in \cite{DR4-DPACP-209} which uses the \fieldName{dr3_neighborhood} table in combination with the \gdr{3} cross-matches to other surveys.

\section{Source list and \texttt{gaia\_source} curation}
\label{sec:sconcoin}

In \gdr{4} sources can be created by modules other than the standard module (IDU) that links observations to source detections, leading to the main source list (see \secref{sec:sourcelist}). Among these are the new modules dedicated to the analysis of source environments (SEAPipe, \secref{sec:seapipe}) and crowded field regions (SIF-CF, \secref{sec:sifcf}). The sources they create often correspond to the same celestial objects as those tabulated in the main catalogue. Thus a careful curation of the source lists is necessary to ensure sources created by IDU, SIF-CF, and SEAPipe are correctly cross-identified. From the consolidated source list the curated table of recommended source parameters, \gs (\secref{sec:gaiasource}), can be created. These two curation steps are summarised below.

As for previous releases, the source IDs of a small fraction of \gaia sources may have changed from \gdr{3} to \gdr{4}, and for a subset of sources the assignment of field of view transits (observations) to the source have changed. One should thus treat the two source lists as completely independent \citep[][section 5]{2021A&A...649A...1G}. The correspondence between the \gdr{4} and \gdr{3} source IDs is given in the \fieldName{dr3_neighbourhood} table in the \gaia archive. This table lists for every \gdr{4} source ID the possible \gdr{3} source ID matches within a two arcsecond radius. Sources that are likely to be the same astrophysical object are indicated with the \fieldName{probable_match} boolean flag. This flag is based on the proximity of the sources on the sky (accounting for proper motion where possible) and proximity in apparent magnitude. The effects of binary star orbital motion and source variability are not accounted for, which means that in very few cases the \fieldName{probable_match} flag can be incorrect. For a detailed explanation on the construction of the \fieldName{dr3_neighbourhood} table refer to the online documentation \citep{2026gdr4.reptE..21M}.

\subsection{Source ID consolidation}
\label{sec:scon}

The primary purpose of \sid consolidation is to identify matches between \sids from separate modules, and, for specific pairs of matched \sids, to identify which of the processing modules achieved the highest quality astrometric and photometric solutions. These steps are handled by a new module called SCON (Source Consolidator) and the details of how this is performed are given in the on-line documentation \citep{2026gdr4.reptE..18U}. The outcome of the matching stage is recorded in two new tables \fieldName{all_source_match} and \fieldName{crowded_field_source_environment_match}. The identification of the `winning' astrometry and photometry from the consolidation is then used in a broader context to populate the \gs table described in Section~\ref{sec:gaiasource}. We explain below how the various parameters in that table are consolidated.

New \sids are also created by the modules dedicated to the analysis of Very Bright Stars \citep{DR4-DPACP-268} and lensed quasars \citep{DR4-DPACP-206}. However, those are not considered in the consolidation step. Nevertheless, an indication of the best match against sources from the main catalogue is given in the \fieldName{bright_source_astrometry} and \fieldName{gravlens_component} tables. 

\subsection{\texttt{gaia\_source} curation}
\label{sec:gsconstruction}

As introduced in Section~\ref{sec:gaiasource}, the \gdr{4} flavour of \gs is now built from a variety of modules considered to be the most suited to derive a particular set of parameters. This concept is applied to astrometry, integrated photometry, radial velocity, spectral line broadening, and stellar and extinction parameters. The choice between the various applicable modules follows a decision tree that differs for each parameter category. The starting point is the astrometry from AGIS, the integrated photometry from PhotPipe and the radial velocities and spectral line broadening from the RVS pipeline. The corresponding parameters are then superseded by those of other modules considered more adequate, depending on the circumstances. Certain parameters will be superseded by those of modules that create their own source identifiers (see discussion above). When this happens, the \sid from the main catalogue is maintained so as to ensure the linking to other products generated for those sources. We summarise the logic that was applied in \gdr{4}. Further details can be found in the on-line documentation \citep{2026gdr4.reptE..18U}.

The five standard astrometric parameters are superseded first by those derived from non-single-star models, after which the astrometry from matched SEAPipe or SIF-CF sources is considered, following the outcome of SCON. When none of those are available, the astrometry from AGIS is used. The flag \fieldName{unreliable_astrometry} in \gs is not necessarily the same as the corresponding ASA entry, even when the astrometric source parameters in \gs all originate from ASA. This is due the flag being created separately during the construction of the two tables, for which different \gmag magnitudes were used (PhotPipe \gmag for ASA vs.\ $G*$ for \gs) resulting in differences in the evaluation of quality criteria dependent on magnitude. See the online documentation for details \citep{2026gdr4.reptE..18U, 2026gdr4.reptE..25H}.

The integrated photometry, $G$, \gbp, and \grp, is superseded by the values derived from the variability pipeline (Section~\ref{sec:vari}). However, this is limited to the Cepheid, RR Lyrae, Eclipsing Binaries, and Long Period Variable modules. Beyond this, PhotPipe photometry is used, except for those sources where the latter is considered unreliable, in which case the partially calibrated $G$-band photometry from the IDU pipeline is used. Photometry superseding is done separately for $G$, \gbp, and \grp, although BP and RP photometry are always considered together.

The radial velocity is superseded in the following order: radial velocities from the Cepheids and RR Lyrae variability models, non-single-star systemic velocities, and systemic velocities from the LIA module \citep[\secref{sec:nss},][]{DR4-DPACP-236}. For the spectral line broadening by default the value from the RVS pipeline is used, and is complemented by the line broadening parameter from the Apsis module dedicated to hot stars (Section~\ref{sec:objchar}).

Unless metallicity is available from the RR Lyrae variability module, all APs in \gs (\teff, \logg, and \mh) stem from the Apsis pipeline, with preference given to specific Apsis modules depending on the spectral type derived by the pipeline dedicated to emission line stars (ESP-ELS). When only a subset of the three parameters is available, the other ones are left empty. We refer to the on-line documentation for further details. For extinction parameters (\ebpminrp and \ag), unless reddening is available from the variability model for RR Lyrae, precedence is given to the Apsis pipeline dedicated to emission line stars, after which the GSP-Phot extinction parameters are used \citep{DR4-DPACP-237}. When only one of the two parameters is available, the other one is left empty.

A detailed breakdown of how many sources are contributed by each module in each of the parameter categories is also given in the aforementioned on-line documentation chapter. On top of the sources considered in the above consolidation, SEAPipe and SIF-CF sources unmatched to any source from the main catalogue have been added to the source census of \gs. Those will feature their own G-band photometry (but no colours). Once this process is complete, the final \gs is generated after applying a filter based on astrometric quality, combined with the condition that the $G$-band photometry was produced during the \gdr{4} processing cycle. Sources that did not pass the astrometric filters can still be found in ASA and their quality status is recorded in \fieldName{quality_flag}. 

We stress that \gs should be treated as the curated set of source parameters as recommended by the Gaia Collaboration. It will serve most science cases that rely on the use of single stars or star systems treated as one entity (for example binaries in Galactic kinematics or dynamics applications). Users of \gdr{4} have at their disposal all the necessary information to build bespoke versions of a curated source table for their own science cases. As an example, Appendix A in \cite{DR4-DPACP-209} provides a query from which a version of \gs can be produced in the style of the previous \gaia data releases.

\section{Performance verification}
\label{sec:pvp}

\gdr{4} is accompanied by a collection of papers in which the contents of the release are used in a first exploration of a number of science questions. These papers serve to demonstrate the quality of the data release, as well as illustrate some of its limitations, and to provide the community with further guidance on how to work with \gdr{4}. Results tables presented in these papers will be made available in the \gdr{4} archive. We briefly summarise the content of these papers to point the reader to papers of interest to their science questions.

\paragraph{SSO astrometry} The quality of the \gdr{4} SSO astrometry is demonstrated in several ways by \cite{DR4-DPACP-262}. Precise masses were determined for 87 asteroids by performing a global orbital fit of small asteroids that were perturbed by a more massive object, essentially extending the dynamical model mentioned in \secref{sec:sso} with the perturbations from the asteroid for which the mass is determined. The measurements of the natural satellites for Uranus and Neptune will allow for an improvement by an order of magnitude in the orbit of Uranus  and in the mass constraints on the Neptune system. The astrometry of Pluto and Charon is good enough to deliver precise orbital and physical parameters of this system once the offsets between the photocentres measured by \gaia and the centre of mass of the two bodies has been accounted for. The \gaia astrometry of comets, although complicated by the fuzzy nature of the objects and effects of cometary activity, is so precise compared to other observations that for example in the case of the comet P/Kowalski the few \gaia observations carry enough weight to allow for a robust measurement of the non-gravitational forces acting on the comet. Finally, 718 candidate asteroid satellites are detected from a wobble in the orbital fit residuals, from which separations and mass ratios can be determined. This doubles the number detected at high confidence in the FPR \citep{2026A&A...711A.299L}.

\paragraph{Asteroid families} \cite{DR4-DPACP-263} use SSO astrometry, reflectance spectra, albedos, and V-shape analyses to study a diverse set of asteroid collisional families. The results illustrate how this multidimensional approach can improve the disentangling of asteroid families overlapping in the space of dynamical and/or compositional properties. This approach will be very relevant in the era of the Vera C.~Rubin Observatory's Legacy Survey of Space and Time \citep{2019ApJ...873..111I}, shedding further light on the history of the asteroid belt.

\paragraph{Dormant black holes} \cite{DR4-DPACP-225} present a catalogue of 26 high-confidence binary systems that host a dormant black hole. This includes the already known \gbh{1} \citep{2023MNRAS.518.1057E, 2023AJ....166....6C}, \gbh{2} \citep{2023MNRAS.521.4323E}, and \gbh{3} \citep{2024A&A...686L...2G}. The entries in the catalogue were directly selected from the non-single star solutions (solution types \fieldName{{Orbital}, \fieldName{SB1}, and \fieldName{AstroSpectroSB1}}), applying strict criteria, and using limited ground based radial velocity observations, to ensure that the newly discovered systems are robust. This is an order of magnitude increase of dormant black holes discovered with \gaia and includes a white dwarf-black hole binary and the most massive black hole in the sample so far, at $\sim37$\msun. The community is encouraged to follow-up on this catalogue with other observations and to further examine the rich set of \gaia time series data in which further discoveries may await. As emphasised by \cite{DR4-DPACP-225} it is the combination of time series astrometry, radial velocities, and photometry which makes \gaia such a powerful tool in the hunt for dormant black holes.

\paragraph{Substellar mass companions} This combination of time series data also makes \gaia a unique discovery machine for substellar mass companions. \cite{DR4-DPACP-248} present the results from an astrometric survey of such companions around stars within 200 pc from the Sun. The survey consists of orbital solutions for \num{150059} systems with astrometric mass functions below $0.5$\msun, the majority of which do not host substellar companions (equal brightness binaries causing false positives, for example). Nevertheless 1053 robust candidate companions at masses below $30$\mjup are presented, as well as 2133 candidates in the $30$--$100$\mjup mass range. Some 550 new giant exoplanet candidates are considered as good as confirmed. Over the G9--M1.5 spectral type range a clear brown dwarf desert is seen with a minimum in the companion mass distribution around $20$\mjup, with a clear increase in metallicity seen for giant planet hosts. This large sample also contains 730 robust two-Keplerian solutions which provide insight into orbital alignment in triple star systems.

\paragraph{Exoplanet candidates} \cite{DR4-DPACP-292} present the \gdr{4} exoplanet candidate catalogue which focuses on companions at masses below $30$\mjup and covers a wider sample of host stars, covering also known exoplanet hosts and a large sample of young stars. In addition exoplanet candidates from single-lined spectroscopic binary (SB1) orbital solutions and transiting systems were included. The results were validated against known exoplanets and literature radial velocities, and by targeting a small number of candidate exoplanet systems with radial velocity observations from the ground. The result is a catalogue of $\sim8\,200$ exoplanet candidates of which about 500 occur in multiple systems and about 100 are known exoplanets. Among the candidates are about 5900 with masses below $\sim20\mjup$, and a subset of $\sim2\,800$ candidates are considered high-confidence detections. About 40 new short-period spectroscopic candidates are presented, and in the sample of $\sim1\,000$ transiting candidates about one third are new. The \gdr{4} exoplanet candidate catalogue is the starting point of what surely will be one of the focal points of the exploration of the massive set of \gdr{4} time series data.

\paragraph{The Milky Way ecosystem} The Milky Way and the Local Group galaxies are studied in four papers that demonstrate the science performance of \gdr{4}. \cite{DR4-DPACP-277} present a study of classical pulsating stars ($\delta$~Scuti, RR Lyrae, Cepheid, and Mira variables) in which period-Wesenheit and period-Wesenheit-metallicity relations are calibrated on \gdr{4} parallaxes for RR Lyrae and Cepheids, and on the Large Magellanic Cloud distance modulus for Miras. The resulting sample of stars with precise distances allows the study of the structure and kinematics of the Milky Way. RR Lyrae outline in detail the Galactic halo and stellar streams therein. Classical Cepheids clearly trace the Milky Way's warp and spiral arms, while the Mira variables outline the bar and its age-dependent structure. A population of metal-rich RR Lyrae is revealed that trace the Galactic disk and shows fast rotation in their kinematics. \cite{DR4-DPACP-203} push \gdr{4} to its limits in a study of the Magellanic Clouds and the Andromeda system (M31 and M33). In the Large and Small Magellanic Clouds (LMC and SMC) the stellar census is more complete thanks to the special crowded field observation mode (\secref{sec:sifcf}). A machine learning method was employed to extract clean samples of stars in these four galaxies. The rotational motion of both M31 and M33 can clearly be measured with proper motions. The LMC shows signs of having a warped disk and the SMC presents  a pattern of expanding motions in its kinematics. To take advantage of the extended reach of \xp spectra, a special GSP-Phot processing was done, using more suitable priors, to derive astrophysical parameters for the stars in these galaxies. However, an attempt to derive abundances from the XP spectra revealed that these are too noisy at these faint magnitudes to derive meaningful insights on the abundance distributions. Using \gdr{4} photometry, parallaxes, and proper motions \cite{DR4-DPACP-294} show that, remarkably, the 3D structure of the LMC can be directly measured from the parallaxes by averaging over LMC stars with the highest accuracy measurements. This is the first purely geometric measurement of the LMC structure. \cite{DR4-DPACP-294} confirm that the  3D geometry of the LMC is highly complex and challenging to be defined rigorously. This calls into question the ultimate precision and accuracy that can be achieved in measuring `the LMC distance'. The results show clear improvements over earlier \gaia data releases, revealing the off-centred stellar bar and the warped stellar disc in unprecedented detail.

\paragraph{Star clusters} \cite{DR4-DPACP-212} discuss the impact of \gdr{4} on our understanding of star clusters, detecting 50 open clusters in the direction of the Galactic anti-centre. Homogeneous memberships are derived for known open clusters, 131 globular clusters, and the newly detected clusters, together with  the mean astrometric parameters and variability-cleaned radial-velocity parameters. Velocity field reconstruction detects rotation and expansion patterns unambiguously in two example clusters. A low-dispersion disk metallicity gradient was derived from 2199 clusters. For globular clusters, the radial-velocity membership more than doubles with respect to \gdr{3} and the variable-star census grows from about 3000 to nearly \num{70000}\negthinspace.

\paragraph{Stellar physics} The properties of stars  in the Milky Way are discussed in four papers. \cite{DR4-DPACP-226} present a study of the astrometric properties of stars  within 10 \pc of the Sun, highlighting the potential of \gdr{4} epoch astrometry for single stars and multiple stellar systems, as well as for the detection and characterization of exoplanets. Second order effects that are significant for the nearest stars (perspective acceleration, light time propagation, parallax variation, convective and gravitational radial velocity shifts) are taken into account. As an illustration, the tangential velocity of Proxima Centauri is determined to $\pm 33$\cms. The analysis identifies photocentre motion of Proxima Centauri that may be caused by an orbiting $5.2\pm 3.9\,M_\oplus$ planet with a period of $5.8\pm2$ years. Photocentre motions indicative of candidate planets are also detected in $\epsilon$ Eridani, $\tau$ Ceti, G254-29, L 471-42, Ross 318, GJ 357, and G36-4. \cite{DR4-DPACP-234} use epoch data (astrometry, photometry, and spectra) and derived astrophysical quantities  to constrain the mass-luminosity relation at the faint end. They derive dynamical masses, $G$-band absolute magnitudes, and bolometric corrections for three hundred pairs with component masses ranging from 2\msun to 30\mjup, including several white dwarf pairs and triple systems. This study provides the first detailed \gaia view of the mass-luminosity relation for the solar neighbourhood, providing accurate data that is fundamental to constraining stellar structure and evolution models. \cite{DR4-DPACP-211} use the \gdr{4} main source catalogue to investigate the bottom of the main sequence and its extension into the substellar regime, i.e. from the Jao gap \citep{2018ApJ...861L..11J} to fainter magnitudes ($M_G>9.5$ mag). This region of the Hertzsprung-Russell diagram is home to unique astrophysical regimes: cool atmospheres, the onset of full convection, enhanced magnetic activity, the stellar to substellar transition, and changes in the low mass binary fraction. \cite{DR4-DPACP-211} detect smooth trends for several activity indicators across the Jao gap with no evidence for a sharp transition. They also extend the chemical separation between thin and thick disc stars to the M dwarf domain for the first time. In addition, 423 thousand high-confidence binary candidates and 236 thousand higher-order multiple-system are identified. It is demonstrated how the \gaia astrometric solutions for very faint and red sources at the stellar/substellar boundary can be improved using literature data. \cite{DR4-DPACP-280} build a homogeneous catalogue of Galactic massive stars, including O, B, A, Be, and Wolf-Rayet stars, as well as luminous blue variables and red supergiant candidates. This sample is cross-matched against the \gdr{4} NSS tables to characterise the multiplicity, orbital period, and eccentricity distributions across spectral type and evolutionary stage. The catalogue contains six million sources, of which about $1.9$ million stars have robust radial velocities, and 4302  are candidate hierarchical multiples.

\paragraph{Lensed QSO time delays} The distant universe is explored  by \cite{DR4-DPACP-221}, who estimate the time delays in 45 pairs of images of known lensed quasars. Twenty-two of these estimates are presented for the first time. The  uncertainties are less than 20\% and in 16 cases the time delay is derived with a precision better than 5\%. The latter objects are of cosmological relevance for the calculation of the expansion rate of the Universe. This can provide a very direct and independent clue to understand the tension between local measurements and those based on the cosmic microwave background.

\paragraph{Reference frame applications} Finally, the astrometry of \gcrf{4} sources is explored in \cite{DR4-DPACP-227} who discuss several global patterns in the proper motions of quasars that contain important scientific information. Specifically, they investigate the pattern induced by the acceleration of the Solar System relative to the rest frame of distant quasars, the pattern that can arise from a stochastic background of low-frequency gravitational waves, and the pattern from the cosmic parallax caused by the motion of the Solar System with respect to the rest frame of the cosmic microwave background.

\section{Discovery continues}
\label{sec:conclusions}

Although the data collection phase of the \gaia mission ended on January 15, 2025, scientific discovery with \gaia data will continue through the vastly expanded set of science cases enabled by the time series data published with \gdr{4} as well as the increased precision, accuracy, and reach of the \gaia catalogue. The DPAC has already embarked on the final processing cycle in which data from the full $10.5$ year extended mission will be treated and turned into \gdr{5}. Another doubling of the time baseline means another factor $\sqrt{2}$ gain in the precision of all basic data products (DL2 and DL3). Proper motions, being the first derivative of source positions with respect to time, will increase in precision with time $t$ as $t^{1.5}$ (a factor $2\sqrt{2}$), which implies an expansion by a factor of $\sim20$ of the volume with precise tangential motion data as compared to \gdr{4} \citep[cf.][their figure 9]{2021ARA&A..59...59B}, opening up new possibilities in studies of the Milky Way and its stellar populations. Each further derivative of the source positions with respect to time, acceleration, jerk, etc., means another factor of $t$ gain in precision. Hence, the precision gains become very steep for non-single star systems. The $10.5$ year time baseline also means that orbits of asteroids in the main belt of the solar system are covered twice, while for Hildas and Trojans complete or almost complete orbital coverage is obtained, leading to much more precise orbital parameters for SSOs. Likewise in the field of stellar companions this longer time baseline will open the path to mapping the orbits of giant exoplanets with semi-major axes similar to Jupiter as well as extend the sample of exoplanets at very long orbital periods accessible to direct imaging. Further discussion on the possibilities of \gdr{5} can be found in \cite{2026IAUS..395..187B}. The science case used to motivate the extension of the \gaia mission from the nominal five years to ten years can be found on the \gaia web pages\footnote{\url{https://www.cosmos.esa.int/web/gaia/mission-extension}}. Beyond improving on the current release, \gdr{5} will thus open up many new and exciting science cases.

The gains in precision to be expected for \gdr{5} imply that hitherto unimportant systematic errors may become important or subtle new systematics may be uncovered. The requirement to keep systematic errors an order of magnitude below random errors has always been, and will continue to be, a major challenge in the data processing for \gaia. Because \gdr{5} will be the final release from the mission, extra care will be taken to keep the systematics under control, requiring research and further pipeline development. Processing for \gdr{5} will thus be as challenging as for previous releases and the publication of that release is therefore expected not before the end of 2030. \gdr{5} will also be the main legacy of \gaia and the Gaia Collaboration has the ambition to release all the raw and intermediate data, tools, source code, and documentation necessary to make a future reprocessing of \gaia data possible. This is of great scientific interest \citep[see for example the results from the BeyondPlanck effort,][]{2023A&A...675A...1B}, but also serves to maintain community expertise in \hip/\gaia-like all-sky and absolute astrometric survey missions. This will be critical with an eye toward developing future global astrometry missions, cf.\ the GaiaNIR mission concept \cite{2021ExA....51..783H}.

For the immediate future we look forward to the ground-braking discoveries that the scientific community will make on the basis of the first principal release of the \gaia mission, \gdr{4}.


\begin{acknowledgements}
This work presents results from the European Space Agency (ESA) space mission {\it Gaia}. {\it Gaia} data are being processed by the {\it Gaia} Data Processing and Analysis Consortium (DPAC). Funding for the DPAC is provided by national institutions, in particular the institutions participating in the {\it Gaia} Multilateral Agreement (MLA). The {\it Gaia} mission website is \url{https://www.cosmos.esa.int/gaia}. The {\it Gaia} archive website is \url{https://archives.esac.esa.int/gaia}. The detailed list of acknowledgements for the {\it Gaia} mission and data processing can be found in \citet{DR4-DPACP-297} and at \url{https://gea.esac.esa.int/archive/documentation/GDR4/Miscellaneous/sec_acknowl}. Instructions for how to acknowledge the use of {\it Gaia} data are given at \url{https://www.cosmos.esa.int/web/gaia-users/credits}. Full acknowledgements are given in Appendix \ref{app:full-acks}.

This work made use of the following software: 
    Astropy, a community-developed core Python package for Astronomy \citep[\url{http://www.astropy.org}]{astropy:2013, astropy:2018},
    astroquery, an astronomical web-querying package in Python \citep[\url{https://astroquery.readthedocs.io/en/latest/}]{2019AJ....157...98G},
    IPython \citep[\url{https://ipython.org/}]{ipython:2007},
    Jupyter (\url{https://jupyter.org/}), 
    Matplotlib \citep[\url{https://matplotlib.org}]{matplotlib:2007},
    SciPy \citep[\url{https://www.scipy.org}]{scipy:2020}, 
    NumPy \citep[\url{https://numpy.org}]{numpy:2020},
    and TOPCAT \citep[\url{http://www.starlink.ac.uk/topcat/}]{topcat:2005}.
    This research has made use of the Science Explorer, funded by NASA under Cooperative Agreement 80NSSC21M00561.
    
We thank the referee, Robyn Sanderson, for a thorough reading of the manuscript and many suggestions that helped improve
the clarity of this paper.
\end{acknowledgements}


\bibliographystyle{aa} 
\bibliography{refsdrfour} 


\begin{appendix}
\nolinenumbers

\section{Acronyms}
\label{app:acronyms}

The acronyms and abbreviations used through this paper are listed in \tabref{tab:acros}.
\begin{table} 
\caption{Acronyms and abbreviations.\label{tab:acros}}
{\scriptsize
\begin{tabular}{lp{0.8\linewidth}}
\hline\hline
\textbf{Acronym} & \textbf{Description}  \\\hline
AC&ACross scan (direction) \\
ADQL&Astronomical Data Query Language \\
AF&Astrometric Field (in Astro) \\
AGIS&Astrometric Global Iterative Solution \\
AL&ALong scan (direction) \\
AP&Astrophysical Parameter \\
APOGEE&Apache Point Observatory Galactic Evolution Experiment \\
ASA&Shorthand for the \gdr{4} \texttt{all\_source\_astrometry} table \\
ASP&Shorthand for the \gdr{4} \texttt{all\_source\_photometry} table \\
ASR&Shorthand for the \gdr{4} \texttt{all\_source\_rvs} table \\
BP&Blue Photometer \\
CCD&Charge-Coupled Device \\
CF&Crowded Field \\
CTI&Charge Transfer Inefficiency \\
DIPD&Detection and Image Parameter Determination (also Double-Peak IPD) \\
DPAC&Data Processing and Analysis Consortium \\
DR4&Gaia Data Release 4 \\
DSC&Discrete Source Classification (Classifier) \\
ESA&European Space Agency \\
ESP-ELS&Extended Stellar Parametrizer Emission-Line Stars\\
FLAME&Final Luminosity, Age, and Mass Estimator \\
FOV&Field of View (also denoted FOV) \\
FPR&Focused Product Release \\
FoV&Field of View (also denoted FOV) \\
GSPPhot&Generalised Stellar Parametrizer PHOTometry \\
HATT&High-Accuracy Time Transformation \\
ID&Identifier (Identification) \\
IDU&Intermediate Data Update \\
IPD&Image Parameter Determination \\
LIA&Line Integral Analysis \\
LMC&Large Magellanic Cloud (special, high-density area on the sky) \\
LSF&Line Spread Function \\
MLA&Multi-Lateral Agreement \\
NASA&National Aeronautics and Space Administration (USA) \\
NGC&North Galactic Cap \\
NSS&Non-Single Star \\
OBMT&On-Board Mission Timeline \\
OBT&On-Board Time (realised in CDU) \\
PSF&Point Spread Function \\
PhotPipe&Photometric Pipeline (CU5 / DPCI) \\
QSO&Quasi-Stellar Object \\
QSOC&QSO Classifier \\
RMS&Root-Mean-Square \\
RP&Red Photometer \\
RUWE&Re-normalised UWE \\
RV&Radial Velocity \\
RVS&Radial Velocity Spectrometer \\
SB1&Single-lined Spectroscopic Binary \\
SB2&Double-lined Spectroscopic Binary \\
SCON&Source CONsolidator \\
SEAPipe&Source Environment Analysis Pipeline (CU5 / DPCI) \\
SED&Spectral Energy Distribution \\
SIF&Service Interface Function (allows extraction of full-frame SM data) \\
SM&Sky Mapper \\
SMC&Small Magellanic Cloud (special, high-density area on the sky) \\
SSO&Solar-System Object \\
TAP&Table Access Protocol \\
TBD&To Be Defined (Determined) \\
TCB&Barycentric Coordinate Time \\
TOPCAT&Tool for OPerations on Catalogues And Tables \\
UCA&Unsupervised Classification Analysis \\
UGC&Unresolved-Galaxy Classifier \\
UTC&Coordinated Universal Time \\
UV&UltraViolet \\
VBS&Very Bright Star \\
VIM&Variability Induced Mover \\
VO&Virtual Object \\
XP&Shortcut for BP and/or RP (generic name for Blue or Red Photometer) \\
\hline
\end{tabular}
}
\end{table} 

\section{Histograms of \gstar and uncertainty vs.\ consolidated \gmag}
\label{app:gstarhistos}

A few example queries are shown that can be used to create histograms of \gstar or two-dimensional histograms of uncertainty vs.\ \gcon. The latter were used in the construction of the percentiles of the uncertainties as a function of \gcon shown in \figsref{fig:gs_astrometric_unc}, \ref{fig:gs_phot_performance}, and \ref{fig:gs_rv_performance}.
\figrefalt{fig:gstarhistoadql} shows the ADQL query to create the histogram of \gstar for all ASA sources shown in \figref{fig:gmaghistos}. A join between the ASA and ASP tables is needed as in the latter table the value for \fieldName{raw_g_mean_mag} is only listed when there is no value for \fieldName{phot_g_mean_mag} available (even if the available value is considered unreliable). \figrefalt{fig:asaingsquery} shows how to construct a histogram of the sources in ASA that are not listed in \gs and are considered spurious. Similar queries can be used for complementary subsets. \figrefalt{fig:gspmtotquery} shows an example of the creation of a two dimensional histogram, in this case for the semi-major axis of the proper motion uncertainty vs \gcon. The checks on non-null values for the uncertainties and correlations are there to avoid undefined behaviour in the creation of the histogram bins.

\begin{figure*}
    \caption{ADQL query to create a histogram of \gstar for all sources in the \asa table in \gdr{4}. The histogram bins are of size $0.1$. The bin size is set by the \texttt{select floor(10.0*(subquery.gstar))/10+0.05 as gstar\_bin} instruction which returns as \texttt{gstar\_bin} the centres of the magnitude bins. For a different bin size $s$ replace `$10$' by $1/s$ and `$0.05$' by $s/2$.}\label{fig:gstarhistoadql} 
\begin{lstlisting}[language=SQL]
with subquery as (
select case_condition(asp.phot_g_mean_mag, asp.unreliable_g='true', 
    asa.raw_g_mean_mag, 'phot_g_mean_mag is null', asa.raw_g_mean_mag) as gstar
    from gaiadr4.all_source_astrometry as asa
    left outer join gaiadr4.all_source_photometry as asp using (source_id)
    offset 0
)
select floor(10.0*(subquery.gstar))/10+0.05 as gstar_bin, 
    count(subquery.gstar) as n
from subquery
group by gstar_bin order by gstar_bin
\end{lstlisting}
\end{figure*}

\begin{figure*}
\caption{ADQL query to create a histogram of \gstar for all sources in the \asa table that are not included in \gs and are considered spurious.}\label{fig:asaingsquery}
\begin{lstlisting}[language=SQL]
with subquery as (
select case_condition(asp.phot_g_mean_mag, asp.unreliable_g='true', 
    asa.raw_g_mean_mag, 'phot_g_mean_mag is null', asa.raw_g_mean_mag) as gstar
    from gaiadr4.all_source_astrometry as asa
    left outer join gaiadr4.all_source_photometry as asp using (source_id)
    where asa.in_gaia_source='false' and asa.spurious_class>0
    offset 0
)
select floor(10.0*(subquery.gstar))/10+0.05 as gstar_bin, 
    count(subquery.gstar) as n
from subquery
group by gstar_bin order by gstar_bin
\end{lstlisting}
\end{figure*}

\begin{figure*}
\caption{ADQL query to create the histogram of \gmag for new SEAPipe sources included in \gs.}\label{fig:seapipenewquery}
\begin{lstlisting}[language=SQL]
select cast(floor(phot_g_mean_mag*10) as integer) as gbin_left_index, 
    count(source_id) as c from gaiadr4.gaia_source_environment as gs
where gs.matched = 'false' and (gs.astrometric_duplicate_source_id is null 
    or gs.astrometric_duplicate_source_id=gs.source_id) and 
    gs.source_id not in (select distinct(gse.source_id) 
        from gaiadr4.gaia_source_environment as gse    
        inner join gaiadr4.all_source_match as asm 
        on asm.sea_source_id = gse.source_id
        where gse.matched = 'false')
group by gbin_left_index
order by gbin_left_index
\end{lstlisting}
\end{figure*}

\begin{figure*}
\caption{ADQL query to create the histogram of \gmag for new SIF-CF sources included in \gs.}\label{fig:sifcfnewquery}
\begin{lstlisting}[language=SQL]
select cast(floor(phot_g_mean_mag*10) as integer) as gbin_left_index,
    count(source_id) as c
from gaiadr4.crowded_field_source
where phot_g_mean_mag>=0 and phot_g_mean_mag<=25 and matched='false'
group by gbin_left_index
order by gbin_left_index
\end{lstlisting}
\end{figure*}

\begin{figure*}
    \caption{ADQL query to create a two dimensional histogram of the semi-major axis of the proper motion uncertainty ellipse vs. \gcon for all sources in \gs with astrometry not explicitly marked as unreliable. This query illustrates and alternative way to store the histogram bin boundaries, here by an index indicating the lower bound of the $20\times20$ bins in magnitude and $\log_{10}(\text{uncertainty})$.}\label{fig:gspmtotquery}
\begin{lstlisting}[language=SQL]
select cast(floor(phot_g_mean_mag*20) as integer) as gmag_left_index, 
cast(floor(log10(sqrt(0.5*(pmra_error*pmra_error + pmdec_error*pmdec_error) + 0.5*sqrt(power(pmdec_error*pmdec_error-pmra_error*pmra_error,2) + 4*power(pmra_error*pmdec_error*pmra_pmdec_corr,2))))*20) as integer) as pmtot_unc_left_index,
    count(source_id) as c
from gaiadr4.gaia_source
where pmra_error is not null and pmdec_error is not null and pmra_pmdec_corr is not null
and (unreliable_astrometry='false' or unreliable_astrometry is null)
group by gmag_left_index, pmtot_unc_left_index
\end{lstlisting}
\end{figure*}

\section{Purer extragalactic samples}
\label{app:pure-egal-queries}
\figrefalt{fig:pure-qso-queries} and \figrefalt{fig:pure-gal-queries} show the ADQL query to create purer source samples from the \fieldName{qso_candidates} and \fieldName{galaxy_candidates} tables. These correspond to \num{2919816} and \num{6967282} sources respectively. Concerning the quasar query, users are warned that about 92 thousand sources resulting from that query do not belong to the \gcrf{4}. Although not eligible on the basis of purely astrometric criteria, these sources could still be genuine extragalactic objects, and they are thus left in the above query. See \secref{sec:extragalactic} for further details. 

\begin{figure}
\caption{ADQL query to create a purer sample of candidate QSOs.}\label{fig:pure-qso-queries}
\begin{lstlisting}[language=SQL]
select * from gaiadr4.qso_candidates
where (gaia_crf_source='true' or
  host_galaxy_flag != 4 or
  classlabel_dsc_joint='quasar' or
  vari_best_class_name='AGN' or
  fractional_variability_g is not null)        
\end{lstlisting}
\end{figure}

\begin{figure}
\caption{ADQL query to create a purer sample of galaxies.}\label{fig:pure-gal-queries}
\begin{lstlisting}[language=SQL]
select * from gaiadr4.galaxy_candidates
where (vari_best_class_name='GALAXY' or
  mod(source_selection_flags,2) != 0 or
  classlabel_dsc_joint='galaxy' or
  redshift_ugc is not null)
\end{lstlisting}
\end{figure}

\FloatBarrier
\newpage
\section{Full acknowledgements}
\label{app:full-acks}

\begin{acknowledgements}
This work presents results from the European Space Agency (ESA) space mission \gaia. \gaia\ data are being processed by the \gaia\ Data Processing and Analysis Consortium (DPAC). Funding for the DPAC is provided by national institutions, in particular the institutions participating in the \gaia\ MultiLateral Agreement (MLA). The \gaia\ mission website is \url{https://www.cosmos.esa.int/gaia}. The \gaia\ archive website is \url{https://archives.esac.esa.int/gaia}.

The \gaia\ mission and data processing have financially been supported by, in alphabetical order by country:
the Algerian Centre de Recherche en Astronomie, Astrophysique et G\'{e}ophysique of Bouzareah Observatory;
the Australian Research Council (ARC) through the Discovery project grant DP220103384 (`Galactic seismology: a new window on Milky Way's evolution') to J. Bland-Hawthorn, and the R.W. Hunstead Gift at the Sydney Institute for Astronomy, University of Sydney, through the Hunstead Distinguished Visitor fellowship (A. Recio-Blanco);
the Austrian Fonds zur F\"{o}rderung der wissenschaftlichen Forschung (FWF) Hertha Firnberg Programme through grants T359, P20046, and P23737;
the BELgian federal Science Policy Office (BELSPO) in the framework of the PROgramme de D\'{e}veloppement d'Exp\'{e}riences scientifiques (PRODEX) of the European Space Agency (ESA) under contract numbers 4000150963, 4000150965, 4000150989 and 4000151081, and through the Policy for Science Program Contract P4S/251/\gaia-BRASS at the Royal Observatory of Belgium, the Research Foundation Flanders (Fonds voor Wetenschappelijk Onderzoek, FWO) through grants VS.091.16N and G051626N, the Fonds de la Recherche Scientifique (FNRS), and the Research Council of Katholieke Universiteit (KU) Leuven through grant C16/18/005 (Pushing AsteRoseismology to the next level with TESS, GaiA, and the Sloan DIgital Sky SurvEy -- PARADISE) and METH/24/012 (Stellar evOlution in fUll gLory -- SOUL);
the Brazil-France exchange programmes Funda\c{c}\~{a}o de Amparo \`{a} Pesquisa do Estado de S\~{a}o Paulo (FAPESP) and Coordena\c{c}\~{a}o de Aperfeicoamento de Pessoal de N\'{\i}vel Superior (CAPES) - Comit\'{e} Fran\c{c}ais d'Evaluation de la Coop\'{e}ration Universitaire et Scientifique avec le Br\'{e}sil (COFECUB);
the Chilean Agencia Nacional de Investigaci\'{o}n y Desarrollo (ANID) through Fondo Nacional de Desarrollo Cient\'{\i}fico y Tecnol\'{o}gico (FONDECYT) Regular Project 1210992 (L.~Chemin);
the National Natural Science Foundation of China (NSFC) through grants 11573054, 11703065, and 12173069, the China Scholarship Council through grant 201806040200, and the Natural Science Foundation of Shanghai through grant 21ZR1474100, the National Key Research and Development Program of China through grant 2025YFA1614104, the Strategic Priority Research Program of the Chinese Academy of Sciences through grant XDA0350205, the Talent Plan of Shanghai Branch, Chinese Academy of Sciences through grant CASSHB-QNPD-2023-016, and the International Partnership Program of the Chinese Academy of Sciences through grant 018GJHZ2025032FN; 
the Croatian Science Foundation under the project IP-2025-02-1942, financed within the Tenure Track Pilot Programme of the Croatian Science Foundation and the \'{E}cole Polytechnique F\'{e}d\'{e}rale de Lausanne and the project TTP-2018-07-1171 `Mining the Variable Sky', with the funds of the Croatian-Swiss Research Programme;
the Czech-Republic Ministry of Education, Youth, and Sports through grant LG 15010 and INTER-EXCELLENCE grant LTAUSA18093, the Czech Space Office through ESA PECS contract 98058, the Czech Science Foundation (GACR) through project 24-10608O, and the Masaryk University, Brno, Czechia, through the MUNI Award in Science and Humanities (MUNI/I/1762/2023) and through a Visiting Professorship at its Faculty of Science (T. Prusti);
the Danish Ministry of Science;
the Estonian Ministry of Education and Research through grant IUT40-1;
the European Commission's Sixth Framework Programme through the European Leadership in Space Astrometry (\href{https://www.cosmos.esa.int/web/gaia/elsa-rtn-programme}{ELSA}) Marie Curie Research Training Network (MRTN-CT-2006-033481), through Marie Curie project PIOF-GA-2009-255267 (Space AsteroSeismology \& RR Lyrae stars, SAS-RRL), and through a Marie Curie Transfer-of-Knowledge (ToK) fellowship (MTKD-CT-2004-014188); the European Commission's Seventh Framework Programme through grant FP7-606740 (FP7-SPACE-2013-1) for the \gaia\ European Network for Improved data User Services (\href{https://gaia.ub.edu/twiki/do/view/GENIUS/}{GENIUS}) and through grant 264895 for the \gaia\ Research for European Astronomy Training (\href{https://www.cosmos.esa.int/web/gaia/great-programme}{GREAT-ITN}) network;
the European Cooperation in Science and Technology (COST) through COST Action CA18104 `Revealing the Milky Way with \gaia\ (MW-\gaia)';
the European Research Council (ERC) through grants 320360, 647208 and 834148, through the European Union's Horizon 2020 Research and Innovation and Excellent Science programmes through Marie Sk{\l}odowska-Curie grants 687378 (Small Bodies: Near and Far), 682115 (Using the Magellanic Clouds to Understand the Interaction of Galaxies), 716155 (Structured ACCREtion Disks -- SACCRED), 745617 (Our Galaxy at full HD -- Gal-HD), 895174 (The build-up and fate of self-gravitating systems in the Universe), 947660 (Measuring Hubble’s Constant to 1\% with Pulsating Stars -- H1PStars), 951549 (Sub-percent calibration of the extragalactic distance scale in the era of big surveys -- UniverScale), 101004214 (Innovative Scientific Data Exploration and Exploitation Applications for Space Sciences -- EXPLORE), 101004719 (OPTICON-RadioNET Pilot), 101055318 (The 3D motion of the Interstellar Medium with ESO and ESA telescopes -- ISM-FLOW), 101131928 (Astrophysics Centre for Multi-messenger Studies in Europe -- ACME), ERC Advanced Grant 101093572 (StarDance: the non-canonical evolution of stars in clusters), and ERC Synergy Grant 101071505 (4D-STAR);
the European Science Foundation (ESF), in the framework of the \gaia\ Research for European Astronomy Training Research Network Programme (\href{https://www.cosmos.esa.int/web/gaia/great-programme}{GREAT-ESF});
the European Space Agency (ESA) in the framework of the \gaia\ project, through the Plan for European Cooperating States (PECS) programme through contracts C98090 and 4000106398/12/NL/KML for Hungary, through contract 4000115263/15/NL/IB for Germany, through PROgramme \break de D\'{e}veloppement d'Exp\'{e}riences scientifiques (PRODEX) grants  4000132054 for Hungary and through EXPRO contract 4000132226/20/ES/CM and PRODEX contract 4000145062;
the Research Council of Finland (formerly the Academy of Finland) through grants 299543, 307157, 325805, 328654, 336546, 345115, 359893 and 361233, and the Magnus Ehrnrooth Foundation;
the French Centre National d'\'{E}tudes Spatiales (CNES), the Agence Nationale de la Recherche (ANR) through grant ANR-10-IDEX-0001-02 for the `Investissements d'avenir' programme, through grant ANR-15-CE31-0007 for project `Modelling the Milky Way in the \gaia\ era' (MOD4\gaia), through grant ANR-14-CE33-0014-01 for project `The Milky Way disc formation in the \gaia\ era' (ARCHEOGAL), through grant ANR-23-CE31-0009-02 for project `Unlocking the projection factor of Cepheids’ (Unlockpfactor), through grant ANR-19-CE31-0017 for project `Secular evolution of galaxies' (SEGAL), through grant ANR-18-CE31-0006 for project `Galactic Dark Matter' (GaDaMa), and through grant ANR-22-CE49-0002 for project `GaiaMoons', the Centre National de la Recherche Scientifique (CNRS) and its SNO \gaia\ of the Institut des Sciences de l'Univers (INSU), its Programmes Nationaux: Cosmologie et Galaxies (PNCG), Gravitation R\'{e}f\'{e}rences Astronomie M\'{e}trologie (PNGRAM), Plan\'{e}tologie (PNP), Physique et Chimie du Milieu Interstellaire (PCMI), and Physique Stellaire (PNPS), supported by INSU along with the Institut National de Physique  (INP) and the Institut National de Physique nucl\'{e}aire et de Physique des Particules (IN2P3), and co-funded by CNES; the `Action F\'{e}d\'{e}ratrice \gaia' of the Observatoire de Paris, and the R\'{e}gion de Franche-Comt\'{e};
the German Aerospace Agency (Deutsches Zentrum f\"{u}r Luft- und Raumfahrt e.V., DLR) through grants 50QG0501, 50QG0601, 50QG0602, 50QG0701, 50QG0901, 50QG1001, 50QG1101, 50\-QG1401, 50QG1402, 50QG1403, 50QG1404, 50QG1904, 50QG2101, 50QG2102, 50QG2202 and 50QG2604, the National High Performance Computing Centre (NHR) center, jointly supported by the Federal Ministry of Research, Technology and Space of Germany and the state governments participating in the NHR at the Technische Universit\"{a}t Dresden, for the computing time made available to them on the high-performance computer, the German Federal Ministry of Research, Technology and Space (BMFTR) in the framework of the Knowledge creates perspectives for the region! through grant 03WSP1746 for the Deutsches Zentrum f\"ur Astrophysik -- DZA, and zukunft.niedersachsen, the joint science funding program of the Lower Saxony Ministry of Science and Culture and the Volkswagen Foundation;
the Hungarian Academy of Sciences through the Lend\"{u}let Programme grants LP2014-17 and LP2018-7 and the Hungarian National Research, Development, and Innovation Office (NKFIH) through grants KKP-137523 (`SeismoLab'), OTKA FK 146023 (Z. Nagy) and K147380 (P. \'{A}br\'{a}ham);
the Science Foundation Ireland (SFI) through a Royal Society - SFI University Research Fellowship (M.~Fraser);
the Israel Ministry of Science and Technology through grant 3-18143 and the Israel Science Foundation (ISF) through grant 1404/22;
the Agenzia Spaziale Italiana (ASI) through grant 2025-10-HH.0 (C. Boeche), contracts I/037/08/0, I/058/10/0, 2014-025-R.0, 2014-025-R.1.2015, 2018-24-HH.0 and 2025-10-HH.0 to the Italian Istituto Nazionale di Astrofisica (INAF), contracts 2014-049-R.0/1/2, 2022-12-HH.0/1 and 2025-33-HH.0 to INAF for the Space Science Data Centre (SSDC), contracts I/008/10/0, 2013/030/I.0, 2013-030-I.0.1-2015, 2016-17-I.0 and 2025-85-I.0 to the Aerospace Logistics Technology Engineering Company (ALTEC S.p.A.); to INAF and the Italian Ministry of Education, University, and Research (Ministero dell'Istruzione, dell'Universit\`{a} e della Ricerca) through the Premiale project 'MIning The Cosmos Big Data and Innovative Italian Technology for Frontier Ast rophysics and Cosmology' (MITiC); 
the Netherlands Organisation for Scientific Research (NWO) through a Spinoza prize awarded to A.~Helmi (SPI-78411), and the Netherlands Research School for Astronomy (NOVA);
the Polish National Science Centre through DAINA grant 2024/52/L/ST9/00210, the Ministry of Science and Higher Education (MNiSW) through grant DIR/WK/2018/12, and the Foundation for Polish Science through a Polish-French Marie Sk{\l}odowska-Curie and Pierre Curie Science Prize awarded to P. Kervella;
the Portuguese Funda\c{c}\~{a}o para a Ci\^{e}ncia e a Tecnologia (FCT) through grants UID/50007/2025 to the Laboratory of Instrumentation and Experimental Particle Physics (LIP), UIDB/FIS/00099/2020 and UIDP/FIS/00099/2020 to the Centro de Astrof\'{\i}sica e Gravita\c{c}\~{a}o (CENTRA), and the PhD scholarships UI/BD/154465/2022 and 2025.04011.BD, the Portuguese Space Agency through the PROgramme de D\'{e}veloppement d'Exp\'{e}riences scientifiques (PRODEX) contract PEA 4000153392 `Development of the Gaia Archive Visualisation Service (GAVS)';
the Slovenian Research Agency through grant P1-0188, through research core funding P1-0031, infrastructure program I0-0033, and project grants J1-8136, J1-2460, and through European Space Agency PRODEX Experiment Arrangements \gaia\ Transients and GAME;
the Spanish Ministry of Economy (MINECO/FEDER, UE), the Spanish Ministry of Science and Innovation (MCIN), the Spanish Ministry of Education, Culture, and Sports, and the Spanish Government through grants BES-2016-078499, BES-2017-083126, BES-C-2017-0085, ESP2016-80079-C2-1-R, FPU16/03827, RTI2018-095076-B-C22, PDC2021-121059-C22, and TIN2015-65316-P (`Computaci\'{o}n de Altas Prestaciones VII'), the Juan de la Cierva Incorporaci\'{o}n Programme (FJCI-2015-2671 and IJC2019-04862-I for F.~Anders), the Severo Ochoa Centre of Excellence Programme (SEV2015-0493), MICIN/AEI/10.13039/501100011033 and the European Union FEDER and Next Generation EU/PRTR (PRTR-C17.I1); the European Union through European Regional Development Fund `A way of making Europe' through grants PID2021-122842OB-C21, PID2021-125883NB-C21, PID2024-157964OB-C21, PID2021-125451NA-I00, CNS2022-135232, PID2024-160244NB-I00, PPCC2023 and RTI2018-095076-B-C21, the Institute of Cosmos Sciences University of Barcelona (ICCUB, Unidad de Excelencia `Mar\'{\i}a de Maeztu') through grants CEX2019-000918-M and CEX2024-001451-M, the Generalitat de Catalunya through the Agència de Gestió d'Ajuts Universitaris i de Recerca, under GRC grant 2021-SGR-00679, MCIN/AEI/10.13039/501100011033 through the \href{https://svo.cab.inta-csic.es}{Spanish Virtual Observatory} project under grant PID2023-146210NB-I00, MCIN/AEI/10.13039/501100011033 and the European Union through the European Regional Development Fund (ERDF) under coordinated grant PID2024-157964OB-C22 and fellowship PRE2022-104959, the Xunta de Galicia and the European Union through the ERDF Galicia 2021–2027 Programme under grants ED431B 2024/21, ED431B 2026/45 and ED431G 2023/01 (Centro de Investigaci\'{o}n en Tecnolog\'{\i}as de la Informaci\'{o}n y las Comunicaciones, CITIC), the computer resources from MareNostrum, and the technical expertise and assistance provided by the Red Espa\~{n}ola de Supercomputaci\'{o}n (RES) at the Barcelona Supercomputing Centre - Centro Nacional de Supercomputaci\'{o}n (BSC-CNS) through activities AECT-2019-3-0003, AECT-2019-2-0014, AECT-2020-3-0008, AECT-2020-2-0002, AECT-2020-1-0004, AECT-2021-3-0006, AECT-2021-2-0008, AECT-2021-1-0013, AECT-2022-3-0012, AECT-2022-2-0009, AECT-2022-1-0009 and AECT-2023-1-0005, MCIN/AEI/10.13039/501100011033 and the European Union's NextGenerationEU (PRTR) programme under grant RYC2021-031683-I (F. Anders), the European Union's Horizon Europe MW-\gaia\ MSCA Doctoral Network under grant 101072454 (M. Sch\"olch), the European Union's Horizon Europe HORIZON-CL4-2023-SPACE-01-71 project under grant 101135205 (A. Castro-Ginard), the Departament d'Innovaci\'{o}, Universitats i Empresa de la Generalitat de Catalunya through grant 2014-SGR-1051 for project `Models de Programaci\'{o} i Entorns d'Execuci\'{o} Parallels' (MPEXPAR), and Ramon y Cajal Fellowships RYC2021-031683-I and RYC2021-033762-I, funded by MICIN/AEI/10.13039/501100011033 and by the European Union NextGenerationEU/PRTR and the European Science Foundation (`Investing in your future'); the Port d'Informaci\'{o} Cient\'{i}fica (PIC), maintained through a collaboration between the Centro de Investigaciones Energ\'{e}ticas, Medioambientales y Tecnol\'{o}gicas (CIEMAT) and the Institut de F\'{i}sica d’Altes Energies (IFAE), supported by the call for grants for Scientific and Technical Equipment 2021 of the State Program for Knowledge Generation and Scientific and Technological Strengthening of the R+D+i System, financed by MCIN/AEI/ 10.13039/501100011033 and the EU NextGeneration/PRTR (Hadoop Cluster for the comprehensive management of massive scientific data, reference EQC2021-007479-P) and the Generalitat Valenciana through grant CIDEXG/2026/058;
the Swedish National Space Agency (SNSA/Rymdstyrelsen);
the Swiss State Secretariat for Education, Research, and Innovation through the Swiss Activit\'{e}s Nationales Compl\'{e}mentaires and the Swiss National Science Foundation through an Eccellenza Professorial Fellowship (award PCEFP2\_194638 for R.I.~Anderson);
the United Kingdom Particle Physics and Astronomy Research Council (PPARC), the United Kingdom Science and Technology Facilities Council (STFC), and the United Kingdom Space Agency (UKSA) through the following grants to the University of Bristol, Brunel University London, the Open University, the University of Cambridge, the University of Edinburgh, the University of Leicester, the Mullard Space Sciences Laboratory of University College London, and the United Kingdom Rutherford Appleton Laboratory (RAL): PP/D006503/1, PP/D006511/1, PP/D006546/1, PP/D006570/1, PP/D006791/1, ST/I000852/1, ST/J005045/1, ST/K00056X/1, ST/K000209/1, ST/K000756/1, ST/K000578/1, ST/L002388/1, ST/L006553/1, ST/L006561/1, ST/N000595/1, ST/N000641/1, ST/N000978/1, ST/N001117/1, ST/S000089/1, ST/S000976/1, ST/S000984/1, ST/S001123/1, ST/S001948/1, ST/S001980/1, ST/S002103/1, ST/V000969/1, ST/W002469/1, ST/W002493/1, ST/W002671/1, ST/W002809/1, EP/V520342/1, ST/X00158X/1, ST/X001601/1, ST/X001636/1, ST/X001687/1, ST/X002667/1, ST/X002683/1, ST/X002969/1, ST/Z000459/1 and EP/V520342/1, the United Kingdom Research and Innovation (UKRI) through grant EP/X033066/1 (MW-\gaia\ Doctoral Network), the IRIS (e-Infrastructure for Research and Innovation) computing resources funded by the STFC, and the Leverhulme Trust through the Emeritus Fellowship EM-2025-007 awarded to G. Gilmore at the University of Cambridge.

The \gaia\ project and data processing have made use of:
the Set of Identifications, Measurements, and Bibliography for Astronomical Data \citep[SIMBAD,][]{2000A&AS..143....9W}, the `Aladin sky atlas' \citep{2000A&AS..143...33B,2014ASPC..485..277B}, and the VizieR catalogue access tool \citep{2000A&AS..143...23O}, all operated at the Centre de Donn\'{e}es astronomiques de Strasbourg (\href{http://cds.u-strasbg.fr/}{CDS});
the National Aeronautics and Space Administration (NASA) Astrophysics Data System (\href{http://adsabs.harvard.edu/abstract_service.html}{ADS});
the SPace ENVironment Information System (SPENVIS), initiated by the Space Environment and Effects Section (TEC-EES) of ESA and developed by the Belgian Institute for Space Aeronomy (BIRA-IASB) under ESA contract through ESA’s General Support Technologies Programme (GSTP), administered by the BELgian federal Science Policy Office (BELSPO);
the software products \href{http://www.starlink.ac.uk/topcat/}{TOPCAT}, \href{http://www.starlink.ac.uk/stil}{STIL}, and \href{http://www.starlink.ac.uk/stilts}{STILTS} \citep{topcat:2005,2006ASPC..351..666T};
Matplotlib \citep{matplotlib:2007};
IPython \citep{ipython:2007};  
Astropy, a community-developed core Python package for Astronomy \citep{astropy:2013, astropy:2018, astropy:2022};
R \citep{RManual};
the HEALPix package \citep[][\url{http://healpix.sourceforge.net/}]{healpix:2005};
Vaex \citep{2018A&A...618A..13B};
the \hip-2 catalogue \citep{2007A&A...474..653V}. The \hip and \tyc catalogues were constructed under the responsibility of large scientific teams collaborating with ESA. The Consortia Leaders were Lennart Lindegren (Lund, Sweden: NDAC) and Jean Kovalevsky (Grasse, France: FAST), together responsible for the \hip Catalogue; Erik H{\o}g (Copenhagen, Denmark: TDAC) responsible for the \tyc Catalogue; and Catherine Turon (Meudon, France: INCA) responsible for the \hip Input Catalogue (HIC);  
the \tyctwo catalogue \citep{2000A&A...355L..27H}, the construction of which was supported by the Velux Foundation of 1981 and the Danish Space Board;
the Tycho double star catalogue \citep[TDSC,][]{2002A&A...384..180F}, based on observations made with the ESA \hip astrometry satellite, as supported by the Danish Space Board and the United States Naval Observatory through their double-star programme;
data products from the Two Micron All Sky Survey \citep[2MASS,][]{2006AJ....131.1163S}, which is a joint project of the University of Massachusetts and the Infrared Processing and Analysis Center (IPAC) / California Institute of Technology, funded by the National Aeronautics and Space Administration (NASA) and the National Science Foundation (NSF) of the USA;
the ninth data release of the AAVSO Photometric All-Sky Survey (\href{https://www.aavso.org/apass}{APASS}, \citealt{apass9}), funded by the Robert Martin Ayers Sciences Fund;
the first data release of the Pan-STARRS survey \citep{panstarrs1,panstarrs1b,panstarrs1c,panstarrs1d,panstarrs1e,panstarrs1f}. The Pan-STARRS1 Surveys (PS1) and the PS1 public science archive have been made possible through contributions by the Institute for Astronomy, the University of Hawaii, the Pan-STARRS Project Office, the Max-Planck Society and its participating institutes, the Max Planck Institute for Astronomy, Heidelberg and the Max Planck Institute for Extraterrestrial Physics, Garching, The Johns Hopkins University, Durham University, the University of Edinburgh, the Queen's University Belfast, the Harvard-Smithsonian Center for Astrophysics, the Las Cumbres Observatory Global Telescope Network Incorporated, the National Central University of Taiwan, the Space Telescope Science Institute, the National Aeronautics and Space Administration (NASA) through grant NNX08AR22G issued through the Planetary Science Division of the NASA Science Mission Directorate, the National Science Foundation through grant AST-1238877, the University of Maryland, Eotvos Lorand University (ELTE), the Los Alamos National Laboratory, and the Gordon and Betty Moore Foundation;
the second release of the Guide Star Catalogue \citep[GSC2.3,][]{2008AJ....136..735L}. The Guide Star Catalogue II is a joint project of the Space Telescope Science Institute (STScI) and the Osservatorio Astrofisico di Torino (OATo). STScI is operated by the Association of Universities for Research in Astronomy (AURA), for the National Aeronautics and Space Administration (NASA) under contract NAS5-26555. OATo is operated by the Italian National Institute for Astrophysics (INAF). Additional support was provided by the European Southern Observatory (ESO), the Space Telescope European Coordinating Facility (STECF), the International GEMINI project, and the European Space Agency (ESA) Astrophysics Division (nowadays SCI-S);
the eXtended, Large (XL) version of the catalogue of Positions and Proper Motions \citep[PPM-XL,][]{2010AJ....139.2440R};
data products from the Wide-field Infrared Survey Explorer (WISE), which is a joint project of the University of California, Los Angeles, and the Jet Propulsion Laboratory/California Institute of Technology, and NEOWISE, which is a project of the Jet Propulsion Laboratory/California Institute of Technology. WISE and NEOWISE are funded by the National Aeronautics and Space Administration (NASA);
the first data release of the United States Naval Observatory (USNO) Robotic Astrometric Telescope \citep[URAT-1,][]{urat1};
the fourth data release of the United States Naval Observatory (USNO) CCD Astrograph Catalogue \citep[UCAC-4,][]{2013AJ....145...44Z};
the sixth and final data release of the Radial Velocity Experiment \citep[RAVE DR6,][]{2020AJ....160...83S,rave6a}. Funding for RAVE has been provided by the Leibniz Institute for Astrophysics Potsdam (AIP), the Australian Astronomical Observatory, the Australian National University, the Australian Research Council, the French National Research Agency, the German Research Foundation (SPP 1177 and SFB 881), the European Research Council (ERC-StG 240271 Galactica), the Istituto Nazionale di Astrofisica at Padova, the Johns Hopkins University, the National Science Foundation of the USA (AST-0908326), the W.M.\ Keck foundation, the Macquarie University, the Netherlands Research School for Astronomy, the Natural Sciences and Engineering Research Council of Canada, the Slovenian Research Agency, the Swiss National Science Foundation, the Science \& Technology Facilities Council of the UK, Opticon, Strasbourg Observatory, and the Universities of Basel, Groningen, Heidelberg, and Sydney. The RAVE website is at \url{https://www.rave-survey.org/};
the first data release of the Large sky Area Multi-Object Fibre Spectroscopic Telescope \citep[LAMOST DR1,][]{LamostDR1};
the K2 Ecliptic Plane Input Catalogue \citep[EPIC,][]{epic-2016ApJS..224....2H};
the ninth data release of the Sloan Digitial Sky Survey \citep[SDSS DR9,][]{SDSS9}. Funding for SDSS-III has been provided by the Alfred P. Sloan Foundation, the Participating Institutions, the National Science Foundation, and the United States Department of Energy Office of Science. The SDSS-III website is \url{http://www.sdss3.org/}. SDSS-III is managed by the Astrophysical Research Consortium for the Participating Institutions of the SDSS-III Collaboration including the University of Arizona, the Brazilian Participation Group, Brookhaven National Laboratory, Carnegie Mellon University, University of Florida, the French Participation Group, the German Participation Group, Harvard University, the Instituto de Astrof\'{\i}sica de Canarias, the Michigan State/Notre Dame/JINA Participation Group, Johns Hopkins University, Lawrence Berkeley National Laboratory, Max Planck Institute for Astrophysics, Max Planck Institute for Extraterrestrial Physics, New Mexico State University, New York University, Ohio State University, Pennsylvania State University, University of Portsmouth, Princeton University, the Spanish Participation Group, University of Tokyo, University of Utah, Vanderbilt University, University of Virginia, University of Washington, and Yale University;
the thirteenth release of the Sloan Digital Sky Survey \citep[SDSS DR13,][]{2017ApJS..233...25A}. Funding for SDSS-IV has been provided by the Alfred P. Sloan Foundation, the United States Department of Energy Office of Science, and the Participating Institutions. SDSS-IV acknowledges support and resources from the Center for High-Performance Computing at the University of Utah. The SDSS web site is \url{https://www.sdss.org/}. SDSS-IV is managed by the Astrophysical Research Consortium for the Participating Institutions of the SDSS Collaboration including the Brazilian Participation Group, the Carnegie Institution for Science, Carnegie Mellon University, the Chilean Participation Group, the French Participation Group, Harvard-Smithsonian Center for Astrophysics, Instituto de Astrof\'isica de Canarias, The Johns Hopkins University, Kavli Institute for the Physics and Mathematics of the Universe (IPMU) / University of Tokyo, the Korean Participation Group, Lawrence Berkeley National Laboratory, Leibniz Institut f\"ur Astrophysik Potsdam (AIP),  Max-Planck-Institut f\"ur Astronomie (MPIA Heidelberg), Max-Planck-Institut f\"ur Astrophysik (MPA Garching), Max-Planck-Institut f\"ur Extraterrestrische Physik (MPE), National Astronomical Observatories of China, New Mexico State University, New York University, University of Notre Dame, Observat\'ario Nacional / MCTI, The Ohio State University, Pennsylvania State University, Shanghai Astronomical Observatory, United Kingdom Participation Group, Universidad Nacional Aut\'onoma de M\'{e}xico, University of Arizona, University of Colorado Boulder, University of Oxford, University of Portsmouth, University of Utah, University of Virginia, University of Washington, University of Wisconsin, Vanderbilt University, and Yale University;
the second release of the SkyMapper catalogue \citep[SkyMapper DR2,][Digital Object Identifier 10.25914/5ce60d31ce759]{2019PASA...36...33O}. The national facility capability for SkyMapper has been funded through grant LE130100104 from the Australian Research Council (ARC) Linkage Infrastructure, Equipment, and Facilities (LIEF) programme, awarded to the University of Sydney, the Australian National University, Swinburne University of Technology, the University of Queensland, the University of Western Australia, the University of Melbourne, Curtin University of Technology, Monash University, and the Australian Astronomical Observatory. SkyMapper is owned and operated by The Australian National University's Research School of Astronomy and Astrophysics. The survey data were processed and provided by the SkyMapper Team at the Australian National University. The SkyMapper node of the All-Sky Virtual Observatory (ASVO) is hosted at the National Computational Infrastructure (NCI). Development and support the SkyMapper node of the ASVO has been funded in part by Astronomy Australia Limited (AAL) and the Australian Government through the Commonwealth's Education Investment Fund (EIF) and National Collaborative Research Infrastructure Strategy (NCRIS), particularly the National eResearch Collaboration Tools and Resources (NeCTAR) and the Australian National Data Service Projects (ANDS);
the \gaia-ESO Public Spectroscopic Survey \citep[GES,][]{GES_final_release_paper_1,GES_final_release_paper_2}. The \gaia-ESO Survey is based on data products from observations made with ESO Telescopes at the La Silla Paranal Observatory under programme ID 188.B-3002. Public data releases are available through the \href{https://www.gaia-eso.eu/data-products/public-data-releases}{ESO Science Portal}. The project has received funding from the Leverhulme Trust (project RPG-2012-541), the European Research Council (project ERC-2012-AdG 320360-\gaia-ESO-MW), and the Istituto Nazionale di Astrofisica, INAF (2012: CRA 1.05.01.09.16; 2013: CRA 1.05.06.02.07).

The GBOT programme (\href{https://gea.esac.esa.int/archive/documentation/GDR3/Data_processing/chap_cu3ast/sec_cu3ast_prop/ssec_cu3ast_prop_gbot.html}{GBOT}) uses observations collected at (i) the European Organisation for Astronomical Research in the Southern Hemisphere (ESO) with the VLT Survey Telescope (VST), under ESO programmes
092.B-0165,
093.B-0236,
094.B-0181,
095.B-0046,
096.B-0162,
097.B-0304,
098.B-0030,
099.B-0034,
0100.B-0131,
0101.B-0156,
0102.B-0174,
0103.B-0165,
0104.B-0081,
0106.20ZA.001 (OmegaCam),
0106.20ZA.002 (FORS2),
0108.21YF;
and under INAF programs 110.256C,
112.266Q;
and (ii) the Liverpool Telescope, which is operated on the island of La Palma by Liverpool John Moores University in the Spanish Observatorio del Roque de los Muchachos of the Instituto de Astrof\'{\i}sica de Canarias with financial support from the United Kingdom Science and Technology Facilities Council, and (iii) telescopes of the Las Cumbres Observatory Global Telescope Network.
\end{acknowledgements}

\end{appendix}

\end{document}